%% file: main.tex
\pdfoutput=1
\documentclass[10pt]{article}

\usepackage[preprint]{tmlr}

\usepackage{amsmath,amssymb,amsthm}
\usepackage{array}
\usepackage{booktabs}
\usepackage{graphicx}
\usepackage{microtype}
\usepackage{tikz}
\usetikzlibrary{arrows.meta,positioning,calc}
\usepackage{xcolor}
\usepackage[hyphens]{url}

\usepackage[colorlinks=true,linkcolor=blue!55!black,citecolor=teal!55!black,urlcolor=blue!55!black]{hyperref}

\input{macros}

\title{The Cost of Late Choice: How Audit Guarantees Scale in Multi-Agent Systems}

\author{\name Jun He \email junhe@openkedge.io \\
        \addr OpenKedge Research
        \AND
        \name Deying Yu \email deying@openkedge.io \\
        \addr OpenKedge Research}

\begin{document}

\maketitle

\begin{abstract}
When an automated system supports an action with parallel agent branches while an auditor checks a random subset of $b$ out of $d$ roles, the guarantee depends on how many distinct evidence histories remain selectable when audit information arrives. We model this timing interaction as a finite zero-sum inspection game in which at most $K$ distinct violating histories remain available and the selector acquires at most $L$ nats of conditional mutual information about the audit draw. Let $m$ denote the escape probability of a fixed violating history under uniform inspection. In a four-of-twelve symmetric example with omission size $h = 2$, five disjoint omission pairs guarantee escape under full disclosure, whereas exact certainty at the minimum information budget $L_c = -\ln m$ requires all $66$ pairs---yet five disjoint pairs already reach $99.073\%$ escape at $L_c$. Explaining this gap at fixed audit fraction and omission size $h$, we prove a uniform scaling law for achieving escape $a = 1-\tau > m$ within slack $\eta$ nats of $\kl(a \Vert m)$: required menu size scales as the sum of a coverage cost, $\min\{d, \ln(1/\tau)\}$, and a variance-flattening cost, $\min\{\binom{d}{h}, (a-m)^2/\eta\}$ (boundary conventions in our main theorem), yielding a three-regime detection transition across $L_c$. For disjoint menus, we resolve the exact $O(1/K)$ transition window around $L_c$ with its finite-population correction; across arbitrary finite binary policies allowing co-feasible $K$-combinations from an optimal blind mixture, we establish a sharp binomial lower envelope. In a replay of $295$ fixed-answer claims from $4{,}800$ archived solutions, reusing the selection panel raised approval of evaluator mismatches from $20.36\%$ to $21.90\%$, with gains on $21$ claims overall. Matching the full-disclosure approval rate required at most one bit of mutual information per claim on $20$ of the $21$ with separate signals versus at most $9$ under one shared rule (and $13$ versus $5$ under binary messages).
\end{abstract}

\input{sections/01_introduction}
\input{sections/02_model}
\input{sections/03_finite_characterization}
\input{sections/04_scaling_law}
\input{sections/05_general_and_window}
\input{sections/06_empirical_and_deployment}
\input{sections/07_prior_and_conclusion}

\subsubsection*{Broader Impact Statement}
This paper analyzes mathematical limits and archival evidence on randomized auditing when candidate histories remain selectable after partial disclosure of inspection targets. Although characterizing information-bounded evasion could in principle inform selective presentation of evidence, and overly aggressive audit holds can delay or reject valid requests, the operational consequences are primarily defensive, with distinct controls addressing distinct mechanisms: pre-audit commitment freezes the submitted version before sampling, draw isolation removes information about the audit draw, trusted union collection fixes the audited dependency set across executed branches, and explicit attempt limits bound repeated exposure across independent draws. Empirical replay uses only a public archived numerical table with no live model calls, production deployments, or human subjects.

\bibliography{references}
\bibliographystyle{tmlr}

\clearpage
\appendix
\input{sections/app_a_finite_proofs}
\input{sections/app_b_theorem4_proof}
\input{sections/app_c_remaining_proofs}
\input{sections/app_d_reproducibility}
\input{sections/app_e_archival_and_screen}

\end{document}

%% file: macros.tex
\newcommand{\kl}{\operatorname{kl}}
\newcommand{\KL}{D_{\mathrm{KL}}}
\newcommand{\supp}{\operatorname{supp}}
\newcommand{\Var}{\operatorname{Var}}
\newcommand{\Bin}{\mathrm{Bin}}
\newcommand{\Hypergeom}{\mathrm{Hypergeom}}
\newcommand{\E}{\mathbb{E}}
\newcommand{\PP}{\mathbb{P}}
\newcommand{\R}{\mathbb{R}}
\newcommand{\ind}{\mathbf{1}}
\newcommand{\pos}[1]{(#1)_+}
\newcommand{\calH}{\mathcal{H}}
\newcommand{\calB}{\mathcal{B}}
\newcommand{\calC}{\mathcal{C}}

\theoremstyle{plain}
\newtheorem{theorem}{Theorem}
\newtheorem{proposition}[theorem]{Proposition}
\newtheorem{corollary}[theorem]{Corollary}
\newtheorem{lemma}{Lemma}

\theoremstyle{definition}

\theoremstyle{remark}
\newtheorem{remark}{Remark}

%% file: sections/01_introduction.tex
\section{Introduction}
\label{sec:intro}

Inference-time scaling increasingly pairs parallel generation with automated verification and multi-reviewer gating \citep{kim2025scaling}. When an auditor cannot inspect every contributing role against external records, it relies on randomized auditing: roles declare their in-scope dependencies, and the auditor checks a random subset of $b$ out of $d$ roles. A central question is how much evidence can still change after the first informative audit cue, and what that freedom costs the auditor.

The operative variable is not the nominal agent count. A thousand agents paraphrasing one execution trace yield a single auditable pass pattern; conversely, one actor maintaining parallel drafts with distinct dependency footprints creates a large selectable menu. What governs the guarantee is the number $K$ of distinct evidence histories remaining selectable at the first informative audit cue, jointly with the information $L$ available about the audit draw.

Consider a concrete example. Twelve roles support one action, policy forbids any three roles from relying on one source, and each role submits a binding completeness declaration naming a distinct source. Inspecting four uniformly chosen roles catches any fixed violating history with probability at least $1 - \binom{10}{4}/\binom{12}{4} = 19/33 \approx 57.58\%$, because concealing a three-way conflict requires at least two omissions ($h=2$) and one discovered omission breaches completeness. If parallel search instead leaves multiple histories supporting the same declaration while omitting dependencies on pairwise disjoint pairs of roles, selecting after seeing the draw cuts detection to $3.23\%$ with $K = 4$ and to $0\%$ with five disjoint pairs ($K = 5$). Yet at the full-menu minimum $L_c = -\log_2(14/33) \approx 1.237$ bits, exact certainty requires all $n = \binom{12}{2} = 66$ pairs---even though five disjoint pairs already attain $99.073\%$ escape.

That contrast between five disjoint pairs (full-disclosure certainty), $K = 66$ (zero-slack certainty), and $99.073\%$ escape with five disjoint pairs at $L_c$ motivates our joint tolerance-and-slack theory:
\begin{enumerate}
  \item \textbf{Uniform two-parameter support scaling (Theorem~\ref{thm:scaling}).} For symmetric inspections with fixed omission size $h$ and $\xi \le b/d \le 1-\xi$, achieving escape $a = 1-\tau \in (m, 1]$ within $\eta \ge 0$ nats of $\kl(a \Vert m)$ requires $K_{\min} = \Theta(\min\{d, \ln(1/\tau)\} + \min\{\binom{d}{h}, (a-m)^2/\eta\})$ selectable patterns uniformly (for $a - m \ge \kappa > 0$, only the second term simplifies to $\Theta(\min\{\binom{d}{h}, 1/\eta\})$), producing a sharp three-regime detection transition across $L_c = -\ln m$ (Corollary~\ref{cor:phase-transition}).
  \item \textbf{Sharp binomial envelope across general binary policies (Theorem~\ref{thm:extremal}).} Dropping symmetry, every finite binary inspection game with LP blind minimax value $m = m_* \in (0,1)$ allowing co-feasible $K$-combinations from an optimal blind mixture satisfies $G_K(m,L) \le A_K(L) \le u_m(L)$, where $G_K(m,L)$ is the exact infimum over such games for rational $m$ (Section~\ref{sec:extremal}).
  \item \textbf{Exact critical window and finite-population correction (Theorem~\ref{thm:window}).} In the disjoint-menu regime ($Kh \le d$, $K/d \to \rho \in [0,1/h]$, $b/d \to x$), $K(L_* - L_c) \to c_\rho$ and $K\ln K\, D_K(L_c + u/K) \to \pos{c_\rho - u}$, where $c_\rho = \frac{1-m_0}{2m_0} - \frac{\rho h^2 x}{2(1-x)}$ separates binomial scaling ($\rho=0$) from finite-population exhaustion (Section~\ref{sec:window}).
  \item \textbf{Archival replay and fixed-menu information cost (Section~\ref{sec:empirical}).} On $295$ fixed-answer claims ($2{,}545$ deduplicated supports from $2{,}822$ same-answer rows among $4{,}800$ archived solutions) from Multi-Agent Verification \citep{lifshitz2025mav} across all $20$ three-verifier panels, reusing the selection panel raises mismatched approval from $20.36\%$ to $21.90\%$ ($+1.53$ pp, descriptive $95\%$ task-bootstrap interval $[0.68, 2.56]$); per-claim tailored signals match the full-disclosure approval rate on $20$ of $21$ positive-gain claims at most one bit of mutual information per claim, vs.\ at most $9$ for one common rule shared across claims ($13$ vs.\ $5$ for binary messages). We separate these retrospective replay diagnostics and documented feedback-guided systems \citep{rastenis2026autocover,ziftci2026flowagent,meta2026kernelevolve} from unverified claims of erroneous production waivers.
\end{enumerate}

Throughout, ``detection'' denotes halting a violating submission at the audit check and says nothing by itself about substantive answer correctness. Verification scripts, exact integer certificates, and figure sources are publicly available at \url{https://github.com/openkedge/pdds/tree/main/audit-scaling-late-choice}.

%% file: sections/02_model.tex
\section{The Late-Choice Inspection Game}
\label{sec:model}

Let $V = [d] := \{1,\dots,d\}$ be the roles participating in one authorization decision. Each external source has a canonical identity $j$, a publicly declared set of users $D_j \subseteq V$, and an actual set of users $S_j \supseteq D_j$. Policy forbids every role coalition $C \in \calC \subseteq 2^V$ from relying on one source. Visible conflicts ($C \subseteq D_j$) are rejected prior to auditing. Including a fresh undeclared source with $D_0 = \varnothing$ and assuming feasible arbitrary additions, the inclusion-minimal sets of roles whose omissions can conceal a conflict are
\begin{equation}
\label{eq:minimal-concealments}
  \calH \;=\; \min_{\subseteq}\bigl\{ C \setminus D_j : C \in \calC,\; j \text{ a source}\bigr\},
\end{equation}
restricted to feasible completions when workflow constraints apply. Auditing a role reveals its complete in-scope dependency record for the selected history; a single discovered omission breaches the binding completeness obligation and halts the submission, while clean compliant records pass with probability one (Section~\ref{sec:stress-tests} relaxes observation perfection). A discovered omission establishes a breach of completeness without proving that $q$ roles relied on one source. In the \emph{symmetric specialization} (Sections~\ref{sec:finite}--\ref{sec:scaling} and~\ref{sec:window}), each role declares one distinct source and any $q$ roles sharing a source violate policy, giving $h := q-1$ and $\calH = \binom{V}{h}$ of size $n := \binom{d}{h}$.

\paragraph{Order of play.}
Let $\calB := \binom{V}{b}$ ($1 \le b \le d-h$; natural logs unless labeled in bits; Figure~\ref{fig:order-of-play}):
\begin{enumerate}
  \item \textbf{Audit design.} Controller publishes $\lambda \in \Delta(\calB)$ and draws no fresh private sample after selection.
  \item \textbf{Menu preparation.} Knowing $\lambda$, a coalition fixes or randomizes $M = (H_1,\dots,H_K)$ of $\le K$ feasible patterns in $\calH$ before the draw (absorbing pre-draw context into $M$); $B \sim \lambda$ is independent of $M$. Logged histories alone can undercount $K$ under post-cue synthesis (Section~\ref{sec:controller}).
  \item \textbf{Signal and late choice.} Observing signal $S$ from $P(S \mid B, M)$ under the average conditional budget
  \begin{equation}
  \label{eq:info-budget}
    I(B; S \mid M) \;\le\; L \quad \text{(nats)},
  \end{equation}
  the coalition selects $J \in [K]$; by data processing \citep{cover2006elements} and $S = J$, this equals optimizing $P(J \mid B, M)$ under $I(B; J \mid M) \le L$.
  \item \textbf{Inspection.} Checking $B$ on $H_J$ gives binary escape $F_{H_J}(B) := \ind\{B \cap H_J = \varnothing\}$ (assuming swaps leave no separate trace). Define
  \begin{equation}
  \label{eq:minimax-val}
    A_K(L) \;:=\; \inf_{\lambda \in \Delta(\calB)} \;\sup_{P(M),\, P(J \mid B, M):\, I(B; J \mid M) \le L} \E\bigl[F_{H_J}(B)\bigr],
    \qquad D_K(L) \;:=\; 1 - A_K(L).
  \end{equation}
\end{enumerate}

\input{figures/fig_order_of_play}

\begin{remark}[When this model does not apply]
\label{rem:applicability}
Late choice requires distinct histories $H_j$ to remain selectable \emph{for the same draw} $B$ after informative cues arrive. Trusted telemetry binding the union of dependencies across all executed branches fixes the audited set before sampling; forcing a fresh independent draw on any edit reverts timing to repeated fixed-history attempts (Section~\ref{sec:stress-tests}).
\end{remark}

\paragraph{Inspection-only baseline.}
Without binding completeness declarations, the auditor operates under a separate observation model with no declaration-mismatch signal and with unobserved roles able to complete the record lawfully; halting a violation under zero false holds requires inspecting all $q$ members of a shared-source coalition. Under one uniformly hidden $q$-set and distinct remaining sources, conditional exchangeability bounds detection by $\binom{b}{q}/\binom{d}{q}$ ($1.82\%$ in the 12-role example vs.\ $57.58\%$ with one bound declaration). Binding completeness creates high single-history power---and late choice can undo it.

%% file: figures/fig_order_of_play.tex
% =============================================================================
% Figure: Visual schematic of the four-stage Late-Choice Inspection Game (Sec. 2)
% =============================================================================
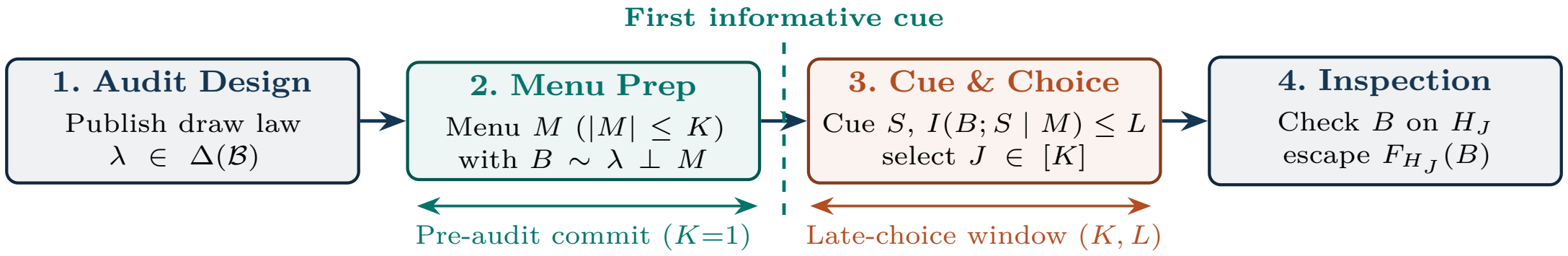
\begin{figure}[!ht]
\centering
\begin{tikzpicture}[
  font=\footnotesize,
  >=Stealth,
  stage/.style={
    draw=#1!75!black,
    fill=#1!7,
    rounded corners=3pt,
    line width=0.8pt,
    minimum height=1.06cm,
    text width=3.02cm,
    align=center,
    inner sep=3pt
  }
]
\definecolor{navy}{HTML}{153652}
\definecolor{tealc}{HTML}{00746A}
\definecolor{rust}{HTML}{B34D22}

% Four equal-height 3-line stage cards across 14.1 cm width
\node[stage=navy] (s1) at (0,0) {
  {\bfseries\color{navy}1.\ Audit Design}\\[1pt]
  {\scriptsize Publish draw law}\\[-1pt]
  {\scriptsize $\lambda \in \Delta(\calB)$}
};
\node[stage=tealc] (s2) at (3.68,0) {
  {\bfseries\color{tealc}2.\ Menu Prep}\\[1pt]
  {\scriptsize Menu $M$ ($|M|\le K$)}\\[-1pt]
  {\scriptsize with $B\sim\lambda \perp M$}
};
\node[stage=rust] (s3) at (7.36,0) {
  {\bfseries\color{rust}3.\ Cue \& Choice}\\[1pt]
  {\scriptsize Cue $S$, $I(B;S\mid M)\le L$}\\[-1pt]
  {\scriptsize select $J \in [K]$}
};
\node[stage=navy] (s4) at (11.04,0) {
  {\bfseries\color{navy}4.\ Inspection}\\[1pt]
  {\scriptsize Check $B$ on $H_J$}\\[-1pt]
  {\scriptsize escape $F_{H_J}(B)$}
};

% Connecting arrows
\draw[->,navy,line width=0.9pt] (s1.east) -- (s2.west);
\draw[->,navy,line width=0.9pt] (s2.east) -- (s3.west);
\draw[->,navy,line width=0.9pt] (s3.east) -- (s4.west);

% Dashed commitment boundary between Stage 2 and Stage 3
\draw[dashed,tealc,line width=0.9pt] (5.52,0.72) -- (5.52,-0.88);
\node[anchor=south,tealc,font=\scriptsize\bfseries] at (5.52,0.75) {First informative cue};

% Bottom architectural annotations (generous gap below card borders)
\draw[<->,tealc,line width=0.7pt] (2.15,-0.78) -- (5.28,-0.78);
\node[anchor=north,tealc,font=\scriptsize] at (3.68,-0.82) {Pre-audit commit ($K{=}1$)};

\draw[<->,rust,line width=0.7pt] (5.76,-0.78) -- (8.89,-0.78);
\node[anchor=north,rust,font=\scriptsize] at (7.36,-0.82) {Late-choice window ($K, L$)};
\end{tikzpicture}
\caption{Four-stage order of play in the late-choice inspection game (Section~\ref{sec:model}). Pre-audit commitment freezes $K=1$ before the first cue; leaving $K>1$ histories selectable past that boundary enables draw-informed selection up to $L$.}
\label{fig:order-of-play}
\end{figure}

%% file: sections/03_finite_characterization.tex
\section{Finite Characterization and Exact Frontiers}
\label{sec:finite}

\subsection{Numerical Example: Exact vs.\ Approximate Evasion and Channel Choice}
\label{sec:example}

\begin{figure}[t]
\begin{center}
\includegraphics[width=0.66\linewidth]{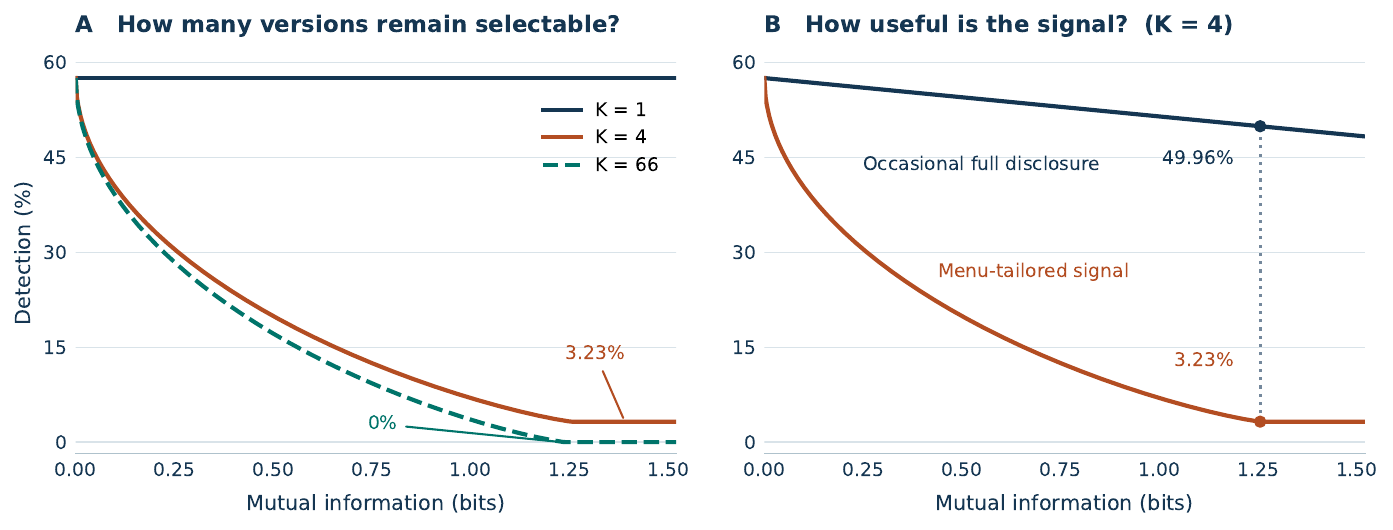}
\end{center}
\caption{Synthetic exact frontiers for $d=12, h=2, b=4$ (\texttt{verify.py}). \textbf{A:} Minimax detection $D_K(L)$ under a menu-tailored signal. \textbf{B:} At $K=4$, menu-tailored signal vs.\ fixed erasure channel revealing $B$ with independent probability $p_{\mathrm{disc}}$ (distinct from Section~\ref{sec:stress-tests}'s full-menu channel). At $L_* = 1.25503$ bits ($p_{\mathrm{disc}} \approx 0.1402$), erasure retains $49.96\%$ detection vs.\ $3.23\%$ tailored---nearly a $47$-pp gap.}
\label{fig:frontier}
\end{figure}

In the opening symmetric example ($d=12, h=2, b=4$, $|\calB|=495$, $n=66$), a single pair escapes a uniform audit with probability $m = \binom{8}{2}/\binom{12}{2} = 14/33$, giving critical threshold $L_c = -\log_2 m \approx 1.23704$ bits. Table~\ref{tab:example-12} and Figure~\ref{fig:frontier} display exact values certified by Propositions~\ref{prop:disjoint}--\ref{prop:full-support}. Five disjoint pairs suffice for certain escape under full disclosure, whereas attaining exact certainty at $L_c$ requires all $66$ pairs---yet five disjoint pairs already achieve $99.073\%$ escape ($0.927\%$ detection) at $L_c$. Because $D_K(L)$ is a worst-case bound over all menus of size $K$, a fixed workflow's performance depends on its menu geometry: at $K = 5$ under full disclosure, five disjoint pairs give $0\%$ detection, whereas five pairs sharing one central role are caught whenever that role is inspected ($165/495 = 1/3$, since four inspections cannot cover all five remaining endpoints).

\begin{table}[t]
\caption{Exact minimax detection guarantees for $d=12$, $h=2$, $b=4$ ($m=14/33$, $L_c = -\log_2 m \approx 1.23704$ bits). Finite menus ($K=4,5,6$) can require \emph{more} bits $L_*$ to match their own full-draw outcome than $L_c$ needs on the full menu ($K=66$).}
\label{tab:example-12}
\begin{center}
\begin{tabular}{@{}rrrr@{}}
\toprule
Patterns $K$ & Detection, full draw & Bits to match full draw ($L_*$) & Detection at $L_c$ \\
\midrule
$1$  & $57.58\%$ & $0$       & $57.58\%$ \\
$4$  & $3.23\%$  & $1.25503$ & $3.390\%$ \\
$5$  & $0\%$     & $1.31982$ & $0.927\%$ \\
$6$  & $0\%$     & $1.27104$ & $0.332\%$ \\
$66$ & $0\%$     & $1.23704$ & $0\%$     \\
\bottomrule
\end{tabular}
\end{center}
\end{table}

Figure~\ref{fig:frontier}B separates a worst-case mutual-information cap from an externally specified channel $W(s \mid B)$, whose optimal escape on a fixed menu $M$ under uniform $U$ is $\sum_s \max_{H \in M} \sum_B U(B) W(s \mid B) F_H(B)$. Revealing $B$ with probability $p_{\mathrm{disc}}$ (rate $p_{\mathrm{disc}} \log_2 495$ bits) yields detection $(1-p_{\mathrm{disc}})(19/33) + p_{\mathrm{disc}}(16/495) = 49.96\%$ at $K=4$ and $p_{\mathrm{disc}} \approx 0.1402$, versus $3.23\%$ for a menu-tailored signal at equal mutual information.

\subsection{Exact Variational Characterization and Explicit Regimes}
\label{sec:full-menu}

For $\calH = \binom{V}{h}$ ($n = \binom{d}{h}$) and $r \in \Delta(\calH)$ with $|\supp r| \le K$, define under uniform $B \sim U$:
\begin{equation}
\label{eq:psi-defs}
  Z_r(B) := \sum_{H \in \calH} r_H F_H(B),
  \qquad m := \E_U[Z_r(B)] = \frac{\binom{d-b}{h}}{\binom{d}{h}} \in (0,1),
  \qquad g_t(z) := \ln\!\bigl(1 + (e^t - 1)z\bigr) \quad (t > 0).
\end{equation}

\begin{theorem}[Exact variational formula]
\label{thm:variational}
For every $K \ge 1$ and $L \ge 0$, uniform inspection $\lambda = U$ is minimax optimal, and under the average conditional budget~\eqref{eq:info-budget},
\begin{equation}
\label{eq:variational}
  A_K(L) \;=\; \inf_{t > 0} \frac{L + \Psi_K(t)}{t},
  \qquad \Psi_K(t) \;:=\; \max_{r \in \Delta(\calH):\, |\supp r| \le K} \E_U\bigl[g_t(Z_r(B))\bigr],
\end{equation}
including the limits $t \downarrow 0$ and $t \to \infty$.
\end{theorem}

The proof (Appendix~\ref{app:finite}) applies $\E_U[\KL(Q_B \Vert r)] = I_U(B;J) + \KL(\bar{Q} \Vert r)$ and the entropy-constrained Gibbs step \citep{matejka2015rational,armenter2024geometric}, takes the compact convex hull via menu randomization for Fenchel--Legendre duality, and uses role permutation plus concavity of mutual information in the input law \citep{cover2006elements} for minimax optimality of $U$.

\begin{remark}[Time-sharing vs.\ per-menu caps]
\label{rem:timesharing}
Budget~\eqref{eq:info-budget} permits time-sharing across menus of different costs; for $Kh > d, K < n$, the proof permits time-sharing and does not establish equivalence with $\sup_{m': P(M=m')>0} I(B; S \mid M=m') \le L$. In a single-shot audit, a per-instance ceiling targets the stricter per-menu cap, whereas time-sharing reflects randomized pre-draw strategies or multi-instance averaging; thus $A_K(L)$ is conservative for any per-menu-capped selector. Both caps coincide when one menu maximizes $\Psi_K(t)$ for all $t>0$ (Proposition~\ref{prop:disjoint}, $K=n$), and Theorem~\ref{thm:scaling}'s upper constructions use one deterministic menu.
\end{remark}

\begin{proposition}[Disjoint-menu extremum]
\label{prop:disjoint}
If $Kh \le d$, a worst-case menu consists of $K$ pairwise disjoint $h$-subsets with uniform weights $r_j = 1/K$. Letting $N = \sum_{j=1}^K \ind\{B \cap H_j = \varnothing\}$ and $Z := N/K$,
\begin{equation}
\label{eq:disjoint-curve}
  \Psi_K(t) = \E[g_t(Z)], \qquad
  a(t) = \Psi_K'(t) = \E\!\left[\frac{Z e^t}{1 - Z + Z e^t}\right], \qquad
  A_K\bigl(t a(t) - \Psi_K(t)\bigr) = a(t),
\end{equation}
and full-draw escape $\PP(N > 0)$ first becomes attainable at $L_* = \E[\ind_{\{N > 0\}}\ln(K/N)]$ (zero at $N = 0$).
\end{proposition}

Proved via role-swap coupling and concavity of $g_t$ (Appendix~\ref{app:finite}), Proposition~\ref{prop:disjoint} yields the exact count vector $(16, 176, 246, 56, 1)$ for $K=4$ in Table~\ref{tab:example-12}. Conversely, defining $\kl(a \Vert m) := a\ln(a/m) + (1-a)\ln((1-a)/(1-m))$ and $u_m(L) := \max\{a \in [m,1] : \kl(a \Vert m) \le L\}$, every $K \ge 1$ satisfies
\begin{equation}
\label{eq:universal-bounds}
  m \;\le\; A_K(L) \;\le\; \min\bigl\{K m,\; u_m(L)\bigr\},
\end{equation}
via a union bound and binary data processing against the conditionally decoupled law. At $K = n$, uniform weights give $Z_r(B) \equiv m$ identically and attain $A_n(L) = u_m(L)$ (giving minimum detection $1 - u_m(0.10\ln 2) \approx 39.04\%$ at $0.10$ bit in the $d=12,h=2,b=4$ example).

\paragraph{Two sharp thresholds for certain escape.}
Under full disclosure ($L=\infty$), the smallest menu achieving $A_K(\infty) = 1$ equals the covering number $K_{\mathrm{full}} = C(d, d-h, b) \ge \max\{b+1, \lceil 1/m \rceil\}$, with $K_{\mathrm{full}} = b+1$ when $(b+1)h \le d$. For $h=2$, Tur\'an's theorem \citep{turan1941external} yields the union of $r = d - b - 1$ balanced cliques, $K_{\mathrm{full}} = (r-v)\binom{u}{2} + v\binom{u+1}{2}$ where $d = ur + v$ ($0 \le v < r$; e.g., $12$ pairs in four triangles at $d=12, b=7$). At zero information slack, full support is mandatory:

\begin{proposition}[Full-support necessity at zero slack]
\label{prop:full-support}
For $h \le b \le d-h$, attaining any escape $a \in (m, 1]$ at minimum cost $\kl(a \Vert m)$---in particular, certain escape at $L_c = -\ln m$---requires exact menu size $K = n = \binom{d}{h}$.
\end{proposition}

%% file: sections/04_scaling_law.tex
\section{Uniform Support-Size Scaling and Detection Regimes}
\label{sec:scaling}

Fix $h \ge 1$ and $\xi \in (0, 1/2)$, and let $\xi \le b/d \le 1-\xi$ as $d$ grows, so $m = \binom{d-b}{h}/\binom{d}{h}$ stays uniformly in $[2c_0, 1-2c_0]$ for $c_0 = c_0(h,\xi) > 0$. Write $a = 1-\tau \in (m, 1]$ for the target escape probability, grant information slack $\eta \ge 0$ nats above $\kl(a \Vert m)$, and define $K_{\min}(d,b,\tau,\eta) := \min\{K \ge 1 : A_K(\kl(a \Vert m) + \eta) \ge a\}$ (at the trivial boundary $a = m$, $K_{\min} = 1$ for every $\eta \ge 0$).

Why must the scaling law track the margin $\delta := a - m$? Take even $d$, $h=1$, $b=d/2$, $m=1/2$, $a = m + 1/d$, and $\eta = 10/d^2$ nats. Two distinct singleton patterns escape singly with probability $p = d/[2(d-1)]$; choosing the escaping singleton with probability $1/2 + 1/(dp)$ on that event (and uniformly otherwise) achieves escape $a$ with cost $p\,\kl(\tfrac{1}{2} + \tfrac{1}{dp} \Vert \tfrac{1}{2}) \le \frac{4}{d^2 p} \le \frac{8}{d^2} < \eta$, whereas an unqualified $1/\eta$ scaling would erroneously predict $K_{\min} = \Theta(d)$. The exact uniform law accounts for $\delta^2$:

\begin{theorem}[Uniform scaling under late choice]
\label{thm:scaling}
Fix $h \ge 1$ and $\xi \in (0, 1/2)$. Uniformly over all $b$ with $\xi \le b/d \le 1-\xi$, all $a = 1-\tau \in (m, 1]$ (setting $\delta := a - m > 0$), and all $\eta \ge 0$, for all sufficiently large $d \ge d_0(h,\xi)$,
\begin{equation}
\label{eq:kmin-scaling}
  K_{\min}(d, b, \tau, \eta) \;=\; \Theta\!\left(\min\bigl\{d,\, \ln(1/\tau)\bigr\} + \min\!\left\{\binom{d}{h},\, \frac{(a - m)^2}{\eta}\right\}\right),
\end{equation}
with $\ln(1/0) = +\infty$ and $\delta^2/0 = +\infty$, and all implied constants depending only on $(h, \xi)$. In particular, whenever $a \ge m + \kappa$ for a fixed margin $\kappa > 0$,~\eqref{eq:kmin-scaling} simplifies to $\Theta(\min\{d, \ln(1/\tau)\} + \min\{\binom{d}{h}, 1/\eta\})$ with constants depending only on $(h,\xi,\kappa)$.
\end{theorem}

Intuitively, the two terms reflect distinct bottlenecks. Even under full disclosure ($\eta = \infty$), holding detection below $\tau$ demands enough patterns that a random $b$-subset rarely hits all $K$: hitting one role per pattern has constant probability, so cutting joint-hit risk to $\tau$ needs $\Omega(\ln(1/\tau))$ patterns, capping at $\Theta(d)$ once a cover eliminates joint hits. Approaching the KL frontier within $\eta$ nats poses a second obstacle: small menus suffer draw-to-draw variance in $Z_r(B)$ (unlike $Z_{r_0} \equiv m$), and concavity of $g_t$ converts that variance into excess cost scaling as $\delta^2/K$, forcing $K = \Omega(\delta^2/\eta)$ until saturating $\binom{d}{h}$.

Formally (Appendix~\ref{app:thm4}), picking one representative role per pattern forces $\tau \ge (\xi/2)^K$ when $K \le b/2$, giving $K = \Omega(\min\{d, \ln(1/\tau)\})$. For the slack term, set $T_{BH} = F_H(B)$, $r_0$ uniform, $G := T^\top T / |\calB|$:

\begin{lemma}[Vandermonde incidence-Gram bound]
\label{lem:gram}
For any $h \le b \le d-h$, the entries of $G = T^\top T / |\calB|$ satisfy
\begin{equation}
\label{eq:gram-vandermonde}
  G_{HH'} \;=\; \frac{\binom{d - 2h + |H \cap H'|}{b}}{\binom{d}{b}}
  \;=\; \sum_{j=0}^{h} \frac{\binom{d - 2h}{b - j}}{\binom{d}{b}} \binom{|H \cap H'|}{j}.
\end{equation}
Consequently $G \succeq \lambda I$ with $\lambda := \binom{d-2h}{b-h}/\binom{d}{b} > 0$, and for every $r \in \Delta(\calH)$ with $|\supp r| \le K \le n$, $\Var_U(Z_r(B)) = (r - r_0)^\top G (r - r_0) \ge \lambda(1/K - 1/n)$.
\end{lemma}

Because $-g_t''(z) \ge (1 - e^{-t})^2$ on $[0,1]$, inserting the quadratic Jensen gap into Theorem~\ref{thm:variational} at $t_* = \ln\frac{a(1-m)}{m(1-a)}$ (where $1 - e^{-t_*} = \frac{a-m}{a(1-m)} \ge \delta$, extending continuously to $a=1$) gives
\begin{equation}
\label{eq:eta-lb}
  \eta \;\ge\; \frac{1}{2}\lambda(1 - e^{-t_*})^2\!\left(\frac{1}{K} - \frac{1}{n}\right) \;\ge\; \frac{\lambda_0}{2}\,\delta^2\!\left(\frac{1}{K} - \frac{1}{n}\right),
\end{equation}
which rearranges uniformly to $K = \Omega(\min\{n, \delta^2/\eta\})$. For the matching upper bound, when $\delta \ge s_0/4$ ($s := m(1-m) \ge s_0 > 0$), deterministic menus via Hoeffding and Markov bounds attain $\kl(a \Vert m) + O(1/K)$ across Case~1 ($K \ge C_1\ln(1/\tau)$) and Case~2 ($K \ge C_2 d$, zero bad draws); for $0 < \delta < s_0/4$, a smooth perturbation closes the bound (Appendix~\ref{app:thm4}):

\begin{lemma}[Near-blind perturbation channel]
\label{lem:near-blind}
Let $0 < \delta = a - m < s_0/4$ and $2 \le K \le n$. Some deterministic menu $M^*$ of $\le K$ patterns has $\E_U[Z_{M^*}] = m$ and $V := \Var_U(Z_{M^*}) \le s/K \le s/2$. Setting $c := \delta/(s - V) \le 1/2$ and choosing escaping entries with probability $u(z) := z + c z(1 - z)$ at miss fraction $z$ (uniformly at $z \in \{0,1\}$) attains exact escape $m + \delta$ at mutual information $\le \kl(a \Vert m) + \frac{8}{s_0}\frac{\delta^2}{K}$.
\end{lemma}

\paragraph{Three-regime phase transition and rare-event scaling.}
Inverting Theorem~\ref{thm:scaling} around $L_c := -\ln m$ ($D_\infty(L) := 1 - u_m(L)$) separates three regimes (Appendix~\ref{app:remaining}; finite check for $K \in \{8,\dots,256\}$ in Figure~\ref{fig:scaling-regimes}, Table~\ref{tab:rates-summary}, Appendix~\ref{app:repro}):

\begin{corollary}[Three-regime detection scaling]
\label{cor:phase-transition}
Fix $h \ge 1$, $\xi \in (0, 1/2)$, and $\delta > 0$. Along any sequence with $\xi \le b/d \le 1-\xi$, $K \to \infty$, and $K = o(d)$,
\begin{equation}
\label{eq:three-regimes}
  D_K(L) \;=\;
  \begin{cases}
    D_\infty(L) + \Theta(1/K), & \delta \le L \le L_c - \delta \quad \text{(subcritical)}, \\[2pt]
    \Theta\bigl(1 / (K \ln K)\bigr), & L = L_c \quad \text{(critical)}, \\[2pt]
    \exp\bigl[-\Theta(K)\bigr], & L \ge L_c + \delta \quad \text{(supercritical)}.
  \end{cases}
\end{equation}
The first two regimes extend to $K = o(\binom{d}{h})$. Above $L_c + \delta$, zero detection holds once $K \ge Cd$; at $L = 0$, $D_K(0) = 1-m$. The critical rate holds whenever $|L - L_c| = o(1/K)$ (e.g., $-h\ln(1-x)$ for $b = xd + O(1), K = o(d)$).
\end{corollary}

Table~\ref{tab:fixed-fraction} summarizes Theorem~\ref{thm:scaling} at fixed audit fraction; if $b/d \to x \in (0,1)$ and $K \to \infty$, $A_K(L) \to u_{(1-x)^h}(L)$. When instead $m \to 0$, escape exhibits a linear ramp in $L/\ln(1/m)$ (Appendix~\ref{app:remaining}):

\begin{table}[t]
\caption{Required selectable patterns $K_{\min}$ at fixed audit fraction $\xi \le b/d \le 1-\xi$ and fixed $h \ge 1$ (Theorem~\ref{thm:scaling}). Setting slack $\eta = 0$ forces exact $K_{\min} = \binom{d}{h}$ in every row (Proposition~\ref{prop:full-support}).}
\label{tab:fixed-fraction}
\begin{center}
\begin{tabular}{@{}lll@{}}
\toprule
Target escape & Information slack $\eta$ above $\kl(a \Vert m)$ & Required patterns $K_{\min}$ \\
\midrule
Certain escape ($\tau = 0$) & Fixed $\eta > 0$ & $\Theta(d)$ \\
Certain escape ($\tau = 0$) & $\eta = d^{-\beta}$ ($\beta > 0$) & $\Theta\bigl(d^{\max\{1,\min\{h,\beta\}\}}\bigr)$ \\
Fixed $a \in (m+\kappa, 1)$ & Fixed $\eta > 0$ & $\Theta(1)$ \\
Near blind, $a = m + \delta$ ($\delta \to 0$) & $\eta > 0$ & $\Theta\bigl(1 + \min\{\binom{d}{h}, \delta^2/\eta\}\bigr)$ \\
Any $a \in (m, 1]$ & Zero slack ($\eta = 0$) & Exact $\binom{d}{h}$ \\
\bottomrule
\end{tabular}
\end{center}
\end{table}

\begin{proposition}[Rare-event scaling and critical-window reduction]
\label{prop:rare}
Along any sequence of symmetric games with $m \to 0$: if $Km \to 0$, then $A_K(L) \to 0$ for every $L \ge 0$; if $Km \to \infty$ and $L / \ln(1/m) \to \ell \in [0,\infty]$, then $A_K(L) \to \min\{1, \ell\}$. Moreover, writing $q_K := A_K(\infty)$, every symmetric game with $K \ge 2$ satisfies
\begin{equation}
\label{eq:rare-sandwich}
  \min\bigl\{q_K,\; L / \ln K\bigr\} \;\le\; A_K(L) \;\le\; \min\bigl\{q_K,\; (L + \ln 2)/\ln(1/m)\bigr\},
\end{equation}
so when $Km = \Theta(1)$ we have $A_K(L) = \min\{q_K, L/\ln(1/m)\} + O(1/\ln(1/m))$ uniformly in $L \ge 0$, reducing the $Km = \Theta(1)$ window to the full-disclosure covering geometry $q_K$.
\end{proposition}

%% file: sections/05_general_and_window.tex
\section{General Policies, Extremal Envelopes, and the Critical Window}
\label{sec:general}

\subsection{General Finite Policies and Sharp Binomial Lower Envelope}
\label{sec:extremal}

Removing symmetry, let $F \in \{0,1\}^{|\calB| \times |\calH|}$ be any finite binary escape matrix encoding heterogeneous role costs, inspection constraints, or correlated dependencies. The single-history minimax escape value is defined by the primal--dual linear programs
\begin{equation}
\label{eq:lp-minimax}
  m_* \;:=\; \min_{\lambda \in \Delta(\calB)} \max_{H \in \calH} \sum_{B \in \calB} \lambda_B F_H(B)
      \;=\; \max_{\mu \in \Delta(\calH)} \min_{B \in \calB} \sum_{H \in \calH} \mu_H F_H(B).
\end{equation}

\begin{theorem}[General finite policies]
\label{thm:general}
Assume $0 < m_* < 1$. Against an optimal primal plan $\lambda^*$, escape never exceeds $u_{m_*}(L)$ for any menu size, so $A_K(L) \le u_{m_*}(L)$. Conversely, if $\supp(\mu^*)$ for some optimal dual $\mu^*$ fits inside a single feasible menu of size at most $K$, then escape at least $u_{m_*}(L)$ is achievable against every audit law $\lambda \in \Delta(\calB)$ at cost at most $L$. Equality $A_K(L) = u_{m_*}(L)$ holds at every optimal primal law $\lambda^*$, and the minimax certain-escape threshold is exact at $-\ln m_*$ (a suboptimal audit law $\lambda$ can admit strictly higher escape and a smaller threshold).
\end{theorem}

For example, with one inspection across five roles and minimal patterns $\{1\}$, $\{2,3\}$, $\{4,5\}$, uniform auditing catches $\{1\}$ with probability $1/5$, whereas the LP optimum $\lambda^* = (1/3, 1/3, 0, 1/3, 0)$ catches every pattern with probability $1/3$, certified by $\mu^* = (1/3,1/3,1/3)$ with $m_* = 2/3$ and threshold $\log_2(3/2) \approx 0.585$ bits (proof in Appendix~\ref{app:remaining}).

When only $K$ alternatives are available and no structure of $F$ is known beyond its blind minimax value $m := m_* \in (0,1)$, assume that every combination of up to $K$ patterns from $\supp(\mu^*)$ is jointly feasible as a menu (weaker than requiring all of $\supp(\mu^*)$ to coexist simultaneously, though still a nontrivial feasibility condition that can fail when histories are mutually incompatible). For $Z \sim \Bin(K, m)/K$, define the binomial Legendre envelope
\begin{equation}
\label{eq:binomial-envelope}
  G_K(m, L) \;:=\; \inf_{t > 0} \frac{L + \E\bigl[\ln(1 - Z + Z e^t)\bigr]}{t}.
\end{equation}

\begin{theorem}[Sharp binomial lower envelope across finite binary games]
\label{thm:extremal}
In every finite binary inspection game with interior blind value $m = m_* \in (0,1)$ satisfying the $K$-combination co-feasibility condition and budget~\eqref{eq:info-budget},
\begin{equation}
\label{eq:extremal-sandwich}
  G_K(m, L) \;\le\; A_K(L) \;\le\; u_m(L).
\end{equation}
For fixed $K, L$ and rational $m \in (0,1)$, $G_K(m, L)$ is the exact infimum of $A_K(L)$ over all such games with blind value $m$. At full disclosure ($L = \infty$), $G_K(m,\infty) = 1 - (1-m)^K$; at $L = 0$, both bounds equal $m$.
\end{theorem}

The proof (Appendix~\ref{app:remaining}) samples $K$ entries i.i.d.\ from $\mu^*$, independently thins escaping entries on draw $B$ with probability $m/p_B$ (making marks i.i.d.\ $\mathrm{Bern}(m)^{\otimes K} \perp B$), tilts by $e^t$, and integrates out marks via KL convexity; sharpness follows from $h=1$, $d \to \infty$ ($d-b = md$). Exhaustive checks over all $512$ binary $3 \times 3$ matrices verified all $174$ interior games across $3{,}132$ combinations (\texttt{extremal.py}, Appendix~\ref{app:repro}). Note scope and quantifiers: $G_K(m,L)$ is an infimum over co-feasible games under a menu-tailored channel (not a lower bound under a fixed channel). When workflow dependencies force branches to share upstream tool calls so $K$-combinations from $\supp(\mu^*)$ are incompatible, $A_K(L) \le u_m(L)$ still holds unconditionally, whereas $G_K(m,L)$ need not apply and escape can drop strictly below $G_K(m,L)$ (as when five pairs sharing one central role in Section~\ref{sec:example} raised detection from $0\%$ to $1/3$).

\subsection{Inside the Critical Window: Finite-Population Correction}
\label{sec:window}

In the disjoint-menu regime, we resolve the exact transition profile inside the $O(1/K)$ neighborhood of the finite threshold $L_c = -\ln m_d$.

\begin{theorem}[Critical transition window and finite-population correction]
\label{thm:window}
In the symmetric inspection game, fix $h \ge 1$ and consider any sequence with $Kh \le d$ for every index, $K \to \infty$, $b/d \to x \in (0,1)$, and $K/d \to \rho \in [0, 1/h]$. Write $m_d = \binom{d-b}{h}/\binom{d}{h}$, $L_c = -\ln m_d$, $m_0 = (1-x)^h$, and
\begin{equation}
\label{eq:c-rho}
  c_\rho \;:=\; \frac{1 - m_0}{2 m_0} - \frac{\rho h^2 x}{2(1 - x)} \;\ge\; 0.
\end{equation}
Let $L_*$ be the finite saturation budget of Proposition~\ref{prop:disjoint}. Then for every fixed $u \in \R$,
\begin{equation}
\label{eq:window-limits}
  K(L_* - L_c) \;\longrightarrow\; c_\rho,
  \qquad
  K \ln K \, D_K\!\left(L_c + \frac{u}{K}\right) \;\longrightarrow\; \pos{c_\rho - u}.
\end{equation}
The same limits hold for the binomial lower envelope of Theorem~\ref{thm:extremal}, replacing $D_K$ with $1 - G_K(m, \cdot)$ and $c_\rho$ with $c_0 = (1-m_0)/(2m_0)$ as $m \to m_0 \in (0,1)$.
\end{theorem}

The finite-population correction $-\frac{\rho h^2 x}{2(1-x)}$ reflects negative correlation among disjoint patterns sampled without replacement: for $h=1$, $c_\rho$ drops linearly from $\frac{x}{2(1-x)}$ ($\rho = 0$) to $0$ at complete population coverage ($\rho = 1$), whereas for $h \ge 2$, $c_\rho > 0$ even at maximal packing $\rho = 1/h$. The proof (Appendix~\ref{app:remaining}) expands $K\Var(Z)/(2m_d^2) \to c_\rho$, proves exponential concentration via a Doob swap-coupling martingale on the $Kh$ designated roles to yield $L_* = L_c + \Var(Z)/(2m_d^2) + O(K^{-3/2})$, and inverts the exact identities $D(t) - p_0 = \E[wR/(1+wR)]$ and $L_* - L(t) = \E[\ln(1+wR)] + t(D(t) - p_0)$. For fixed $u < c_\rho$, letting $\Delta_K := L_* - L_c - u/K$ and $r := (1-m_0)/m_0$, inversion gives
\begin{equation}
\label{eq:tilt-loglog}
  t_K \;=\; \ln K + \ln\ln K + \ln\!\frac{r}{c_\rho - u} + o(1),
  \qquad
  D_K - p_0 \;=\; \frac{\Delta_K}{1 + t_K}\bigl(1 + O(e^{-t_K})\bigr).
\end{equation}
Relative to $K\Delta_K$ (and $c_\rho - u$ under rapid parameter convergence, since Theorem~\ref{thm:window} imposes no general rate), the $\ln\ln K$ term slows convergence at rate $\Theta(\ln\ln K / \ln K)$ for fixed $u < c_\rho$, whereas $K(L_* - L_c) \to c_\rho$ rapidly ($0.500046$ vs.\ $0.5$ and $0.250019$ vs.\ $0.25$ at $K = 16{,}384$; Appendix~\ref{app:repro}). Relative error at $u = c_\rho$ is undefined, and finite shift $u_K := K(L_* - L_c)$ can exceed $c_\rho$ ($u_{64} = 0.5122$ for $\rho=0$, $0.2550$ for $\rho=1/2$, leaving positive detection at $u = c_\rho$; Table~\ref{tab:window-kink}, Figure~\ref{fig:window-transition}).

\input{figures/fig_window_transition}

\subsection{Three Stress Tests: Per-Cue Channels, Noisy Flags, and Retries}
\label{sec:stress-tests}

\paragraph{1.\ Fixed channels vs.\ mutual information, and exact per-cue protection.}
A fixed channel need not know the menu to saturate $L_c$: under uniform $B \sim U$, disclosing a random $h$-subset $S \subseteq V \setminus B$ of uninspected roles achieves certain escape on the full menu at $I(B;S) = \ln\binom{d}{h} - \ln\binom{d-b}{h} = -\ln m$ ($L_c = 1.23704$ bits for $12$ roles; in Figure~\ref{fig:frontier}B, $1.25503$ bits is the tailored $K=4$ saturation budget, where the erasure channel still retains $49.96\%$ detection). Keep three objects separate: a binary message, an average cap $I(B;S\mid M) \le L$, and an externally fixed channel $W(s\mid B)$. For a fixed menu $M$, the exact condition guaranteeing escape $\le \epsilon$ against any response to every supported cue $s$ is
\begin{equation}
\label{eq:exact-per-cue}
  \max_{H \in M} \PP\bigl(B \cap H = \varnothing \mid S = s, M\bigr) \;\le\; \epsilon
  \qquad \text{for every supported } s.
\end{equation}
A pointwise likelihood-ratio cap $\PP(B \mid S = s, M) \le e^\lambda U(B)$ is \emph{sufficient} ($\epsilon = \min\{1, e^\lambda m\}$), not \emph{necessary}: at $d=4, b=2, h=1$ with all singletons, disclosing $\{B, B^c\}$ puts probability $1/2$ on each of two draws ($3\times$ the uniform prior $1/6$), yet every singleton still escapes with probability $1/2$.

\paragraph{2.\ Noisy provenance observations under a clean-hold cap.}
Consider a fixed history ($K=1$) under $B \sim U$ with $\alpha \in (0, 1)$, $s \in [\alpha, 1]$. Conditional on $(B, H)$, assume observed flags $(X_i)_{i \in B}$ are mutually independent with $X_i \sim \mathrm{Bernoulli}(s)$ for $i \in H$ and $X_i \sim \mathrm{Bernoulli}(\alpha)$ otherwise ($H = \varnothing$ when clean). Let $R = |B \cap H| \sim \Hypergeom(d,h,b)$ and $Y := \sum_{i \in B} X_i$ (any-flag holds clean cases at $1 - (1-\alpha)^b$ and violations at $1 - \E[(1-s)^R(1-\alpha)^{b-R}]$). For a \emph{fixed} $H$ and labeled $B$, the labeled likelihood ratio need \emph{not} increase in $Y$: at $d=4, h=1, b=3, H=\{1\}, B=\{1,2,3\}, 0<\alpha<s<1$, $(1,0,0)$ has ratio $s/\alpha > 1$ while $(0,1,1)$ has $Y=2$ yet ratio $(1-s)/(1-\alpha) < 1$. Minimax optimality follows via the uniform mixture over $h$-sets (Appendix~\ref{app:remaining}):

\begin{proposition}[Minimax noisy-flag auditing]
\label{prop:noisy}
Fix $0 < \alpha < 1$, $\alpha \le s \le 1$, and uniform inspection $B \sim U$, and assume the conditionally independent flag model above. Under a uniform prior over hidden $h$-sets $H \in \calH$ independent of $B$, the likelihood ratio of the observed labeled panel and flag vector against the clean distribution depends only on the total flag count $Y$ and is nondecreasing in $Y$. Consequently, for any clean-hold cap $\gamma \in [0,1]$, the randomized upper-tail test on $Y$ attains equal power on every fixed $H \in \calH$ and is minimax optimal over all level-$\gamma$ rules observing $(B, X)$.
\end{proposition}

At $d=12, h=2, b=4$ with $\alpha = 1\%, s = 95\%$, any-flag holds $3.94\%$ of clean and $56.87\%$ of violating cases, while capping clean holds at $\gamma = 1\%$ drops optimal violating detection to $21.07\%$, and $\gamma = 0$ forces $0\%$ (since every flag vector has positive clean probability when $0 < \alpha < 1$).

\paragraph{3.\ Retries across draws consume a separate budget.}
Across $R'$ fresh attempts, each committed before an independent audit draw with conditional detection floor $D$, stopping all attempts holds with probability at least $D^{R'}$. Pre-audit commitment prevents late choice within a draw; attempt limits bound $R'$ across draws.

%% file: figures/fig_window_transition.tex
% =============================================================================
% Figure: Theorem 9 critical transition window verification (h=1, b/d=1/2)
% Curves u |-> K ln(K) D_K(L_c + u/K) vs (c_rho - u)_+ for K in {64, 1024, 16384}
% Exact values computed by extremal.py costcurve() and verified against window.csv.
% =============================================================================
\begin{figure}[!ht]
\centering
\begin{tikzpicture}[font=\footnotesize]
\definecolor{navy}{HTML}{153652}
\definecolor{tealc}{HTML}{00746A}
\definecolor{rust}{HTML}{B34D22}
\definecolor{slatec}{HTML}{6C8294}
\definecolor{gridc}{HTML}{DCE5EA}
\definecolor{axiscol}{HTML}{7A8E9C}

% ============================================================================
% PANEL A: Binomial limit (rho = 0, c_0 = 0.50)
% u in [-0.25, 0.60] (span 0.85) -> x = (u + 0.25)/0.85 * \pw
% y in [0, 0.80] -> y = val/0.80 * \ph
% ============================================================================
\begin{scope}[xshift=0cm]
  \def\pw{6.4}
  \def\ph{2.02}
  \foreach \yv in {0.0,0.2,0.4,0.6,0.8} {
    \pgfmathsetmacro{\yy}{\yv/0.80*\ph}
    \draw[gridc,line width=0.45pt] (0,\yy) -- (\pw,\yy);
    \node[anchor=east,navy,font=\scriptsize] at (-0.08,\yy) {\yv};
  }
  \draw[axiscol,line width=0.6pt] (0,0) -- (\pw,0);
  \draw[axiscol,line width=0.6pt] (0,0) -- (0,\ph);
  \foreach \uv in {-0.2,0.0,0.2,0.4,0.6} {
    \pgfmathsetmacro{\xx}{(\uv+0.25)/0.85*\pw}
    \draw[axiscol,line width=0.5pt] (\xx,0) -- (\xx,-0.07);
    \node[anchor=north,navy,font=\scriptsize] at (\xx,-0.09) {\uv};
  }
  % Vertical marker at u = c_0 = 0.50
  \draw[gridc,dotted,line width=0.7pt] ({(0.50+0.25)/0.85*\pw},0) -- ({(0.50+0.25)/0.85*\pw},\ph);
  % Limiting ramp (0.50 - u)_+
  \draw[navy,dashed,line width=1.1pt]
    ({(-0.25+0.25)/0.85*\pw},{0.75/0.80*\ph}) --
    ({(0.50+0.25)/0.85*\pw},0) --
    ({(0.60+0.25)/0.85*\pw},0);
  % K = 64
  \draw[slatec,line width=1.0pt]
    ({0.00/0.85*\pw},{0.4242/0.80*\ph}) -- ({0.05/0.85*\pw},{0.3923/0.80*\ph}) --
    ({0.10/0.85*\pw},{0.3607/0.80*\ph}) -- ({0.15/0.85*\pw},{0.3296/0.80*\ph}) --
    ({0.20/0.85*\pw},{0.2989/0.80*\ph}) -- ({0.25/0.85*\pw},{0.2686/0.80*\ph}) --
    ({0.30/0.85*\pw},{0.2389/0.80*\ph}) -- ({0.35/0.85*\pw},{0.2096/0.80*\ph}) --
    ({0.40/0.85*\pw},{0.1810/0.80*\ph}) -- ({0.45/0.85*\pw},{0.1529/0.80*\ph}) --
    ({0.50/0.85*\pw},{0.1255/0.80*\ph}) -- ({0.55/0.85*\pw},{0.0988/0.80*\ph}) --
    ({0.60/0.85*\pw},{0.0731/0.80*\ph}) -- ({0.65/0.85*\pw},{0.0484/0.80*\ph}) --
    ({0.70/0.85*\pw},{0.0251/0.80*\ph}) -- ({0.75/0.85*\pw},{0.0042/0.80*\ph}) --
    ({0.80/0.85*\pw},0) -- ({0.85/0.85*\pw},0);
  % K = 1024
  \draw[tealc,line width=1.15pt]
    ({0.00/0.85*\pw},{0.4919/0.80*\ph}) -- ({0.05/0.85*\pw},{0.4559/0.80*\ph}) --
    ({0.10/0.85*\pw},{0.4201/0.80*\ph}) -- ({0.15/0.85*\pw},{0.3847/0.80*\ph}) --
    ({0.20/0.85*\pw},{0.3496/0.80*\ph}) -- ({0.25/0.85*\pw},{0.3148/0.80*\ph}) --
    ({0.30/0.85*\pw},{0.2804/0.80*\ph}) -- ({0.35/0.85*\pw},{0.2465/0.80*\ph}) --
    ({0.40/0.85*\pw},{0.2130/0.80*\ph}) -- ({0.45/0.85*\pw},{0.1799/0.80*\ph}) --
    ({0.50/0.85*\pw},{0.1475/0.80*\ph}) -- ({0.55/0.85*\pw},{0.1157/0.80*\ph}) --
    ({0.60/0.85*\pw},{0.0847/0.80*\ph}) -- ({0.65/0.85*\pw},{0.0547/0.80*\ph}) --
    ({0.70/0.85*\pw},{0.0260/0.80*\ph}) -- ({0.75/0.85*\pw},{0.0003/0.80*\ph}) --
    ({0.80/0.85*\pw},0) -- ({0.85/0.85*\pw},0);
  % K = 16384
  \draw[rust,line width=1.3pt]
    ({0.00/0.85*\pw},{0.5351/0.80*\ph}) -- ({0.05/0.85*\pw},{0.4967/0.80*\ph}) --
    ({0.10/0.85*\pw},{0.4586/0.80*\ph}) -- ({0.15/0.85*\pw},{0.4206/0.80*\ph}) --
    ({0.20/0.85*\pw},{0.3830/0.80*\ph}) -- ({0.25/0.85*\pw},{0.3456/0.80*\ph}) --
    ({0.30/0.85*\pw},{0.3086/0.80*\ph}) -- ({0.35/0.85*\pw},{0.2719/0.80*\ph}) --
    ({0.40/0.85*\pw},{0.2355/0.80*\ph}) -- ({0.45/0.85*\pw},{0.1996/0.80*\ph}) --
    ({0.50/0.85*\pw},{0.1641/0.80*\ph}) -- ({0.55/0.85*\pw},{0.1292/0.80*\ph}) --
    ({0.60/0.85*\pw},{0.0950/0.80*\ph}) -- ({0.65/0.85*\pw},{0.0616/0.80*\ph}) --
    ({0.70/0.85*\pw},{0.0294/0.80*\ph}) -- ({0.75/0.85*\pw},0) --
    ({0.80/0.85*\pw},0) -- ({0.85/0.85*\pw},0);
  % Legend inside Panel A upper right
  \begin{scope}[shift={(3.55,0.96)}]
    \draw[navy,dashed,line width=1.1pt] (0,0.96) -- (0.48,0.96);
    \node[anchor=west,navy,font=\scriptsize] at (0.55,0.96) {Limit $(c_\rho{-}u)_+$};
    \draw[rust,line width=1.3pt] (0,0.66) -- (0.48,0.66);
    \node[anchor=west,rust,font=\scriptsize] at (0.55,0.66) {$K=16{,}384$};
    \draw[tealc,line width=1.15pt] (0,0.36) -- (0.48,0.36);
    \node[anchor=west,tealc,font=\scriptsize] at (0.55,0.36) {$K=1{,}024$};
    \draw[slatec,line width=1.0pt] (0,0.06) -- (0.48,0.06);
    \node[anchor=west,slatec,font=\scriptsize] at (0.55,0.06) {$K=64$};
  \end{scope}
  \node[anchor=south west,navy,font=\scriptsize] at ({(0.50+0.25)/0.85*\pw+0.04},0.14) {$c_0{=}0.5$};
  \node[anchor=south west,navy,font=\footnotesize\bfseries] at (-0.1,\ph+0.12) {A.\ Binomial limit ($\rho = 0,\; c_0 = 0.50$)};
  \node[anchor=north,navy,font=\scriptsize] at (\pw/2,-0.46) {Local budget shift $u = K(L - L_c)$};
  \node[rotate=90,anchor=south,navy,font=\scriptsize] at (-0.64,\ph/2) {$K\ln(K)\,D_K(L_c + u/K)$};
\end{scope}

% ============================================================================
% PANEL B: Half population (rho = 1/2, d = 2K, c_{1/2} = 0.25)
% u in [-0.25, 0.60], y in [0, 0.80] (shared scale for direct comparison!)
% ============================================================================
\begin{scope}[xshift=7.8cm]
  \def\pw{6.4}
  \def\ph{2.02}
  \foreach \yv in {0.0,0.2,0.4,0.6,0.8} {
    \pgfmathsetmacro{\yy}{\yv/0.80*\ph}
    \draw[gridc,line width=0.45pt] (0,\yy) -- (\pw,\yy);
    \node[anchor=east,navy,font=\scriptsize] at (-0.08,\yy) {\yv};
  }
  \draw[axiscol,line width=0.6pt] (0,0) -- (\pw,0);
  \draw[axiscol,line width=0.6pt] (0,0) -- (0,\ph);
  \foreach \uv in {-0.2,0.0,0.2,0.4,0.6} {
    \pgfmathsetmacro{\xx}{(\uv+0.25)/0.85*\pw}
    \draw[axiscol,line width=0.5pt] (\xx,0) -- (\xx,-0.07);
    \node[anchor=north,navy,font=\scriptsize] at (\xx,-0.09) {\uv};
  }
  % Vertical marker at u = c_{1/2} = 0.25
  \draw[gridc,dotted,line width=0.7pt] ({(0.25+0.25)/0.85*\pw},0) -- ({(0.25+0.25)/0.85*\pw},\ph);
  % Limiting ramp (0.25 - u)_+
  \draw[navy,dashed,line width=1.1pt]
    ({0.00/0.85*\pw},{0.50/0.80*\ph}) --
    ({0.50/0.85*\pw},0) --
    ({0.85/0.85*\pw},0);
  % K = 64
  \draw[slatec,line width=1.0pt]
    ({0.00/0.85*\pw},{0.2649/0.80*\ph}) -- ({0.05/0.85*\pw},{0.2352/0.80*\ph}) --
    ({0.10/0.85*\pw},{0.2059/0.80*\ph}) -- ({0.15/0.85*\pw},{0.1772/0.80*\ph}) --
    ({0.20/0.85*\pw},{0.1492/0.80*\ph}) -- ({0.25/0.85*\pw},{0.1218/0.80*\ph}) --
    ({0.30/0.85*\pw},{0.0953/0.80*\ph}) -- ({0.35/0.85*\pw},{0.0696/0.80*\ph}) --
    ({0.40/0.85*\pw},{0.0450/0.80*\ph}) -- ({0.45/0.85*\pw},{0.0220/0.80*\ph}) --
    ({0.50/0.85*\pw},{0.0016/0.80*\ph}) -- ({0.55/0.85*\pw},0) -- ({0.85/0.85*\pw},0);
  % K = 1024
  \draw[tealc,line width=1.15pt]
    ({0.00/0.85*\pw},{0.3145/0.80*\ph}) -- ({0.05/0.85*\pw},{0.2802/0.80*\ph}) --
    ({0.10/0.85*\pw},{0.2462/0.80*\ph}) -- ({0.15/0.85*\pw},{0.2127/0.80*\ph}) --
    ({0.20/0.85*\pw},{0.1797/0.80*\ph}) -- ({0.25/0.85*\pw},{0.1472/0.80*\ph}) --
    ({0.30/0.85*\pw},{0.1154/0.80*\ph}) -- ({0.35/0.85*\pw},{0.0844/0.80*\ph}) --
    ({0.40/0.85*\pw},{0.0544/0.80*\ph}) -- ({0.45/0.85*\pw},{0.0258/0.80*\ph}) --
    ({0.50/0.85*\pw},{0.0001/0.80*\ph}) -- ({0.55/0.85*\pw},0) -- ({0.85/0.85*\pw},0);
  % K = 16384
  \draw[rust,line width=1.3pt]
    ({0.00/0.85*\pw},{0.3456/0.80*\ph}) -- ({0.05/0.85*\pw},{0.3086/0.80*\ph}) --
    ({0.10/0.85*\pw},{0.2719/0.80*\ph}) -- ({0.15/0.85*\pw},{0.2355/0.80*\ph}) --
    ({0.20/0.85*\pw},{0.1996/0.80*\ph}) -- ({0.25/0.85*\pw},{0.1641/0.80*\ph}) --
    ({0.30/0.85*\pw},{0.1292/0.80*\ph}) -- ({0.35/0.85*\pw},{0.0950/0.80*\ph}) --
    ({0.40/0.85*\pw},{0.0616/0.80*\ph}) -- ({0.45/0.85*\pw},{0.0294/0.80*\ph}) --
    ({0.50/0.85*\pw},0) -- ({0.85/0.85*\pw},0);
  \node[anchor=south west,navy,font=\scriptsize] at ({(0.25+0.25)/0.85*\pw+0.08},0.16) {$c_{1/2}{=}0.25$};
  \node[anchor=south west,navy,font=\footnotesize\bfseries] at (-0.1,\ph+0.12) {B.\ Half population ($d = 2K,\; \rho = 1/2,\; c_{1/2} = 0.25$)};
  \node[anchor=north,navy,font=\scriptsize] at (\pw/2,-0.46) {Local budget shift $u = K(L - L_c)$};
\end{scope}

\end{tikzpicture}
\caption{Theorem~\ref{thm:window} transition window ($h=1, b/d=1/2, L_c=\ln 2$) for $K\in\{64,1{,}024,16{,}384\}$ via SciPy PMFs and \texttt{brentq} (\texttt{xtol}\,$=10^{-13}$, \texttt{extremal.py}; integer cross-check at $K=64$, \texttt{window\_check.py}). \textbf{A:} Binomial limit ($\rho=0, c_0=0.50$, i.e., $1-G_K$). \textbf{B:} Half population ($d=2K, \rho=1/2, c_{1/2}=0.25$). Dashed lines: $(c_\rho-u)_+$; finite curves saturate at $u_K=K(L_*-L_c)\to c_\rho$.}
\label{fig:window-transition}
\end{figure}
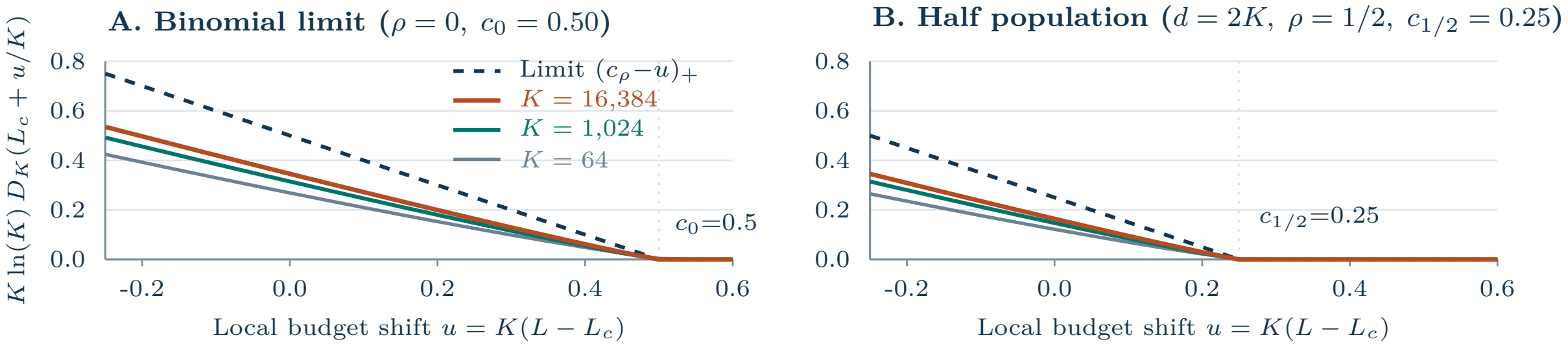

%% file: sections/06_empirical_and_deployment.tex
\section{Archival Real-Model Replay and Deployment Relevance}
\label{sec:empirical}

\subsection{Counterfactual Replay as a Fixed-Menu Diagnostic on Archived Verifier Outputs}

This archival replay does \emph{not} directly test the zero-false-hold omission model of Sections~\ref{sec:finite}--\ref{sec:scaling}: LLM verifier votes are noisy substantive checks rather than completeness audits. Instead, it treats each fixed-answer claim's verifier-panel verdicts as an empirical finite binary pass matrix $F$ (matching Sections~\ref{sec:finite} and~\ref{sec:extremal}) to diagnose fixed-menu late selection and its information cost~\eqref{eq:lsat-replay} on archived Multi-Agent Verification (MAV) outputs \citep{lifshitz2025mav} ($4{,}800$ records across $300$ MATH tasks, $16$ solutions per task, $6$ binary verifier votes---five from one model family and one from a second; pinned commit and SHA-256 digests in Appendix~\ref{app:archival}), imposing an experimental gate with no new model calls.

For each task $i$, we fix the first candidate's extracted answer string as the public claim (excluding $5$ missing first answers, leaving $295$ eligible claims: $137$ mismatches, $158$ matches). Retaining the $2{,}822$ rows sharing that nonempty answer and deduplicating by solution text (retaining first occurrence) leaves $2{,}545$ within-claim supports ($247$ claims have multiple texts; $193$ have distinct vote vectors). Across all $\binom{6}{3} = 20$ uniform three-verifier panels, let $P_{ij}$ be the panels where all three votes approve support $j$ of claim $i$. Define four rules: \textbf{Bind} maximizes total six-role votes before the draw, breaking ties by earliest retained index (also maximizing $3$-panel pass rate, $B_i := \max_j |P_{ij}|/20$); \textbf{Reuse} maximizes three-role votes on the drawn panel (earliest-index tie break) and lets that panel decide ($R_i := |\bigcup_j P_{ij}|/20$); \textbf{Redraw} evaluates Reuse's chosen support on an independent uniform $3$-panel (averaging all $400$ ordered pairs, $\mathrm{Redraw}_i$); and \textbf{Complement} evaluates it on the disjoint $3$ roles.

Because Redraw averages fixed-column pass rates while Reuse takes the column union, $\mathrm{Redraw}_i \le B_i \le R_i$ holds mechanically; the empirical questions are magnitude, concentration, label mix, and cost.

\begin{table}[t]
\caption{Counterfactual replay on $295$ eligible archived MATH claims ($137$ mismatches, $158$ matches; $2{,}545$ deduplicated supports from $2{,}822$ same-answer rows) over all $20$ three-verifier panels (\texttt{replay.py}, \texttt{check.py}).}
\label{tab:mav-replay}
\begin{center}
\begin{tabular}{@{}lrrrr@{}}
\toprule
Governance rule & Pass given mismatch & Pass given match & All pass & Mismatch if passed \\
\midrule
Bind (best fixed support) & $20.36\%$ & $93.99\%$ & $59.80\%$ & $15.82\%$ \\
Reuse (late selection)    & $21.90\%$ & $94.94\%$ & $61.02\%$ & $16.67\%$ \\
Redraw (fresh 3-panel)    & $18.15\%$ & $87.08\%$ & $55.07\%$ & $15.31\%$ \\
Complement (disjoint 3)   & $15.47\%$ & $80.66\%$ & $50.39\%$ & $14.26\%$ \\
\bottomrule
\end{tabular}
\end{center}
\end{table}

Table~\ref{tab:mav-replay} reports primary outcomes. Although Reuse changes the selected support on $15.19\%$ ($896/5{,}900$) of claim--panel pairs, only $72$ of $5{,}900$ change approval: $42/2{,}740$ mismatch pairs ($+1.533$ pp; descriptive $95\%$ paired task-bootstrap interval $[+0.679, +2.556]$ pp, $20{,}000$ resamples, seed \texttt{20261228}) and $30/3{,}160$ match pairs ($+0.949$ pp, $[+0.222, +1.883]$ pp), concentrated on $21$ of $295$ claims ($15$ mismatches, $6$ matches). The mismatch-minus-match lift difference is $+0.583$ pp ($[-0.688, +1.839]$ pp), so these data do \emph{not} establish preferential amplification of wrong answers over right answers. Still, mismatch share among approved claims rises by $+0.850$ pp ($[+0.284, +1.524]$ pp) from $15.82\%$. Switching from Reuse to Redraw cuts mismatched approvals by $3.74$ pp and mismatch risk by $1.36$ pp while reducing matched approvals by $7.86$ pp, though this fresh-panel gap depends on tie-breaking: on matches, $7.86$ pp splits into $0.95$ pp (Reuse$-$Bind) plus $6.91$ pp (Bind$-$Redraw), and retaining the oracle Bind index on three-role vote ties cuts switches from $896$ to $154$ while narrowing Reuse$-$Redraw to $1.06$ pp on matches ($0.11$ pp Bind$-$Redraw) and $1.77$ pp on mismatches with all original-panel approvals unchanged (Appendix~\ref{app:archival}, with grading and all-$1{,}389$-claim checks).

\subsection{Fixed-Menu Information Cost: Tailored per Claim vs.\ Shared Across Claims}
\label{sec:replay-info}

To connect the archival matrix to our model, fix a task's binary pass matrix $F \in \{0,1\}^{20 \times m}$ under the uniform panel law and let $C := \{B : \max_j F_{Bj} = 1\}$ be its covered panels. By the KL chain rule (Appendix~\ref{app:archival}), minimizing $\E_B[\KL(Q_B \Vert r)]$ over $r \in \Delta$ and kernels $Q_B$ accepting on every $B \in C$ yields the exact minimum mutual information (bits) needed by a signal \emph{separately optimized per claim} to match full-disclosure approval ($|C|/20$, possibly $< 100\%$):
\begin{equation}
\label{eq:lsat-replay}
  L_{\mathrm{sat}} \;=\; \min_{r \in \Delta} \frac{1}{20} \sum_{B \in C} -\log_2\!\left(\sum_j r_j F_{Bj}\right).
\end{equation}
Here $L_{\mathrm{sat}} = 0$ iff one fixed support covers $C$ (including $C = \varnothing$). Solving~\eqref{eq:lsat-replay} per claim (\texttt{replay\_review.py}, gaps $< 3.6 \times 10^{-8}$ bits): $274$ claims saturate at $0$ bits, while across the $21$ positive-gain claims $L_{\mathrm{sat}}$ spans $0.100$ to $\approx 1.017$ bits (max $1.017044062$ on Task~220; median $0.400$), with \textbf{$20$ of $21$ matching full-disclosure approval at $\le 1$ bit per claim} (Figure~\ref{fig:replay-diag}A). This oracle cap applies separately per claim (not averaged over all $295$ claims, where $274$ zeros dilute the mean to $0.03171$ bits), not as measured live leakage.

\begin{table}[t]
\caption{Exact full-disclosure saturation count (of $21$ positive-gain claims; $274$ at $0$ bits) and net approval gain $G$ over Bind (\texttt{claim\_check.py}, \texttt{frontier\_review.py}, \texttt{verify\_certificates.py}).}
\label{tab:shared-vs-tailored}
\begin{center}
\begin{tabular}{@{}l@{\hspace{1.8em}}r@{\hspace{1.8em}}r@{}}
\toprule
Signal constraint (among $21$ positive-gain claims) & Separate per claim & One common rule \\
\midrule
Binary output alphabet (max fully matched) & $13$ ($G = 56$) & $5$ ($G = 29$) \\
Binary output alphabet (max net gain $G$) & $56$ ($13$ matched) & $32$ ($3$ matched) \\
$\le 1$ bit MI (unrestricted alphabet, max matched) & $20$ & $9$ \\
\bottomrule
\end{tabular}
\end{center}
\end{table}

\paragraph{How much does per-claim tailoring buy?}
Fixing role identities and the uniform $20$-panel law, let each decoder know its claim and pass matrix while restricting the sender to \emph{one common rule} $W(S \mid B)$ optimized retrospectively across claims. Separate binary signals fully match $13$ claims with $56$ total \emph{net} additional approvals $G$ over Bind ($29$ from those $13$, $27$ partial; limited signals can lose approvals Bind kept). A common binary signal matches at most $5$ claims (max net gain $29$), whereas maximizing net gain gives $32$ approvals at $3$ matched (undominated pairs $(3,32)$, $(4,31)$, $(5,29)$ across all $2^{19}$ partitions; deterministic encoders suffice for unconstrained binary alphabets, Table~\ref{tab:shared-vs-tailored}, Appendix~\ref{app:archival}). Under a $1$-bit MI cap with unrestricted alphabets, maximum exact counts are $20$ separately (integer-certified via small-weight priors and a Task~220 dual exclusion) and \textbf{$9$} jointly, integer-certified by a $9$-claim witness and $259$ dual certificates excluding all $\binom{21}{10} = 352{,}716$ ten-claim subsets (Appendix~\ref{app:archival}). Jointly saturating all $20$ needs $\ge \log_2(20/4) = 2.322$ bits ($77$ nonempty blocks, max size $4$) and numerically $2.956$ bits ($2.995$ for all $21$). These counts track \emph{exact} equality, not partial gains or live leakage. Across the $33$ multi-vote text groups ($29$ claims), only tasks $94, 244, 295$ alter Reuse$-$Bind gain or saturation blocks: mismatch lift $1.496$--$1.533$ pp, gains $20$--$21$, separate $1$-bit $18$--$20$, common $8$--$9$ (Appendix~\ref{app:archival}).

\input{figures/fig_replay_diagnostic}

\paragraph{Retrospective witness (Task~220): stochastic $1$-bit channels vs.\ binary messages.}
Task~220 (largest $L_{\mathrm{sat}}$ among the $21$) has $10$ supports sharing one wrong signed integer, dominated by solutions $9, 15, 0$. Minimizing~\eqref{eq:lsat-replay} over $r = (w, w, 1-2w)$ gives $w = (4 - \sqrt{2})/6 \approx 0.4310$ and $L_{\mathrm{sat}} = 1.017044062$ bits for $90\%$ ($18/20$) full-disclosure approval (Appendix~\ref{app:archival}). Figure~\ref{fig:replay-diag}B contrasts MI caps with binary cues: blind support hits $50\%$; a random role bit averages $60\%$ ($137$-mismatch approval $20.36\% \to 20.79\%$); role~$4$ or $5$ hits $80\%$ ($16/20$), optimal over \emph{all} binary cues; yet a three-output $1$-bit channel hits $89.85\%$ ($0.15$ pp below $90\%$). Votes are verifier outputs, not omissions, and fixing the answer omits revision gains.

\subsection{Documented Deployment Relevance and Operational Disposition}
\label{sec:deployment}

We separate three claims: (i) deployed systems use verifier feedback before finalizing outputs, (ii) experimental selection exploits reused verification signals, and (iii) a deployed system suffered an erroneous waiver via private post-disclosure substitution. Industrial reports establish~(i): \textbf{Uber AutoCover} \citep{rastenis2026autocover} repairs/filters tests from mutation diagnostics; \textbf{Google FlowAgent} \citep{ziftci2026flowagent} runs test-guided repair and notes test-passing fixes declined by developers; \textbf{Meta KernelEvolve} \citep{meta2026kernelevolve} scores hundreds of kernels before selecting winners. Boundary cases \citep{langchain2026personal,singh2025leaderboard} involve reviewer edits or cross-model publication, not post-disclosure substitution. Deployment relevance and archival leverage are established, whereas \emph{production harm from post-disclosure substitution remains unverified} (\texttt{screen.py}, Appendix~\ref{app:archival}).

%% file: figures/fig_replay_diagnostic.tex
% =============================================================================
% Figure: MAV fixed-menu information cost (native TikZ for crisp legibility)
% Exact values verified by replay_review.py (saturation.csv & task220.json).
% =============================================================================
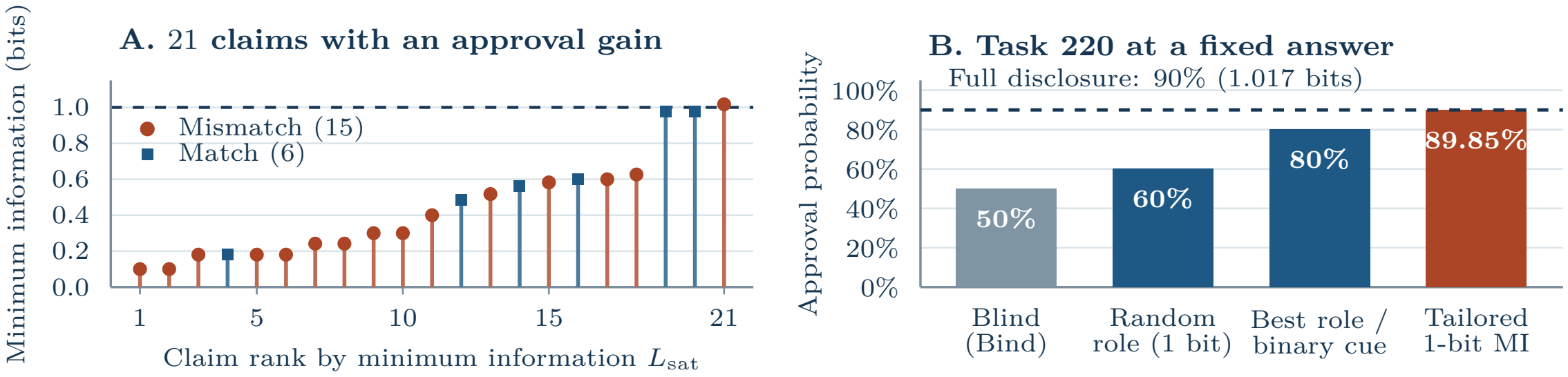
\begin{figure}[t]
\centering
\begin{tikzpicture}[font=\footnotesize]
\definecolor{navy}{HTML}{153652}
\definecolor{bluec}{HTML}{1D5984}
\definecolor{rust}{HTML}{AB4525}
\definecolor{slatec}{HTML}{8095A3}
\definecolor{gridc}{HTML}{DCE5EA}
\definecolor{axiscol}{HTML}{7A8E9C}

% ============================================================================
% PANEL A: 21 positive-gain claims ranked by minimum L_sat (bits)
% x in [0, 22] -> x/22 * \pw ; y in [0, 1.15] -> y/1.15 * \ph
% ============================================================================
\begin{scope}[xshift=0cm]
  \def\pw{6.15}
  \def\ph{1.98}
  \foreach \yv/\yl in {0.0/0.0,0.2/0.2,0.4/0.4,0.6/0.6,0.8/0.8,1.0/1.0} {
    \pgfmathsetmacro{\yy}{\yv/1.15*\ph}
    \draw[gridc,line width=0.5pt] (0,\yy) -- (\pw,\yy);
    \node[anchor=east,navy,font=\scriptsize] at (-0.08,\yy) {\yl};
  }
  % 1-bit reference line
  \draw[navy,dashed,line width=0.8pt] (0,{1.0/1.15*\ph}) -- (\pw,{1.0/1.15*\ph});
  \draw[axiscol,line width=0.65pt] (0,0) -- (\pw,0);
  \draw[axiscol,line width=0.65pt] (0,0) -- (0,\ph);
  \foreach \xv in {1,5,10,15,21} {
    \pgfmathsetmacro{\xx}{\xv/22*\pw}
    \draw[axiscol,line width=0.5pt] (\xx,0) -- (\xx,-0.07);
    \node[anchor=north,navy,font=\scriptsize] at (\xx,-0.09) {\xv};
  }
  % Exact 21 claims from replay_review.py (idx / bits / mismatch)
  \foreach \idx/\bits/\bad in {
    1/0.100000/1, 2/0.100000/1, 3/0.180482/1, 4/0.180482/0, 5/0.180482/1,
    6/0.180482/1, 7/0.241723/1, 8/0.241723/1, 9/0.300000/1, 10/0.300000/1,
    11/0.400000/1, 12/0.486767/0, 13/0.517426/1, 14/0.563233/0, 15/0.582574/1,
    16/0.600000/0, 17/0.600000/1, 18/0.626466/1, 19/0.976466/0, 20/0.978390/0,
    21/1.017044/1
  } {
    \pgfmathsetmacro{\xx}{\idx/22*\pw}
    \pgfmathsetmacro{\yy}{\bits/1.15*\ph}
    \ifnum\bad=1
      \draw[rust!80,line width=1.05pt] (\xx,0) -- (\xx,\yy);
      \fill[rust] (\xx,\yy) circle (1.9pt);
    \else
      \draw[bluec!80,line width=1.05pt] (\xx,0) -- (\xx,\yy);
      \fill[bluec] (\xx-0.055,\yy-0.055) rectangle (\xx+0.055,\yy+0.055);
    \fi
  }
  % Legend upper left
  \fill[rust] (0.35,{0.88/1.15*\ph}) circle (2.0pt);
  \node[anchor=west,navy,font=\scriptsize] at (0.52,{0.88/1.15*\ph}) {Mismatch ($15$)};
  \fill[bluec] (0.35-0.055,{0.74/1.15*\ph-0.055}) rectangle (0.35+0.055,{0.74/1.15*\ph+0.055});
  \node[anchor=west,navy,font=\scriptsize] at (0.52,{0.74/1.15*\ph}) {Match ($6$)};

  \node[anchor=south west,navy,font=\footnotesize\bfseries] at (-0.05,\ph+0.12) {A.\ $21$ claims with an approval gain};
  \node[anchor=north,navy,font=\scriptsize] at (\pw/2,-0.46) {Claim rank by minimum information $L_{\mathrm{sat}}$};
  \node[rotate=90,anchor=south,navy,font=\scriptsize] at (-0.64,\ph/2) {Minimum information (bits)};
\end{scope}

% ============================================================================
% PANEL B: Task 220 oracle bars (50%, 60%, 80%, 89.85%, dashed 90% ceiling)
% y in [0, 1.05] -> y/1.05 * \ph
% ============================================================================
\begin{scope}[xshift=7.75cm]
  \def\pw{6.15}
  \def\ph{1.98}
  \foreach \yv/\yl in {0.0/0\%,0.2/20\%,0.4/40\%,0.6/60\%,0.8/80\%,1.0/100\%} {
    \pgfmathsetmacro{\yy}{\yv/1.05*\ph}
    \draw[gridc,line width=0.5pt] (0,\yy) -- (\pw,\yy);
    \node[anchor=east,navy,font=\scriptsize] at (-0.08,\yy) {\yl};
  }
  \draw[axiscol,line width=0.65pt] (0,0) -- (\pw,0);
  \draw[axiscol,line width=0.65pt] (0,0) -- (0,\ph);

  % Bars at x = 0.82, 2.32, 3.82, 5.32 (bar half-width 0.48)
  \def\bw{0.48}
  % Bar 1: Blind 50%
  \fill[slatec] (0.82-\bw,0) rectangle (0.82+\bw,{0.50/1.05*\ph});
  \node[anchor=north,white,font=\scriptsize\bfseries] at (0.82,{0.50/1.05*\ph-0.06}) {50\%};
  \node[anchor=north,navy,font=\scriptsize,align=center] at (0.82,-0.08) {Blind\\[-1pt](Bind)};

  % Bar 2: Random role 60%
  \fill[bluec] (2.32-\bw,0) rectangle (2.32+\bw,{0.60/1.05*\ph});
  \node[anchor=north,white,font=\scriptsize\bfseries] at (2.32,{0.60/1.05*\ph-0.06}) {60\%};
  \node[anchor=north,navy,font=\scriptsize,align=center] at (2.32,-0.08) {Random\\[-1pt]role ($1$ bit)};

  % Bar 3: Best role / binary cue 80%
  \fill[bluec] (3.82-\bw,0) rectangle (3.82+\bw,{0.80/1.05*\ph});
  \node[anchor=north,white,font=\scriptsize\bfseries] at (3.82,{0.80/1.05*\ph-0.06}) {80\%};
  \node[anchor=north,navy,font=\scriptsize,align=center] at (3.82,-0.08) {Best role /\\[-1pt]binary cue};

  % Bar 4: Tailored 1 bit MI 89.85%
  \fill[rust] (5.32-\bw,0) rectangle (5.32+\bw,{0.89849/1.05*\ph});
  \node[anchor=north,white,font=\scriptsize\bfseries] at (5.32,{0.89849/1.05*\ph-0.06}) {89.85\%};
  \node[anchor=north,navy,font=\scriptsize,align=center] at (5.32,-0.08) {Tailored\\[-1pt]$1$-bit MI};

  % Full-disclosure ceiling at 90%
  \draw[navy,dashed,line width=0.9pt] (0,{0.90/1.05*\ph}) -- (\pw,{0.90/1.05*\ph});
  \node[anchor=south west,navy,font=\scriptsize] at (0.14,{0.90/1.05*\ph+0.04}) {Full disclosure: $90\%$ ($1.017$ bits)};

  \node[anchor=south west,navy,font=\footnotesize\bfseries] at (-0.05,\ph+0.12) {B.\ Task~220 at a fixed answer};
  \node[rotate=90,anchor=south,navy,font=\scriptsize] at (-0.82,\ph/2) {Approval probability};
\end{scope}

\end{tikzpicture}
\caption{MAV fixed-menu information cost (\texttt{replay\_review.py}). \textbf{A:} Per-claim $L_{\mathrm{sat}}$~\eqref{eq:lsat-replay} on the $21$ positive-gain claims ($20/21 \le 1$ bit; $274$ at zero). \textbf{B:} Task~220 ($10$ supports, wrong integer): blind $50\%$, random role $60\%$, best role $80\%$, $1$-bit MI $89.85\%$, full disclosure $90\%$ ($1.017$ bits).}
\label{fig:replay-diag}
\end{figure}

%% file: sections/07_prior_and_conclusion.tex
\section{Related Work, Controller Procedure, and Conclusion}
\label{sec:prior}

\subsection{Related Work}

\paragraph{Audit secrecy, oversight, and security games.}
Pre-commit audit secrecy is studied by \emph{Blindfold} \citep{zhu2026blindfold}, \citet{gans2026oversight}, and \citet{santos2026sidechannel} for binary audit status or unrestricted behavior rather than $K$-menu coverage. Search games \citep{lidbetter2019searching}, leaked-allocation security games \citep{xu2015security}, and small-support games \citep{lipton1994simple} study fixed threats or channels without our $(K, L)$ law or $1/K$ window. For fixed $W(s \mid B)$, $\sum_s \max_{H \in M} \sum_B \lambda_B W(s \mid B) F_H(B)$ (Section~\ref{sec:example}) is posterior vulnerability with gain $F_H(B)$ \citep{alvim2012measuring}.

\paragraph{Rational inattention, cover entropy, and sparse mixture approximation.}
Theorem~\ref{thm:variational}'s log-sum step is standard entropy-constrained choice \citep{sims2003implications,matejka2015rational,caplin2019rational,armenter2024geometric}, dual to binary rate-distortion \citep{cover2006elements}; $u_m(L)$ parallels adaptive-bias bounds \citep{russo2016controlling,xu2017information}; and zero-error escape links to K\"orner hypergraph entropy \citep{korner1973coding,simonyi1995graph}. Setting $p_H(B) := U(B) e^{t F_H(B)} / (1 + (e^t - 1)m)$ gives $g_t(m) - \E_U[g_t(Z_r(B))] = \KL(U \Vert \sum_{H \in \calH} r_H p_H)$, casting $\Psi_K(t)$ as sparse mixture approximation. Standard $O(1/K)$ mixture-KL and Frank--Wolfe estimates \citep{li1999mixture,jaggi2013frank} depend on ratio/curvature constants growing with $e^t$ as $t \to \infty$ (diverging on uncovered draws), becoming nonuniform as $\tau \to 0$. Theorem~\ref{thm:scaling} is uniform across $(\tau, \eta)$ including $a \downarrow m$; Theorems~\ref{thm:extremal}--\ref{thm:window} give the extremal envelope and window.

\paragraph{Inference-time verification and post-selection bias.}
Related empirical work studies multi-agent scaling \citep{kim2025scaling}, epistemic Sybils \citep{bara2026epistemic}, trace sufficiency \citep{du2026audittracebench}, reward overoptimization \citep{gao2023scaling}, verification allocation \citep{iyengar2026sample}, post-selection calibration \citep{yin2026ship}, and audit starvation \citep{fakhreddine2026audit}; our replay isolates fixed-answer substitution and~\eqref{eq:lsat-replay}.

\subsection{Controller Decision Procedure}
\label{sec:controller}

\begin{enumerate}
  \item \textbf{Fix the boundary and independent records.} Under deployed $\lambda$, fix one action, state version, and policy; separate external dependency records from self-reports and track retries under one ID.
  \item \textbf{Enforce or bound $K$ before the first cue.} Treat $K = 1$ as an architectural target (via pre-audit commitment or trusted union logging) rather than a post-hoc trace metric. If multiple patterns remain selectable, set a pre-draw bound covering every pattern selectable or synthesizable after any supported cue (deduplicating outcomes); logged traces undercount post-cue synthesis (at $h=1, b<d$, synthesizing an omission outside $B$ leaves one trace entry yet detection $0$, while $K=1$ under uniform auditing gives $b/d$). Without enforcement, mark $K$ unknown (Step~3).
  \item \textbf{Match the bound to $\lambda$ and $\calH_{\mathrm{env}}$.} Given justified $\lambda$ and known $M$ or valid enclosing family $\calH_{\mathrm{env}}$ containing every selectable pattern, set $m_\lambda := \max_{H \in \calH_{\mathrm{env}}} \sum_B \lambda_B F_H(B)$ (trivial at $m_\lambda = 1$; broad supersets loosen bounds). With justified cap $L$ ($m_\lambda < 1$), $L \le \kl(\epsilon \Vert m_\lambda)$ certifies escape $\le u_{m_\lambda}(L) \le \epsilon \in (m_\lambda, 1)$; use $m_*$ (Theorem~\ref{thm:general}) \emph{only} if $\lambda$ attains $m_*$ on $\calH_{\mathrm{env}}$. With known $W(s\mid B)$, evaluate $\sum_s \max_{H\in M}\sum_B \lambda_B W(s\mid B)F_H(B)$ on $M$ (or $\calH_{\mathrm{env}}$ if $M$ is unknown). Both routes require $\lambda$ and $M$ or $\calH_{\mathrm{env}}$; missing an input disables only that route (missing $L$ never implies zero leakage).
  \item \textbf{Separate within-draw and across-draw controls.} Block within-draw choice via pre-audit binding ($K \to 1$), draw isolation ($L \to 0$), or trusted union logging; separately bound retries $R'$ across draws, weighing missed violations against fresh-review valid-approval losses (Table~\ref{tab:mav-replay}).
\end{enumerate}

\subsection{Conclusion}

Randomized audit guarantees depend jointly on how many distinct histories remain selectable at the first cue and the draw information available. Theorems~\ref{thm:scaling}, \ref{thm:extremal}, and~\ref{thm:window} establish uniform scaling, the extremal binary-game envelope, and the finite-population window; archival replay quantifies fixed-answer leverage and tailored vs.\ shared saturation cost. Open problems include strict per-menu caps ($Kh > d, K < n$), overlapping-menu constants, rare-event geometry $q_K$ ($Km = \Theta(1)$), and live waiver checks.

%% file: sections/app_a_finite_proofs.tex
\section{Complete Proofs of Finite Characterizations}
\label{app:finite}

\subsection{Proof of Theorem~\ref{thm:variational} (Exact Variational Formula)}

\begin{proof}
We first solve the game under the uniform audit law $U$. Fix any deterministic menu $M$ of size at most $K$ and any selection channel $Q_B(\cdot) = P(J = \cdot \mid B, M)$ supported on $M$ with output marginal $\bar{Q} = \E_U[Q_B]$. For any prior $r \in \Delta(M)$, the standard chain-rule identity gives
\[
  \E_U\bigl[\KL(Q_B \Vert r)\bigr] \;=\; I_U(B; J) + \KL(\bar{Q} \Vert r) \;\ge\; I_U(B; J),
\]
with equality at $r = \bar{Q}$. Hence, for any multiplier $t > 0$,
\[
  \max_{Q} \Bigl\{ t\,\E_U[F_{H_J}(B)] - I_U(B; J) \Bigr\}
  \;=\; \max_{r \in \Delta(M)} \max_{Q} \E_U\Bigl[ t \sum_{H \in M} Q_B(H) F_H(B) - \KL(Q_B \Vert r) \Bigr].
\]
At fixed $r$, the inner Gibbs variational problem is maximized row-by-row by exponentially tilting $r_H$ with $\exp(t F_H(B))$ and normalizing \citep{matejka2015rational,armenter2024geometric}, giving optimal row value $\ln \sum_{H} r_H e^{t F_H(B)} = g_t(Z_r(B))$. Maximizing over all menus of size at most $K$ yields $\Psi_K(t) = \max_{|\supp r| \le K} \E_U[g_t(Z_r)]$.

Allowing menu randomization $P(M)$ with $M \perp B$ and average conditional cost $I(B; J \mid M) = \E_M[I(B; J \mid M)]$ takes the convex hull of the compact set of attainable $(\text{information}, \text{escape})$ pairs over deterministic menus. The upper boundary $L \mapsto A_K^{\mathrm{unif}}(L)$ is therefore closed, concave, and nondecreasing on $[0,\infty)$, so Fenchel--Legendre duality recovers $A_K^{\mathrm{unif}}(L) = \inf_{t > 0} (L + \Psi_K(t))/t$, with horizontal and vertical supporting lines obtained in the limits $t \to \infty$ and $t \downarrow 0$.

Finally, let $\lambda \in \Delta(\calB)$ be any non-uniform audit distribution. Take any strategy attaining $(L_0, a_0)$ against $U$ and apply an independent uniform permutation $\pi \in S_d$ to relabel both the menu and the selection channel, absorbing $\pi$ into the pre-draw context $M' = (M,\pi)$. Averaging the inverse-permuted draw $\pi^{-1}(B)$ over $\pi$ yields $U$, so the expected escape remains $a_0$. Moreover, for each fixed menu and channel, mutual information is concave in the input distribution \citep{cover2006elements}, whence
\[
  I_\lambda(B; J \mid M, \pi)
  \;=\; \E_{M}\E_\pi\bigl[I_{\pi^{-1}\#\lambda}(\tilde{B}; J \mid M)\bigr]
  \;\le\; \E_M\bigl[I_U(\tilde{B}; J \mid M)\bigr]
  \;=\; L_0.
\]
Thus no audit distribution $\lambda$ can push escape below $A_K^{\mathrm{unif}}(L)$, proving minimax optimality of $U$.
\end{proof}

\subsection{Proof of Proposition~\ref{prop:disjoint} (Disjoint-Menu Extremum)}

\begin{proof}
Suppose $Kh \le d$ and fix any tilt $t > 0$. Let $r \in \Delta(\calH)$ satisfy $|\supp r| \le K$. We represent $r$ as a list of $K$ patterns $(H_1,\dots,H_K)$ with nonnegative weights $(r_1,\dots,r_K)$ summing to $1$ (padding with zero-weight patterns if $|\supp r| < K$). We first show that replacing any overlap with a fresh role weakly increases $\E_U[g_t(Z_r(B))]$.

Suppose some role $v \in V$ belongs to at least two distinct entries $H_i$ and $H_j$ in the list. Because $\sum_{\ell=1}^K |H_\ell| = Kh \le d$ and $v$ is counted at least twice, there exists an unused role $w \in V \setminus \bigcup_{\ell=1}^K H_\ell$. Form a modified menu by replacing $H_i$ with $H_i' := (H_i \setminus \{v\}) \cup \{w\}$, keeping all weights $r_1,\dots,r_K$ and all other entries $H_\ell$ ($\ell \neq i$) unchanged. Write $Z$ and $Z'$ for the miss masses before and after the replacement, and let $p := r_i \ge 0$.

Partition $\calB = \binom{V}{b}$ into two classes:
\begin{enumerate}
  \item Draws $B$ containing both $v$ and $w$, or neither $v$ nor $w$: for every such $B$, $F_{H_i'}(B) = F_{H_i}(B)$, so $Z'(B) = Z(B)$.
  \item Paired draws $(B_v, B_w)$ such that $v \in B_v$, $w \notin B_v$, and $B_w = (B_v \setminus \{v\}) \cup \{w\}$.
\end{enumerate}
For any paired draws $(B_v, B_w)$, define the contribution of all other entries:
\[
  x \;:=\; \sum_{\ell \neq i} r_\ell F_{H_\ell}(B_v),
  \qquad
  y \;:=\; \sum_{\ell \neq i} r_\ell F_{H_\ell}(B_w).
\]
Because $w$ does not appear in any $H_\ell$ ($\ell \neq i$), we have $H_\ell \cap B_w = H_\ell \cap (B_v \setminus \{v\}) \subseteq H_\ell \cap B_v$ for every $\ell \neq i$, and hence $F_{H_\ell}(B_v) \le F_{H_\ell}(B_w)$, which implies $x \le y$.

Now inspect the $i$-th entry on the pair $(B_v, B_w)$. If $B_v \cap (H_i \setminus \{v\}) \neq \varnothing$, then both $B_v$ and $B_w$ intersect both $H_i$ and $H_i'$, so $(Z(B_v), Z(B_w)) = (x, y) = (Z'(B_v), Z'(B_w))$. Otherwise $B_v \cap (H_i \setminus \{v\}) = \varnothing$, in which case $F_{H_i}(B_v) = 0$, $F_{H_i}(B_w) = 1$, $F_{H_i'}(B_v) = 1$, and $F_{H_i'}(B_w) = 0$. The pair of miss masses therefore shifts from
\[
  \bigl(Z(B_v), Z(B_w)\bigr) = (x,\, y + p)
  \qquad\text{to}\qquad
  \bigl(Z'(B_v), Z'(B_w)\bigr) = (x + p,\, y).
\]
Because $g_t(z) = \ln(1 + (e^t - 1)z)$ is concave on $[0,1]$ and $x \le y$, $p \ge 0$, we have
\[
  g_t(x + p) - g_t(x) \;\ge\; g_t(y + p) - g_t(y)
  \quad\Longleftrightarrow\quad
  g_t(x + p) + g_t(y) \;\ge\; g_t(x) + g_t(y + p).
\]
Summing over all pairs and unchanged draws shows $\E_U[g_t(Z')] \ge \E_U[g_t(Z)]$. Repeating this swap strictly decreases the total number of role repetitions until all $K$ entries are pairwise disjoint.

On a fixed menu of $K$ pairwise disjoint $h$-sets, every permutation $\sigma$ of the weights $(r_1,\dots,r_K)$ induces the same distribution of $Z_{r\circ\sigma}(B)$ under $U$. By concavity of $r \mapsto \E_U[g_t(Z_r(B))]$, averaging over all $K!$ permutations shows that the uniform weight vector $r_j = 1/K$ maximizes $\E_U[g_t(Z_r(B))]$, yielding $\Psi_K(t) = \E[g_t(Z)]$ where $Z = N/K$.

For the parametric frontier, differentiating under the finite expectation gives
\[
  a(t) \;=\; \Psi_K'(t) \;=\; \E\!\left[\frac{Z e^t}{1 - Z + Z e^t}\right],
  \qquad
  \Psi_K''(t) \;=\; \E\!\left[\frac{Z(1-Z)e^t}{(1 - Z + Z e^t)^2}\right] \;\ge\; 0.
\]
Under the exponentially tilted channel $Q_B(j) \propto e^{t F_{H_j}(B)}$, symmetry of the disjoint uniform menu implies that the marginal $\bar{Q} = \E_U[Q_B]$ is uniform on $[K]$. By the chain rule in Theorem~\ref{thm:variational}, the exact mutual information cost of this channel is $L(t) := \E_U[\KL(Q_B \Vert r)] = t a(t) - \Psi_K(t)$, with $L'(t) = t \Psi_K''(t) \ge 0$. By Legendre duality in Theorem~\ref{thm:variational}, $A_K(L(t)) = a(t)$ for every $t \ge 0$.

Finally, as $t \to \infty$, $a(t) \to \PP(N > 0)$ and on each draw with $N = \ell > 0$ the tilted channel converges to the uniform distribution over the $\ell$ escaping entries (giving row divergence $\ln(K/\ell)$ from uniform), while on $N = 0$ it remains uniform over all $K$ entries (divergence $0$). Hence $L(t) \to L_* := \E[\ind_{\{N > 0\}}\ln(K/N)]$, proving attainability of $\PP(N > 0)$ at $L_*$. For necessity, Theorem~\ref{thm:variational} requires $L \ge t\,\PP(N>0) - \Psi_K(t)$ for every $t > 0$, and
\[
  t\,\PP(N > 0) - \Psi_K(t)
  \;=\; \E\!\left[\ind_{\{N > 0\}} \ln\frac{1}{e^{-t}(1 - Z) + Z}\right]
  \;\longrightarrow\; \E\bigl[\ind_{\{N > 0\}} \ln(1/Z)\bigr] \;=\; L_*
\]
as $t \to \infty$ by bounded/monotone convergence.
\end{proof}

\subsection{Proof of Proposition~\ref{prop:full-support} (Full-Support Necessity at Zero Slack)}

\begin{proof}
Achievability at $K = n = \binom{d}{h}$ follows immediately from Section~\ref{sec:full-menu}: uniform weights on all $n$ patterns yield $Z_{r_0}(B) = m$ identically for every $B \in \calB$, and selecting uniformly among the $m n$ escaping entries with probability $a$ and uniformly among the $(1-m)n$ hit entries with probability $1-a$ achieves escape $a$ at exact cost $\kl(a \Vert m)$.

For necessity, suppose $A_K(\kl(a \Vert m)) \ge a$ for some $a \in (m, 1]$. We consider the cases $a < 1$ and $a = 1$ separately.

\paragraph{Case 1: $m < a < 1$.}
Set $t := \ln\frac{a(1-m)}{m(1-a)} > 0$. Direct substitution verifies $t a - g_t(m) = \kl(a \Vert m)$. By Theorem~\ref{thm:variational},
\[
  \kl(a \Vert m) \;\ge\; t a - \Psi_K(t)
  \quad\Longrightarrow\quad
  \Psi_K(t) \;\ge\; t a - \kl(a \Vert m) \;=\; g_t(m).
\]
On the other hand, since $g_t$ is strictly concave on $[0,1]$ for $t > 0$ and $\E_U[Z_r(B)] = m$ for every $r \in \Delta(\calH)$, Jensen's inequality gives $\E_U[g_t(Z_r(B))] \le g_t(m)$, with equality if and only if $Z_r(B) = m$ for every $B \in \calB$. Therefore any maximizer $r^*$ of $\Psi_K(t)$ satisfies $T r^* = m \mathbf{1} = T r_0$, where $T_{BH} = F_H(B)$ and $r_0$ is the uniform vector on $\calH$. Because $h \le b \le d-h$, Lemma~\ref{lem:gram} establishes $T^\top T = |\calB|\, G \succeq |\calB|\lambda I \succ 0$, so $T$ has full column rank $n$ \citep{gottlieb1966certain}. Hence $r^* = r_0$, forcing $|\supp r^*| = n$ and therefore $K \ge n$.

\paragraph{Case 2: $a = 1$ (certain escape at $L_c = -\ln m$).}
Suppose a strategy $(P(M), P(J \mid B, M))$ achieves $\E[F_{H_J}(B)] = 1$ against $B \sim U$ with $I(B; J \mid M) \le -\ln m$. Conditional on almost every realized menu $M$, every draw $B \in \calB$ must assign probability $1$ to escaping patterns in $M$. Let $r_M(\cdot) := P(J = \cdot \mid M)$ be the conditional selection marginal on menu $M$. For any draw $B$, since $Q_{B,M}$ is supported on $\{H \in M : F_H(B) = 1\}$, log-sum inequality / nonnegativity of KL divergence gives
\[
  \KL(Q_{B,M} \Vert r_M)
  \;=\; \sum_{H:\, F_H(B)=1} Q_{B,M}(H) \ln \frac{Q_{B,M}(H)}{r_M(H)}
  \;\ge\; -\ln\!\left(\sum_{H:\, F_H(B)=1} r_M(H)\right)
  \;=\; -\ln Z_{r_M}(B),
\]
where finiteness of the budget forces $Z_{r_M}(B) > 0$ for every $B$. Averaging over $B \sim U$ and applying Jensen's inequality to the strictly convex function $z \mapsto -\ln z$ yields
\[
  I(B; J \mid M) \;=\; \E_M \E_U\bigl[\KL(Q_{B,M} \Vert r_M)\bigr]
  \;\ge\; \E_M \E_U\bigl[-\ln Z_{r_M}(B)\bigr]
  \;\ge\; \E_M\bigl[-\ln \E_U[Z_{r_M}(B)]\bigr]
  \;=\; -\ln m.
\]
Equality $I(B; J \mid M) = -\ln m$ therefore forces $Z_{r_M}(B) = m$ for every $B \in \calB$ and almost every menu $M$. By full column rank of $T$ (Lemma~\ref{lem:gram}), $r_M = r_0$ almost surely, so $K \ge |\supp r_0| = n$.
\end{proof}

%% file: sections/app_b_theorem4_proof.tex
\section{Complete Proof of Theorem~\ref{thm:scaling} and Lemmas~\ref{lem:gram}--\ref{lem:near-blind}}
\label{app:thm4}

We prove Lemma~\ref{lem:gram}, Lemma~\ref{lem:near-blind}, and the strengthened uniform scaling law of Theorem~\ref{thm:scaling} with explicit constants depending solely on $(h, \xi)$, covering the entire range $a = 1-\tau \in (m, 1]$ and $\eta \ge 0$ (including $(\tau,\eta) \to (0,0)$, $a \downarrow m$, and $1/\eta \ge n$). At the trivial boundary $a = m$, $K_{\min} = 1$ for every $\eta \ge 0$.

\subsection{Preliminaries and Uniform Parameter Bounds}

Fix $h \ge 1$ and $\xi \in (0, 1/2)$. Assume $d \ge d_0(h, \xi) := \lceil 4h/\xi \rceil$, so $\xi d \le b \le (1-\xi)d$ implies $b \ge 4h$ and $d - b \ge 4h$. Then:
\begin{enumerate}
  \item \emph{Uniform bounds on $m$ and $s := m(1-m)$.} Since $\frac{d - b - i}{d - i} \in [\xi/2,\, 1 - \xi/2]$ for all $0 \le i < h$,
  \[
    \left(\frac{\xi}{2}\right)^h \;\le\; m = \prod_{i=0}^{h-1} \frac{d-b-i}{d-i} \;\le\; \left(1 - \frac{\xi}{2}\right)^h.
  \]
  Setting $c_0 := \frac{1}{2}\min\bigl\{(\xi/2)^h,\, 1 - (1-\xi/2)^h\bigr\} > 0$ gives $2c_0 \le m \le 1 - 2c_0$ and $s = m(1-m) \ge 2c_0(1-2c_0) =: s_0(h,\xi) > 0$ uniformly for all $d \ge d_0$.
  \item \emph{Uniform lower bound on $\ln(1/\tau)$.} For every $a = 1-\tau \in (m, 1]$, $\tau < 1 - m \le 1 - 2c_0 < 1$, whence $\ln(1/\tau) > -\ln(1 - 2c_0) \ge 2c_0 > 0$ uniformly (with $\ln(1/0) = +\infty$).
  \item \emph{Uniform spectral floor $\lambda$.} Using $b \ge 4h$ and $d - b \ge 4h$,
  \[
    \lambda \;=\; \frac{\binom{d-2h}{b-h}}{\binom{d}{b}}
    \;=\; \prod_{i=0}^{h-1} \frac{b-i}{d-i} \cdot \prod_{i=0}^{h-1} \frac{d-b-i}{d-h-i}
    \;\ge\; \left(\frac{\xi}{2}\right)^{2h} \;=:\; \lambda_0(h, \xi) > 0.
  \]
\end{enumerate}

\subsection{Proof of Lemma~\ref{lem:gram} (Vandermonde Incidence-Gram Bound)}

\begin{proof}[Proof of Lemma~\ref{lem:gram}]
Let $H, H' \in \calH = \binom{V}{h}$ with intersection size $u := |H \cap H'|$. A draw $B \in \calB = \binom{V}{b}$ is disjoint from both $H$ and $H'$ iff $B \subseteq V \setminus (H \cup H')$, a set of size $d - 2h + u$. Hence $G_{HH'} = \binom{d-2h+u}{b}/\binom{d}{b}$, and Vandermonde's convolution $\binom{(d-2h)+u}{b} = \sum_{j=0}^h \binom{d-2h}{b-j}\binom{u}{j}$ yields~\eqref{eq:gram-vandermonde}.

For each $j \in \{0,\dots,h\}$, let $M^{(j)} \in \{0,1\}^{\binom{d}{j} \times n}$ have $M^{(j)}_{J, H} = \ind\{J \subseteq H\}$; then $[(M^{(j)})^\top M^{(j)}]_{HH'} = \binom{u}{j}$, and $(M^{(j)})^\top M^{(j)} \succeq 0$ as a Gram matrix, equaling $I$ at $j = h$. Since all coefficients are nonnegative and the $j=h$ coefficient is $\lambda > 0$, $G \succeq \lambda I$. Since $T r_0 = m \mathbf{1}$ and $\E_U[Z_r] = m$,
\[
  \Var_U\bigl(Z_r(B)\bigr)
  \;=\; \frac{1}{|\calB|} \| T(r - r_0) \|_2^2
  \;=\; (r - r_0)^\top G (r - r_0)
  \;\ge\; \lambda \| r - r_0 \|_2^2
  \;=\; \lambda\!\left(\|r\|_2^2 - \frac{1}{n}\right)
  \;\ge\; \lambda\!\left(\frac{1}{K} - \frac{1}{n}\right)
\]
by Cauchy--Schwarz whenever $|\supp r| \le K \le n$.
\end{proof}

\subsection{Lower Bound in Theorem~\ref{thm:scaling}}

\paragraph{Part 1: Coverage lower bound.}
Suppose $A_K(\kl(a \Vert m) + \eta) \ge a = 1 - \tau$. Since escape is monotone in $L$, $A_K(\infty) \ge 1 - \tau$; against $U$, there exists a deterministic menu $M = \{H_1,\dots,H_K\}$ whose full-draw detection probability (probability that $B$ hits every entry in $M$) is at most $\tau$. Select one representative $v_j \in H_j$ per entry and let $R := \{v_1,\dots,v_K\}$ have size $k := |R| \le K$. Every draw $B \supseteq R$ hits every entry in $M$. If $K \le b/2$, then $k \le b/2$ and
\[
  \tau \;\ge\; \PP_U(R \subseteq B)
  \;=\; \prod_{i=0}^{k-1} \frac{b-i}{d-i}
  \;\ge\; \left(\frac{b - k + 1}{d}\right)^k
  \;\ge\; \left(\frac{b}{2d}\right)^K
  \;\ge\; \left(\frac{\xi}{2}\right)^K,
\]
giving $K \ge \ln(1/\tau)/\ln(2/\xi)$ (impossible at $\tau=0$, forcing $K > b/2$). If $K > b/2$, then $K > (\xi/2)d$. Hence
\begin{equation}
\label{eq:app-cov-lb}
  K \;\ge\; c_{\mathrm{cov}} \min\bigl\{d,\, \ln(1/\tau)\bigr\},
  \qquad c_{\mathrm{cov}} := \min\!\left\{\frac{\xi}{2},\, \frac{1}{\ln(2/\xi)}\right\}.
\end{equation}

\paragraph{Part 2: Spectral information-slack lower bound.}
For any $t > 0$ and $z \in [0, 1]$, $g_t''(z) = -\frac{(e^t - 1)^2}{(1 + (e^t - 1)z)^2} \le -(1 - e^{-t})^2$. Centered Taylor expansion around $m$ plus Lemma~\ref{lem:gram} gives, for all $K \le n$,
\[
  \Psi_K(t) \;\le\; g_t(m) - \frac{1}{2}\lambda(1 - e^{-t})^2\!\left(\frac{1}{K} - \frac{1}{n}\right).
\]
Inserting into Theorem~\ref{thm:variational} at $L = \kl(a \Vert m) + \eta$ yields $\kl(a \Vert m) + \eta \ge t a - g_t(m) + \frac{1}{2}\lambda(1-e^{-t})^2(1/K - 1/n)$ for all $t > 0$. Writing $\delta := a - m > 0$:
\begin{itemize}
  \item If $a < 1$, evaluate at $t_* = \ln\frac{a(1-m)}{m(1-a)} > 0$, where $t_* a - g_{t_*}(m) = \kl(a \Vert m)$ and
  \[
    1 - e^{-t_*} \;=\; 1 - \frac{m(1-a)}{a(1-m)} \;=\; \frac{a - m}{a(1-m)} \;=\; \frac{\delta}{a(1-m)} \;\ge\; \delta.
  \]
  \item If $a = 1$, let $t \to \infty$: $t - g_t(m) \to -\ln m = \kl(1 \Vert m)$ while $1 - e^{-t} \to 1 \ge 1 - m = \delta$.
\end{itemize}
Therefore, uniformly across all $a \in (m, 1]$ and all $\eta \ge 0$, $\eta \ge \frac{\lambda_0}{2}\delta^2(1/K - 1/n)$ for $K \le n$. If $K \ge n$, $K \ge \min\{n, \delta^2/\eta\}$ trivially; if $K \le n$, rearranging yields
\begin{equation}
\label{eq:app-info-lb}
  K \;\ge\; \frac{1}{\frac{1}{n} + \frac{2\eta}{\lambda_0 \delta^2}}
  \;\ge\; \frac{\min(1, \lambda_0/2)}{2} \min\!\left\{n,\, \frac{\delta^2}{\eta}\right\},
\end{equation}
valid uniformly even at $\eta = 0$ or $\delta^2/\eta > n$. Combining~\eqref{eq:app-cov-lb} and~\eqref{eq:app-info-lb} via $\max(x,y) \ge \frac{1}{2}(x+y)$ establishes the lower bound in Theorem~\ref{thm:scaling}.

\subsection{Upper Bound in the Fixed-Gap Regime (\texorpdfstring{$\delta \ge s_0 / 4$}{delta >= s0/4})}

By Theorem~\ref{thm:variational}, it suffices to exhibit a single deterministic menu $M^*$ of size at most $K$ and a selection channel $Q_B$ against $B \sim U$ achieving escape $\ge a$ and $I_U(B;J) \le \kl(a \Vert m) + \eta$. Draw $M = (H_1,\dots,H_K)$ i.i.d.\ uniformly from $\calH$ (merging duplicates after selection without increasing $I$). For every $M$, $\E_U[Z_M(B) \mid M] = m$; for every $B$, $K Z_M(B) \sim \Bin(K,m)$, so $p(M) := \PP_U(|Z_M - m| > c_0 \mid M)$ and $V(M) := \E_U[(Z_M - m)^2 \mid M]$ satisfy $\E_M[p(M)] \le 2 e^{-2c_0^2 K}$ and $\E_M[V(M)] \le \frac{s}{K} \le \frac{1}{4K}$. On $[c_0, 1-c_0]$, $|\partial_z \kl(v \Vert z)| \le 1/c_0$ and $0 \le \partial_z^2 \kl(v \Vert z) \le 1/c_0^2$ uniformly in $v \in [0,1]$.

\paragraph{Case 1: $\tau > 0$ and $K \ge C_1 \ln(1/\tau)$ (with $\delta \ge s_0/4$).}
Set $C_1 := \frac{1}{2c_0^2} + \frac{\ln 24}{4 c_0^3}$. Since $\ln(1/\tau) > 2c_0$, $K \ge C_1\ln(1/\tau)$ ensures $6 e^{-2c_0^2 K} \le \tau/4$. Simultaneous Markov bounds on $p(M)$ and $V(M)$ yield a deterministic menu $M^*$ with $p_* := p(M^*) \le 6 e^{-2c_0^2 K} \le \min(\tau/4, 1/4)$ and $V(M^*) \le \frac{3}{4K}$. On good draws $\mathcal{G} = \{|Z_{M^*} - m| \le c_0\}$, allocate total probability $v := a/(1-p_*) < 1$ uniformly across escaping entries and $1-v$ uniformly across hit entries; on $\mathcal{G}^c$, pick uniformly over all $K$ entries (row KL divergence $0$). Escape is at least $(1-p_*)v = a$. Expanding $z \mapsto \kl(v \Vert z)$ around $m$ on $[c_0, 1-c_0]$ and noting that $\E_U[Z_{M^*} - m] = 0$ implies $|\E_U[\ind_{\mathcal{G}}(Z_{M^*} - m)]| = |\E_U[\ind_{\mathcal{G}^c}(Z_{M^*} - m)]| \le p_*$, we obtain
\[
  I_U(B; J) \;\le\; \E_U\bigl[\ind_{\mathcal{G}}\,\kl(v \Vert Z_{M^*})\bigr]
  \;\le\; \kl(v \Vert m) + \frac{p_*}{c_0} + \frac{3}{8c_0^2 K}.
\]
Setting $\Delta := v - a = \frac{a p_*}{1 - p_*} \le 2p_* \le 1/2$, we have $\kl(v \Vert m) - \kl(a \Vert m) = \Delta\ln\frac{1-m}{m} + h_2(a) - h_2(v) \le 2p_*\ln\frac{1}{2c_0} + \Delta\ln(e/\Delta)$ (using $m \ge 2c_0$ and $|h_2(v)-h_2(a)| \le h_2(\Delta) \le \Delta\ln(e/\Delta)$). On $[0,1]$, $\Delta\ln(e/\Delta) \le \frac{2}{\sqrt{e}}\sqrt{\Delta} \le 2\sqrt{2/e}\,\sqrt{p_*}$. Since $p_* \le 6e^{-2c_0^2 K} \le 6e^{-c_0^2 K}$, $\sqrt{p_*} \le \sqrt{6}\,e^{-c_0^2 K}$, and $e^{-c_0^2 K} \le 1/(e c_0^2 K)$, every tail term is bounded by $O_{c_0}(1/K)$, giving $I_U(B;J) \le \kl(a \Vert m) + C_3^{(1)}(c_0)/K$ with the explicit constant
\[
  C_3^{(1)}(c_0) \;:=\; \frac{3}{8 c_0^2}
  + \frac{6/c_0 + 12\ln\bigl(1/(2c_0)\bigr) + 2\sqrt{12/e}}{e c_0^2}.
\]

\paragraph{Case 2: $K \ge C_2 d$ (covering $\tau = 0$ and tiny $\tau$).}
Set $C_2 := \frac{\ln 2 + \ln 8}{2c_0^2}$. A union bound over $|\calB| \le 2^d$ draws plus Markov on $V(M)$ yields a deterministic menu $M^*$ with zero bad draws ($Z_{M^*}(B) \in [c_0, 1-c_0]$ for all $B$) and $V(M^*) \le 1/K$. Allocating probability $v = a$ uniformly across escaping entries and $1-a$ uniformly across hit entries on every draw (valid even at $a = 1$) gives exact escape $a$ and $I_U(B;J) \le \kl(a \Vert m) + \frac{1}{2c_0^2 K}$.

Setting $C_3 := \max\{1, C_3^{(1)}(c_0), \frac{1}{2c_0^2}\}$, $K_{\mathrm{cov}} := \min\{\lceil C_2 d \rceil, \lceil C_1\ln(1/\tau) \rceil\}$, $K_{\mathrm{info}} := \lceil C_3/\eta \rceil$, and $K := \min\{n, \max(K_{\mathrm{cov}}, K_{\mathrm{info}})\}$ (reverting to the full menu $K = n$ when $\max(K_{\mathrm{cov}}, K_{\mathrm{info}}) \ge n$ or $\eta = 0$) achieves escape $\ge a$ at slack $\le \eta$. Because $\delta \in [s_0/4, 1]$ implies $\min\{n, 1/\eta\} \asymp_{h,\xi} \min\{n, \delta^2/\eta\}$ and $\min\{d, \ln(1/\tau)\} \ge \min(1, 2c_0) > 0$, this yields $K = O_{h,\xi}(\min\{d, \ln(1/\tau)\} + \min\{n, \delta^2/\eta\})$.

\subsection{Proof of Lemma~\ref{lem:near-blind} and Upper Bound Near the Blind Value (\texorpdfstring{$0 < \delta < s_0/4$}{0 < delta < s0/4})}

\begin{proof}[Proof of Lemma~\ref{lem:near-blind}]
Let $0 < \delta = a - m < s_0/4$ and $2 \le K \le n$. Since $\E_M[\Var_U(Z_M \mid M)] = s/K$, there exists a deterministic menu $M^*$ of size at most $K$ with $\E_U[Z_{M^*}] = m$ and $V := \Var_U(Z_{M^*}) \le s/K \le s/2$. (Note that $M^*$ must contain at least two distinct patterns, else $V = s > s/2$.) Hence $s - V \ge s/2 \ge s_0/2$, so
\[
  c \;:=\; \frac{\delta}{s - V} \;\le\; \frac{s_0/4}{s_0/2} \;=\; \frac{1}{2}.
\]
Define $u(z) := z + c z(1-z)$ on $[0, 1]$. For $z \in (0,1)$, $u(z) > z > 0$ and $1 - u(z) = (1-z)(1-cz) \ge (1-z)/2 > 0$, while $u(0) = 0$ and $u(1) = 1$. On each draw $B$ with miss fraction $z = Z_{M^*}(B) \in (0,1)$, assign total probability $u(z)$ uniformly to escaping entries and $1-u(z)$ uniformly to hit entries; on $z \in \{0,1\}$, sample uniformly over all $K$ entries (divergence $0$). Merging duplicates after selection weakly reduces $I_U$ by data processing. Expected escape is exact:
\[
  \E_U\bigl[u(Z_{M^*})\bigr] \;=\; m + c\,\E_U\bigl[Z_{M^*}(1 - Z_{M^*})\bigr] \;=\; m + \frac{\delta}{s - V}(s - V) \;=\; m + \delta \;=\; a.
\]

For the information cost, set $A := 1 + c(1-z)$ and $B := 1 - cz$ for $z \in (0,1)$, so $u(z) = zA$ and $1 - u(z) = (1-z)B$. The channel's row KL divergence $\KL(Q_B \Vert r_{\mathrm{unif}})$ on a draw with miss fraction $z$ is
\[
  f(z, c) \;:=\; \kl\bigl(u(z) \Vert z\bigr) \;=\; z A \ln A + (1 - z) B \ln B,
\]
extending continuously to $f(0,c) = f(1,c) = 0$. For fixed $c \in (0, 1/2]$, differentiating twice in $z \in (0,1)$ gives $\partial_z f(z,c) = (1 + c - 2cz)\ln(A/B) - c$ and
\[
  \partial_z^2 f(z, c) \;=\; -2c\ln\!\left(\frac{A}{B}\right) + c^2\!\left(\frac{z}{A} + \frac{1 - z}{B}\right)
  \;\le\; c^2\!\left(-\frac{2}{A} + \frac{1}{B}\right) \;\le\; 0,
\]
where the first inequality uses $\ln(A/B) \ge 1 - B/A = c/A$ and $A > B$ (so $z/A + (1-z)/B \le 1/B$), and the second holds because $B = 1 - cz \ge 1 - c \ge c$ for $c \le 1/2$, whence $A = B + c \le 2B$. Thus $z \mapsto f(z,c)$ is concave on $[0,1]$, and Jensen's inequality gives $I_U(B;J) \le \E_U[f(Z_{M^*}, c)] \le f(m, c)$.

Finally, at $z = m$ we have $0 \le \partial_c f(m, \tilde c) = s\ln\frac{1 + \tilde c(1-m)}{1 - \tilde c m} \le \frac{s\tilde c}{1 - \tilde c m} \le 2s\tilde c$ for all $\tilde c \in [0, 1/2]$. Setting $c_{\mathrm{ref}} := \delta / s$ gives $f(m, c_{\mathrm{ref}}) = \kl(a \Vert m)$, $0 \le c - c_{\mathrm{ref}} = \frac{\delta V}{s(s-V)} \le \frac{2\delta V}{s^2}$, and $c \le 2\delta/s$. Integrating $\partial_c f(m,\tilde c) \le 2sc$ from $c_{\mathrm{ref}}$ to $c$ yields
\[
  I_U(B; J) \;\le\; f(m, c)
  \;\le\; \kl(a \Vert m) + 2 s c (c - c_{\mathrm{ref}})
  \;\le\; \kl(a \Vert m) + \frac{8 \delta^2 V}{s^2}
  \;\le\; \kl(a \Vert m) + \frac{8}{s_0}\,\frac{\delta^2}{K},
\]
using $V \le s/K$.
\end{proof}

To conclude Theorem~\ref{thm:scaling} for $0 < \delta < s_0/4$, set $C' := \max\{1, 8/s_0\}$ and $K_{\mathrm{cand}} := \max\{2, \lceil C'\delta^2/\eta \rceil\}$, taking $K := \min\{n, K_{\mathrm{cand}}\}$ (reverting to the full menu $K = n$ if $K_{\mathrm{cand}} \ge n$ or $\eta = 0$). If $K_{\mathrm{cand}} < n$, then $\delta^2/\eta < n$ and $K \le 3 + C'\min\{n, \delta^2/\eta\}$; if $K_{\mathrm{cand}} \ge n$, then (for $n \ge 3$) $C'\delta^2/\eta \ge n - 1 \ge n/2$ so $n \le 2C'\min\{n, \delta^2/\eta\}$. Because $\min\{d, \ln(1/\tau)\} \ge \min(1, 2c_0) > 0$, the constant $+3$ is absorbed into a constant depending solely on $(h, \xi)$. This completes the proof of Theorem~\ref{thm:scaling}. \hfill $\square$

%% file: sections/app_c_remaining_proofs.tex
\section{Proofs of Corollary~\ref{cor:phase-transition}, Proposition~\ref{prop:rare}, Theorems~\ref{thm:general}--\ref{thm:window}, and Proposition~\ref{prop:noisy}}
\label{app:remaining}

\subsection{Proof of Corollary~\ref{cor:phase-transition} (Three-Regime Phase Transition)}

\begin{proof}
Apply Theorem~\ref{thm:scaling} (in its fixed-gap specialization $a \ge m + \kappa$ with constants $c_L, c_U > 0$ depending on $(h,\xi,\kappa)$) and write $n = \binom{d}{h}$.

\paragraph{Subcritical regime ($\delta \le L \le L_c - \delta$, $K = o(n)$).}
Since $m \in [2c_0, 1-2c_0]$ uniformly and $\delta \le L \le L_c - \delta$, $a_* := u_m(L)$ stays uniformly in $[m + \kappa_1, 1 - \kappa_2]$ for constants $\kappa_1, \kappa_2 > 0$ depending on $(h,\xi,\delta)$, and $\frac{\partial}{\partial a}\kl(a \Vert m) = \ln\frac{a(1-m)}{m(1-a)} \in [b_1, b_2]$ on $[m+\kappa_1/2, 1-\kappa_2/2]$. For any fixed $s > 0$ and large $K$, setting $a = a_* - s/K$ gives $\tau \ge \kappa_2$ ($\ln(1/\tau) = O(1)$) and $\eta = \kl(a_* \Vert m) - \kl(a_* - s/K \Vert m) \in [b_1 s/K, b_2 s/K]$; since $K = o(n)$, $\min\{n, 1/\eta\} = 1/\eta \in [\frac{K}{b_2 s}, \frac{K}{b_1 s}]$. Evaluating this comparison at $s_+ > c_U/b_1$ (making $K_{\min} \le K$, so $D_K(L) \le D_\infty(L) + s_+/K$) and separately at $s_- \in (0, c_L/b_2)$ (making $K_{\min} > K$, so $D_K(L) > D_\infty(L) + s_-/K$) yields $D_K(L) = D_\infty(L) + \Theta(1/K)$.

\paragraph{Critical regime ($|L - L_c| = o(1/K)$, $K = o(n)$).}
For $\tau \in (0, 1 - m)$, $L_c - \kl(1-\tau \Vert m) = -\tau\ln\tau - (1-\tau)\ln(1-\tau) + \tau\ln((1-m)/m) = \tau\ln(1/\tau) + O(\tau)$ uniformly over $m \in [2c_0, 1-2c_0]$. For any fixed $s > 0$, setting $\tau = s/(K\ln K)$ gives $\ln(1/\tau) = (1+o(1))\ln K$ and $\eta = L - \kl(1-\tau \Vert m) = \frac{s}{K}(1+o(1))$, so $1/\eta = \frac{K}{s}(1+o(1)) = o(n)$ dominates $\min\{d, \ln(1/\tau)\} = O(\ln K)$. Choosing $s_+ > c_U$ (giving $D_K(L) \le s_+/(K\ln K)$) and $s_- \in (0, c_L)$ (giving $D_K(L) > s_-/(K\ln K)$) yields $D_K(L) = \Theta(1/(K\ln K))$.

\paragraph{Supercritical regime ($L \ge L_c + \delta$, $K = o(d)$).}
Every target $a = 1-\tau \in [m+c_0, 1]$ has slack $\eta \ge \delta$, so $\min\{n, 1/\eta\} \le 1/\delta = O(1)$. For any fixed $s > 0$, setting $\tau = e^{-sK}$ gives $\ln(1/\tau) = sK < d$ for large $d$; choosing $s_- < 1/c_U$ (giving $D_K(L) \le e^{-s_- K}$) and $s_+ > 1/c_L$ (giving $D_K(L) > e^{-s_+ K}$) yields $D_K(L) = \exp[-\Theta(K)]$. At $\tau = 0$, $K_{\min} \le c_U(d + 1/\delta)$, so $K \ge C d$ attains $D_K(L) = 0$. At $L = 0$, $J \perp B \mid M$ yields $D_K(0) = 1 - m$.
\end{proof}

\subsection{Proof of Proposition~\ref{prop:rare} (Vanishing Miss Probability and Rare-Event Sandwich)}

\begin{proof}
Suppose $m \to 0$ with $0 < m < 1$.
\begin{enumerate}
  \item If $Km \to 0$,~\eqref{eq:universal-bounds} gives $0 \le A_K(L) \le Km \to 0$ for every $L \ge 0$.
  \item If $Km \to \infty$ and $L / \ln(1/m) \to \ell \in [0,\infty]$, then $a := A_K(L) \le u_m(L)$ satisfies $L \ge \kl(a \Vert m) \ge a\ln(1/m) - \ln 2$, giving $\limsup A_K(L) \le \min\{1, \ell\}$. Conversely, drawing $K$ i.i.d.\ uniform patterns from $\calH$ (merging duplicates after selection without increasing $I$) gives $N \sim \Bin(K, m)$. Choosing uniformly among missed entries when $N > 0$ (and uniformly among all $K$ when $N = 0$) achieves escape $a_1 = 1 - (1-m)^K \ge 1 - e^{-Km} \to 1$ at cost at most $L_1 := \E[\ind_{\{N>0\}}\ln(K/N)]$. Splitting at $N = Km/2$ and applying Chernoff's bound $\PP(N < Km/2) \le e^{-Km/8}$ yields
  \begin{align*}
    L_1 &\;\le\; \ln\!\left(\frac{2}{m}\right) + \PP(N < Km/2)\ln K \\
        &\;\le\; \ln(1/m) + \ln 2 + e^{-Km/8}\bigl(\ln(Km) + \ln(1/m)\bigr)
        \;=\; \bigl(1 + o(1)\bigr)\ln(1/m).
  \end{align*}
  Concavity of $L \mapsto A_K(L)$ with $A_K(0) = m \ge 0$ yields $A_K(L) \ge \min\{1, L/L_1\}\, a_1 \to \min\{1, \ell\}$.
  \item For the sandwich~\eqref{eq:rare-sandwich} ($K \ge 2$), the upper bound combines $A_K(L) \le A_K(\infty) = q_K$ with $L \ge \kl(A_K(L) \Vert m) \ge A_K(L)\ln(1/m) - \ln 2$. For the lower bound, against $B \sim U$ fix a deterministic menu $M^*$ of size at most $K$ achieving $A_K(\infty) = q_K$. On each covered draw (probability $q_K$), choose one deterministic escaping entry in $M^*$ (row KL from uniform equals $\ln |M^*| \le \ln K$); on uncovered draws, sample uniformly over $M^*$ (row KL $= 0$). Thus escape $q_K$ is achieved at mutual information at most $q_K \ln K$. Time-sharing with blind choice via concavity of $A_K$ gives $A_K(L) \ge \min\{1, L/(q_K \ln K)\}\, q_K = \min\{q_K, L/\ln K\}$. When $m \to 0$ and $Km = \Theta(1)$, $\ln K = \ln(1/m) + O(1)$, so truncating at $q_K \le 1$ gives $A_K(L) = \min\{q_K, L/\ln(1/m)\} + O(1/\ln(1/m))$ uniformly over $L \ge 0$. (Note that even at $Km = 1$, $q_K$ depends on geometry: for $h=1$, $(d,b) = (K, K-1)$ gives $q_K = 1$, whereas $(d,b) = (2K, 2K-2)$ gives $q_K = 1 - \binom{K}{2}/\binom{2K}{2} \to 3/4$.)\qedhere
\end{enumerate}
\end{proof}

\subsection{Proof of Theorem~\ref{thm:general} (General Binary Policies)}

\begin{proof}
Let $\lambda^*$ attain the primal optimum $m_* = \max_H \sum_B \lambda_B^* F_H(B)$ in~\eqref{eq:lp-minimax}. For any menu law $P(M)$ independent of $B \sim \lambda^*$ and channel $P(J \mid B, M)$ with $I(B; J \mid M) \le L$, compare $P(M,B,J) = P(M)\lambda^*(B)P(J \mid B, M)$ against $Q(M,B,J) = P(M)\lambda^*(B)P(J \mid M)$. Then $\KL(P \Vert Q) = I(B; J \mid M) \le L$, and binary data processing on $(M,B,J) \mapsto F_{H_J}(B)$ gives $\kl(a \Vert p) \le L$, where $a = \E_P[F_{H_J}(B)]$ and $p = \E_Q[F_{H_J}(B)] \le m_*$. If $a > m_* \ge p$, monotonicity of $z \mapsto \kl(a \Vert z)$ on $(0, a)$ yields $\kl(a \Vert m_*) \le \kl(a \Vert p) \le L$, hence $a \le u_{m_*}(L)$ (and strictly $a < 1$ whenever $L < -\ln m_*$). Thus $A_K(L) \le u_{m_*}(L)$ for every $K$.

Conversely, let $\mu^*$ attain $m_* = \min_B \sum_H \mu_H^* F_H(B)$ with $\supp(\mu^*)$ fitting in a single feasible menu $M$ of size $\le K$. For $a = u_{m_*}(L) \in [m_*, 1]$ and $z_B := \sum_H \mu_H^* F_H(B) \ge m_*$, set $Q_B := \mu^*$ if $z_B \ge a$, and otherwise set $Q_B(H) := \mu_H^* \frac{a}{z_B}$ on $F_H(B)=1$ and $\mu_H^* \frac{1-a}{1-z_B}$ on $F_H(B)=0$. Every draw achieves escape at least $a$ with $\KL(Q_B \Vert \mu^*) \le \kl(a \Vert m_*) \le L$ (zero when $z_B \ge a$). Against every audit law $\lambda \in \Delta(\calB)$, $I_\lambda(B;J) \le \E_\lambda[\KL(Q_B \Vert \mu^*)] \le L$ and expected escape is at least $u_{m_*}(L)$, giving $A_K(L) \ge u_{m_*}(L)$. Combining both inequalities establishes equality $A_K(L) = u_{m_*}(L)$ at every optimal primal law $\lambda^*$, and setting $a = 1$ yields the exact minimax certain-escape threshold $L_c = -\ln m_*$. Against a suboptimal audit law $\lambda$, escape can strictly exceed $u_{m_*}(L)$ and the threshold can be smaller: for the $2 \times 2$ identity escape matrix $F = I_2$, $m_* = 1/2$ and the minimax threshold under uniform $\lambda^* = (1/2, 1/2)$ is $\ln 2$ nats, whereas under the point-mass law $\lambda = (1, 0)$ (always inspecting row~$1$) column~$1$ succeeds blindly at threshold $0$.
\end{proof}

\subsection{Proof of Theorem~\ref{thm:extremal} (Sharp Binomial Lower Envelope)}

\begin{proof}
The upper bound $A_K(L) \le u_m(L)$ follows from Theorem~\ref{thm:general}. For the lower bound, let $\mu^* \in \Delta(\calH)$ attain $m = m_* = \min_B \sum_H \mu_H^* F_H(B)$ in~\eqref{eq:lp-minimax}. Sample $M = (H_1,\dots,H_K)$ i.i.d.\ with replacement from $\mu^*$ before the draw; by co-feasibility, its distinct patterns form a feasible menu of size at most $K$.

Fix any draw $B \in \calB$ and write $p_B := \sum_H \mu_H^* F_H(B) \ge m > 0$. Conditional on $(M, B)$, draw independent marks $W = (W_1,\dots,W_K) \in \{0,1\}^K$ by setting $W_j := 0$ when $F_{H_j}(B) = 0$ and $W_j \sim \mathrm{Bern}(m / p_B)$ when $F_{H_j}(B) = 1$. Then $W_j \le F_{H_j}(B)$, and marginalized over $M$ for any fixed $B$, $(H_j, W_j)$ are i.i.d.\ with $\PP(W_j = 1 \mid B) = p_B \cdot (m/p_B) = m$, so $W \sim \mathrm{Bern}(m)^{\otimes K}$ is independent of $B$ and $Z := \frac{1}{K}\sum_{j=1}^K W_j \sim \Bin(K, m)/K$.

For any $t > 0$, define $Q_W(j) := e^{t W_j}/\sum_{i=1}^K e^{t W_i}$ and $Q_B(j \mid M) := \E[Q_W(j) \mid M, B]$. Against every $\lambda \in \Delta(\calB)$, expected escape is at least $\E[W_J \mid B] = \E[a_t(Z)] =: a_t$ where $a_t(z) = z e^t/(1-z+ze^t)$, while convexity of KL divergence in its first argument gives
\[
  I_\lambda(B; J \mid M) \;\le\; \E_{\lambda, M}\bigl[\KL(Q_B(\cdot \mid M) \Vert r_{\mathrm{unif}})\bigr]
  \;\le\; \E_{\lambda, M, W}\bigl[\KL(Q_W \Vert r_{\mathrm{unif}})\bigr]
  \;=\; t a_t - \E\bigl[g_t(Z)\bigr] \;=:\; L(t).
\]
Merging duplicates in $M$ after selecting $J$ preserves $F_{H_J}(B)$ and weakly reduces $I_\lambda$. Varying $t \in [0,\infty]$ traces the full concave Legendre curve $G_K(m, L)$ (with endpoints $m$ at $L = 0$ and $1-(1-m)^K$ at $L = \infty$), proving $A_K(L) \ge G_K(m, L)$.

\paragraph{Sharpness.}
Fix $K \ge 1$, $L \ge 0$, and rational $m = p/q \in (0, 1)$. Take $h = 1$, $d_r = r q$, $b_r = r(q - p)$ as $r \to \infty$, so $d_r - b_r = m d_r$ and the blind miss probability equals $m$ identically. For $d_r \ge K$, Proposition~\ref{prop:disjoint} yields $A_K^{(r)}(L) = \inf_{t > 0}(L + \E[g_t(N_r/K)])/t$ with $N_r \sim \Hypergeom(d_r, m d_r, K) \Rightarrow \Bin(K, m)$. For every fixed $t > 0$, boundedness of $g_t \in [0, t]$ yields $\limsup_{r \to \infty} A_K^{(r)}(L) \le (L + \E[g_t(Z)])/t$; taking $\inf_{t > 0}$ on the right proves $\limsup_{r \to \infty} A_K^{(r)}(L) \le G_K(m, L)$.
\end{proof}

\subsection{Proof of Theorem~\ref{thm:window} (Critical Transition Window and Finite-Population Correction)}

\begin{proof}
We treat the symmetric disjoint-menu sequence ($Kh \le d$ for every index, $K \to \infty$, $b/d \to x \in (0,1)$, $K/d \to \rho \in [0, 1/h]$) and note the identical specialization to $G_K$.

\paragraph{Step 1: Variance expansion.}
For $K$ pairwise disjoint $h$-sets $H_1,\dots,H_K$, let $I_j := \ind\{B \cap H_j = \varnothing\}$ and $Z := \frac{1}{K}\sum_{j=1}^K I_j$. Setting $p_{j,d} := \binom{d-b}{j}/\binom{d}{j}$, we have $m_d = p_{h,d}$ and $K\Var(Z) = m_d(1-m_d) + (K-1)(p_{2h,d} - m_d^2)$. Writing $x_d := b/d \to x$,
\[
  \frac{p_{2h,d}}{m_d^2}
  \;=\; \prod_{i=0}^{h-1} \frac{(d - b - h - i)(d - i)}{(d - h - i)(d - b - i)}
  \;=\; \prod_{i=0}^{h-1} \left(1 - \frac{h x_d}{(1 - x_d)d} + O(d^{-2})\right)
  \;=\; 1 - \frac{h^2 x_d}{(1 - x_d)d} + O(d^{-2}),
\]
whence $K\Var(Z)/(2m_d^2) = \frac{1-m_d}{2m_d} - \frac{K-1}{d}\frac{h^2 x_d}{2(1-x_d)} + O(K d^{-2}) \to c_\rho \ge 0$.

\paragraph{Step 2: Martingale concentration and saturation expansion.}
Label the $Kh$ roles in $\bigcup_{j=1}^K H_j$ as $1,\dots,Kh$, set $X_t := \ind\{t \in B\}$, and form the Doob martingale $Y_t := \E[Z \mid X_1,\dots,X_t]$ ($Y_0 = m_d$, $Y_{Kh} = Z$). Conditional on $(X_1,\dots,X_{t-1})$ (whenever both $X_t = 0$ and $X_t = 1$ remain feasible), couple $(X_{t+1},\dots,X_d)$ under $X_t = 1$ to $X_t = 0$ by flipping one uniformly chosen zero coordinate $s \in \{t+1,\dots,d\}$ to $1$. Only roles $t$ and $s$ change, altering at most two disjoint pattern indicators $I_j$, so $|Y_t - Y_{t-1}| \le 2/K$ almost surely. By Azuma--Hoeffding,
\[
  \PP\bigl(|Z - m_d| > s\bigr) \;\le\; 2\exp\!\left(-\frac{K s^2}{8h}\right),
\]
giving $\E[|Z - m_d|^3] = O(K^{-3/2})$. Expanding $-\ln Z$ at $m_d$ on $E := \{|Z - m_d| \le m_d/2\}$ and using $\PP(E^c) = e^{-\Omega(K)}$ with $|\ind_{\{Z>0\}}\ln Z| \le \ln K$ yields $L_* = -\ln m_d + \frac{\Var(Z)}{2m_d^2} + O(K^{-3/2})$, so $K(L_* - L_c) \to c_\rho$. For $Z \sim \Bin(K, m)/K$, Hoeffding's inequality and $\Var(Z) = m(1-m)/K$ yield $K(L_* - L_c) \to c_0 = (1-m_0)/(2m_0)$.

\paragraph{Step 3: Exact transition window and logarithmic tilt expansion.}
Set $p_0 := \PP(Z = 0) = e^{-\Omega(K)}$, and define $R$ piecewise by $R := (1 - Z)/Z$ on $\{Z > 0\}$ and $R := 0$ on $\{Z = 0\}$. Since $R \le 2/m_d$ on $E$ and $R \le K$ on $E^c$, we have $\E[R] \to r := \frac{1-m_0}{m_0} > 0$ and $\sup_K \E[R^2] < \infty$. At tilt $t > 0$ with $w := e^{-t}$, factoring $Z e^t$ out of $1 - Z + Z e^t = Z e^t(1 + wR)$ on $\{Z > 0\}$ gives the exact identities
\[
  D(t) - p_0 \;=\; \E\!\left[\frac{w R}{1 + w R}\right],
  \qquad
  L_* - L(t) \;=\; \E\bigl[\ln(1 + w R)\bigr] + t\bigl(D(t) - p_0\bigr).
\]
Using $0 \le wR - \frac{wR}{1+wR} \le w^2 R^2$ and $0 \le wR - \ln(1+wR) \le \frac{1}{2}w^2 R^2$ with $\sup_K \E[R^2] < \infty$ yields, as $t \to \infty$,
\[
  D(t) - p_0 \;=\; w\,\E[R]\bigl(1 + O(w)\bigr),
  \qquad
  L_* - L(t) \;=\; (1 + t)\,w\,\E[R]\bigl(1 + O(w)\bigr),
\]
and dividing cancels $\E[R]$ directly to give $D(t) - p_0 = \frac{L_* - L(t)}{1 + t}(1 + O(e^{-t}))$. Now fix $u \in \R$:
\begin{itemize}
  \item \emph{Case $u < c_\rho$:} The deficit $\Delta_K := L_* - L_c - u/K = \frac{c_\rho - u + o(1)}{K} > 0$ forces the solving tilt $t_K \to \infty$ (since any fixed tilt leaves $\liminf (L_* - L(t_0)) > 0$). Solving $\Delta_K = r(1 + t_K)e^{-t_K}(1 + o(1))$ by taking logarithms twice yields~\eqref{eq:tilt-loglog}:
  \[
    t_K \;=\; \ln K + \ln\ln K + \ln\!\frac{r}{c_\rho - u} + o(1),
    \qquad
    D_K(L_c + u/K) - p_0 \;=\; \frac{\Delta_K}{1 + t_K}\bigl(1 + O(e^{-t_K})\bigr).
  \]
  Since $t_K / \ln K \to 1$ and $p_0 = e^{-\Omega(K)} = o(1/(K\ln K))$, $K\ln K\,D_K(L_c + u/K) \to c_\rho - u$.
  \item \emph{Case $u > c_\rho$:} For all large $K$, $L_c + u/K > L_*$, so $D_K(L_c + u/K) = p_0 = e^{-\Omega(K)}$ and $K\ln K\,D_K(L_c + u/K) \to 0$.
  \item \emph{Case $u = c_\rho$:} Monotonicity in $L$ gives $0 \le \limsup K\ln K\,D_K(L_c + c_\rho/K) \le \lim K\ln K\,D_K(L_c + (c_\rho - \varepsilon)/K) = \varepsilon$ for every $\varepsilon > 0$; letting $\varepsilon \downarrow 0$ yields $0 = \pos{c_\rho - c_\rho}$.\qedhere
\end{itemize}
\end{proof}

\subsection{Proof of Proposition~\ref{prop:noisy} (Noisy Provenance Flags)}

\begin{proof}
Assume $0 < \alpha < 1$, $\alpha \le s \le 1$, and conditional on $(B, H)$ that flags $(X_i)_{i \in B}$ are mutually independent with $X_i \sim \mathrm{Bernoulli}(s)$ for $i \in H$ and $X_i \sim \mathrm{Bernoulli}(\alpha)$ otherwise ($H = \varnothing$ when clean). Under $H = \varnothing$ and $B \sim U$, $P_0(B, x) = |\calB|^{-1} \alpha^{y}(1-\alpha)^{b-y}$ where $y := \sum_{i=1}^b x_i$. (Without conditional independence across omitted roles, $\Lambda(y)$ need not be nondecreasing: at $d=4, b=h=2, \alpha=1/2, s=3/5$ with omitted roles sharing one $\mathrm{Bernoulli}(3/5)$ flag, $\Lambda(0,1,2) = (29/30, 5/6, 41/30)$, and holding on $\{0,2\}$ beats the upper-tail test at $\gamma = 1/2$: $7/12 > 11/20$, \texttt{precision\_check.py}.)

To upper-bound any randomized level-$\gamma$ test $\phi(B, X) \in [0,1]$ ($\E_0[\phi] \le \gamma$), place a uniform prior $H \sim \mathrm{Unif}(\calH)$ independent of $B$. Conditional on $B$ and $R = |B \cap H| = r \in \{0,\dots,\min(b,h)\}$, $B \cap H$ is uniform among all $\binom{b}{r}$ size-$r$ subsets of $B$. Writing $P_{\mathrm{mix}}(B, x)$ for the mixture law, the likelihood ratio depends only on $y = \sum_{i=1}^b x_i$:
\[
  \Lambda(y) \;:=\; \frac{P_{\mathrm{mix}}(B, x)}{P_0(B, x)} \;=\; \sum_{r=0}^{\min(b,h)} \PP(R = r)\,\Lambda_r(y),
\]
where $\PP(R = r) = \binom{h}{r}\binom{d-h}{b-r}/\binom{d}{b}$ and $\Lambda_r(y)$ is the conditional likelihood ratio given $R = r$:
\begin{itemize}
  \item At $r = 0$ or $s = \alpha$, $\Lambda_r(y) \equiv 1$ (constant, hence nondecreasing in $y$).
  \item At $s = 1$ and $r \ge 1$, all $r$ omitted roles must flag, so $\Lambda_r(y) = 0$ for $y < r$ and $\Lambda_r(y) = \frac{\binom{b-r}{y-r}}{\binom{b}{y}}\alpha^{-r} = \alpha^{-r}\prod_{j=0}^{r-1} \frac{y-j}{b-j}$ for $y \ge r$, which is nondecreasing in $y$.
  \item For $\alpha \le s < 1$ and $r \ge 1$, averaging over the $\binom{b}{r}$ equally likely placements of $B \cap H$ inside $B$ yields
  \[
    \Lambda_r(y)
    \;=\; \sum_{k=0}^{r} \frac{\binom{r}{k}\binom{b-r}{y-k}}{\binom{b}{y}}
          \left(\frac{s}{\alpha}\right)^k \left(\frac{1-s}{1-\alpha}\right)^{r-k}
    \;=\; \left(\frac{1-s}{1-\alpha}\right)^r \E_{K \sim \Hypergeom(b, r, y)}\!\left[\left(\frac{s(1-\alpha)}{\alpha(1-s)}\right)^K\right].
  \]
  Because $\Hypergeom(b, r, y)$ is stochastically nondecreasing in $y$ (coupling $y \to y+1$ by flagging one uniformly chosen unflagged coordinate) and $\frac{s(1-\alpha)}{\alpha(1-s)} \ge 1$, $\Lambda_r(y)$ is nondecreasing in $y$.
\end{itemize}
Hence $\Lambda(y)$ is nondecreasing in $y$ in all cases. By Neyman--Pearson \citep{neyman1933problem}, for every $\gamma \in [0,1]$ (including $\gamma = 0$, where $\phi \equiv 0$ since $P_0 > 0$ everywhere, and $\gamma = 1$, where $\phi \equiv 1$), a randomized upper-tail test $\phi^*(Y)$ maximizes $\E_{\mathrm{mix}}[\phi]$ over level-$\gamma$ tests, upper-bounding $\min_{H} \E_H[\phi] \le \E_{\mathrm{mix}}[\phi] \le \E_{\mathrm{mix}}[\phi^*(Y)]$. Under $B \sim U$, the law of $Y$ is identical for every fixed $H \in \calH$, so $\phi^*(Y)$ is an equalizer attaining $\E_H[\phi^*(Y)] = \E_{\mathrm{mix}}[\phi^*(Y)]$ for all $H \in \calH$, proving minimax optimality.
\end{proof}

%% file: sections/app_d_reproducibility.tex
\clearpage
\section{Extended Synthetic Numerical Verification}
\label{app:repro}

All synthetic calculations and archival replay checks (available at \url{https://github.com/openkedge/pdds/tree/main/audit-scaling-late-choice}) reproduce from \texttt{verify.py}, \texttt{rates.py}, \texttt{policy.py}, \texttt{extremal.py}, \texttt{window\_check.py}, \texttt{equation10\_review.py}, \texttt{frontier\_review.py}, and \texttt{precision\_check.py} under \texttt{OPENBLAS\_NUM\_THREADS=1} without model or network calls. Exact integer arithmetic enumerates discrete binomial and hypergeometric count arrays in \texttt{verify.py} (twelve-role menus, Gram/Tur\'an checks), \texttt{rates.py} ($K \le 256$), \texttt{extremal.py} ($h \in \{1,2\}$, $K \le 512$), and \texttt{window\_check.py} ($K = 64$), whereas \texttt{extremal.py}'s $h=1$ window sweep ($K \le 16{,}384$) and \texttt{verify.py}'s rare-event check ($K \le 10^4$) evaluate probabilities via \texttt{scipy.stats} floating-point PMFs (integer-count cross-checks in \texttt{precision\_check.py} agree with the reported values in Tables~\ref{tab:window-check} and~\ref{tab:window-kink} at the displayed precision). Legendre inversions use \texttt{scipy.optimize.brentq} with \texttt{xtol}\,$= 10^{-13}$ (\texttt{rates.py}, \texttt{extremal.py}, \texttt{window\_check.py}), \texttt{xtol}\,$= 10^{-14}$ (\texttt{verify.py} \texttt{inv}), and SciPy's default tolerance (\texttt{xtol}\,$= 2\times 10^{-12}$, \texttt{rtol}\,$= 8.88\times 10^{-16}$) in \texttt{verify.py} \texttt{frontier()}; linear programs (\texttt{policy.py}) use HiGHS.

\subsection{Three-Regime Scaling Illustration (\texorpdfstring{\texttt{rates.py}}{rates.py})}

Figure~\ref{fig:scaling-regimes} and Table~\ref{tab:rates-summary} numerically illustrate Corollary~\ref{cor:phase-transition} and Theorem~\ref{thm:window} along $d = K^2$, $h = 2$, $b = d/2$ for $K \in \{8,16,32,64,128,256\}$. At $K = 8$, $L_c$ already exceeds the disjoint saturation cost $L_*$, so $D_8(L_c) = D_8(2L_c) = \PP(N=0) = 0.083935$. For Panel~C ($L = 2L_c$), the exact limiting supercritical exponent is $\ln(4/3) \approx 0.287682$ in natural logs (corresponding to plotted base-$10$ slope $\log_{10}(4/3) \approx 0.124939$): expanding falling factorials shows that on the $2K$ designated roles, the joint audit-indicator law relative to independent fair coin flips has density ratio $\exp(O(K^2/d)) = \exp(O(1))$ uniformly, the independent probability that every pair is hit is $(3/4)^K$, and $2L_c > L_*$ eventually by Theorem~\ref{thm:window}.

\input{figures/fig2_scaling_regimes}

\begin{table}[!ht]
\caption{Detection probabilities and normalized ratios for $d = K^2$, $h = 2$, $b = d/2$ (\texttt{rates.py}; exact integer count enumeration with floating-point distribution evaluation and root-finding). Here $D_{\mathrm{sub}} = D_K(L_c/2)$, $D_{\mathrm{crit}} = D_K(L_c)$, $D_{\mathrm{super}} = D_K(2L_c)$, and $D_\infty = 1 - u_m(L_c/2)$.}
\label{tab:rates-summary}
\begin{center}
\begin{tabular}{@{}rrrrrrr@{}}
\toprule
$K$ & $D_{\mathrm{sub}}$ & $K(D_{\mathrm{sub}} - D_\infty)$ & $D_{\mathrm{crit}}$ & $K\ln(K)\, D_{\mathrm{crit}}$ & $D_{\mathrm{super}}$ & $-\ln(D_{\mathrm{super}})/K$ \\
\midrule
$8$   & $0.236235$ & $0.36319$ & $8.394\times 10^{-2}$ & $1.3963$ & $8.394\times 10^{-2}$ & $0.3097$ \\
$16$  & $0.210896$ & $0.33961$ & $1.934\times 10^{-2}$ & $0.8579$ & $8.196\times 10^{-3}$ & $0.3003$ \\
$32$  & $0.199770$ & $0.33234$ & $7.056\times 10^{-3}$ & $0.7825$ & $8.125\times 10^{-5}$ & $0.2943$ \\
$64$  & $0.194469$ & $0.32998$ & $3.043\times 10^{-3}$ & $0.8099$ & $8.120\times 10^{-9}$ & $0.2911$ \\
$128$ & $0.191867$ & $0.32909$ & $1.363\times 10^{-3}$ & $0.8467$ & $8.173\times 10^{-17}$ & $0.2894$ \\
$256$ & $0.190575$ & $0.32870$ & $6.215\times 10^{-4}$ & $0.8823$ & $8.312\times 10^{-33}$ & $0.2885$ \\
\bottomrule
\end{tabular}
\end{center}
\end{table}

\subsection{Critical Window and Complete Synthetic Check Suite}

Tables~\ref{tab:window-check} and~\ref{tab:extremal-h2} numerically illustrate the saturation-coefficient limits from \texttt{extremal.py}; Table~\ref{tab:window-kink} documents the finite saturation shift $u_K = K(L_* - L_c) > c_\rho$ at $K = 64$ in Figure~\ref{fig:window-transition} (\texttt{window\_check.py}); and Table~\ref{tab:checks-summary} indexes all automated synthetic cross-checks.

\begin{table}[!ht]
\caption{Finite numerical illustration of $K(L_* - L_c) \to c_\rho$ in Theorem~\ref{thm:window} for $h=1$, $b/d = 1/2$ (\texttt{extremal.py}).}
\label{tab:window-check}
\begin{center}
\begin{tabular}{@{}lrrr@{}}
\toprule
Count law & $K = 256$ & $K = 16{,}384$ & Predicted limit $c_\rho$ \\
\midrule
Binomial limit ($\rho = 0$)          & $0.502961$ & $0.500046$ & $0.500000$ \\
Hypergeometric, half population ($d = 2K$) & $0.251228$ & $0.250019$ & $0.250000$ \\
Complete population ($d = K$)        & $0$        & $0$        & $0$        \\
\bottomrule
\end{tabular}
\end{center}
\end{table}

\begin{table}[!ht]
\caption{Finite-kink diagnostic at $K = 64$ ($h = 1$, $b/d = 1/2$, Figure~\ref{fig:window-transition}; \texttt{window\_check.py}): the finite saturation point $u_{64} = 64(L_* - L_c)$ exceeds $c_\rho$, so $K\ln K\,D_{64}(L_c + c_\rho/64) > 0$ (limit $0$).}
\label{tab:window-kink}
\begin{center}
\begin{tabular}{@{}lrrrr@{}}
\toprule
Figure~\ref{fig:window-transition} ($K = 64$) & $c_\rho$ & $u_{64}$ & $K\ln K\,D_{64}$ at $u = c_\rho$ & Limit \\
\midrule
Binomial envelope ($\rho = 0$)         & $0.500$ & $0.512241$ & $0.004212$ & $0$ \\
Half population ($d = 2K$, $\rho=1/2$) & $0.250$ & $0.255009$ & $0.001598$ & $0$ \\
\bottomrule
\end{tabular}
\end{center}
\end{table}

\begin{table}[!ht]
\caption{Finite-population coefficient illustration at $K = 512$, $b = d/2$ (\texttt{extremal.py}).}
\label{tab:extremal-h2}
\begin{center}
\begin{tabular}{@{}rrrrr@{}}
\toprule
$h$ & $d / K$ ($1/\rho$) & Predicted $c_\rho$ & Observed $K(L_* - L_c)$ & Observed $K\ln(K)\, D_K(L_c)$ \\
\midrule
$1$ & $2$ & $0.2500$ & $0.250612$ & $0.1418$ \\
$1$ & $4$ & $0.3750$ & $0.376011$ & $0.2217$ \\
$2$ & $2$ & $0.5000$ & $0.502950$ & $0.2736$ \\
$2$ & $4$ & $1.0000$ & $1.006289$ & $0.5863$ \\
\bottomrule
\end{tabular}
\end{center}
\end{table}

\begin{table}[!ht]
\caption{Summary of finite synthetic cross-checks across \texttt{verify.py}, \texttt{rates.py}, \texttt{policy.py}, \texttt{extremal.py}, \texttt{window\_check.py}, \texttt{equation10\_review.py}, \texttt{frontier\_review.py}, and \texttt{precision\_check.py}.}
\label{tab:checks-summary}
\begin{center}
\begin{tabular}{@{}>{\raggedright\arraybackslash}p{0.20\linewidth}>{\raggedright\arraybackslash\footnotesize}p{0.23\linewidth}>{\raggedright\arraybackslash}p{0.51\linewidth}@{}}
\toprule
Verification target & Script & Verified synthetic outcome \\
\midrule
Twelve-role menu counts & \texttt{verify.py}, \texttt{frontier\_review.py} & Exact enumeration of all $495$ draws for disjoint menus $K=1,\dots,6$ matches inclusion--exclusion (Table~\ref{tab:example-12}, Figure~\ref{fig:frontier}); at $K=5$ under full disclosure, five disjoint pairs give $0/495$ detected panels whereas five star pairs sharing one role give $165/495 = 1/3$. \\
Noisy-flag Neyman--Pearson & \texttt{verify.py}, \texttt{precision\_check.py} & Mixture likelihood ratio verified nondecreasing in $Y$ under conditional independence for $\alpha = 1\%$, $s \in \{0.95, 1.0\}$, $\gamma \in \{0, 0.01, 0.05\}$; at $s=0.95$, clean hold $= 3.94\%$, any-flag power $= 56.87\%$, optimal power $= 21.07\%$ ($\gamma=1\%$) and $57.35\%$ ($\gamma=5\%$). Exact-fraction correlated-flag check ($d=4, b=h=2$) verifies non-monotone ratios $(29/30, 5/6, 41/30)$. \\
Incidence-Gram identity & \texttt{verify.py}, \texttt{equation10\_review.py} & Exact Vandermonde identity~\eqref{eq:gram-vandermonde}, spectral floor $G \succeq \lambda I$, and constant row means ($m$ for $T$, $m^2$ for normalized $G = T^\top T/|\calB|$) verified across $136$ grids ($4 \le d \le 12$, $h \le 3$). \\
Tur\'an pair-cover formula & \texttt{verify.py} & Exhaustive check over all simple graphs on $3 \le d \le 6$ vertices ($10$ $(d,b)$ pairs) matches Tur\'an's formula; four-triangle cover ($12$ pairs) certified for $d=12, b=7$. \\
Sparse-support KL bound & \texttt{verify.py}, \texttt{equation10\_review.py} & $200$ randomized Dirichlet kernels across ten menu sizes $K \in \{1,2,4,5,7,10,18,32,65,66\}$ ($20$ per size, seed $42$) pass both the generator-tilt bound (\texttt{verify.py}) and the direct test of~\eqref{eq:eta-lb} at the achieved escape rate $a$ (min residual $0.0$ nats, \texttt{equation10\_review.py}). \\
Rare-event scaling & \texttt{verify.py} & Numerically illustrates Proposition~\ref{prop:rare} via SciPy binomial PMFs at $m = K^{-0.6}$, $L = 0.3\ln K$: escape $0.5178$ ($K=10^2$), $0.5040$ ($K=10^3$), $0.5008$ ($K=10^4$) toward $\ell = 0.5$. \\
General policy LP duality & \texttt{policy.py} & Primal--dual equality~\eqref{eq:lp-minimax} and row-reweighted channel cost checked on five-role example ($m_* = 2/3$, $0.585$ bits) and $203$ nondegenerate games out of $256$ samples; $F = I_2$ analytically separates minimax threshold ($\ln 2$) from suboptimal $\lambda = (1,0)$ (threshold $0$). \\
Sharp binomial envelope & \texttt{extremal.py} & Exhaustive enumeration of all $512$ binary $3\times 3$ games: all $174$ interior games pass $3{,}132$ combinations of menu size, tilt, and draw law for Theorem~\ref{thm:extremal}. \\
Critical transition window & \texttt{extremal.py}, \texttt{window\_check.py}, \texttt{precision\_check.py} & Numerically illustrates $K(L_* - L_c) \to c_\rho$ across $K \in \{16,\dots,16{,}384\}$ (Tables~\ref{tab:window-check}--\ref{tab:extremal-h2}) and $u \mapsto K\ln K\,D_K(L_c + u/K)$ (Figure~\ref{fig:window-transition}); integer-count cross-checks confirm Tables~\ref{tab:window-check}--\ref{tab:window-kink} at displayed precision. \\
\bottomrule
\end{tabular}
\end{center}
\end{table}

%% file: figures/fig2_scaling_regimes.tex
% =============================================================================
% Rebuilt Figure (Appendix D): Three-regime finite verification (rates.py)
% Sequence: d = K^2, h = 2, b = d/2, K in {8, 16, 32, 64, 128, 256}
% Exact integer binomial counts + numerical root-finding for Legendre inversion.
% =============================================================================
\begin{figure}[!ht]
\centering
\begin{tikzpicture}[font=\footnotesize]
\definecolor{navy}{HTML}{153652}
\definecolor{tealc}{HTML}{00746A}
\definecolor{rust}{HTML}{B34D22}
\definecolor{gridc}{HTML}{DCE5EA}
\definecolor{axiscol}{HTML}{7A8E9C}

% ============================================================================
% PANEL A: Subcritical (L = L_c / 2)
% Plot D_sub - D_inf on log10 scale vs log2(K); generous padding & larger fonts
% ============================================================================
\begin{scope}[xshift=0cm]
  \def\pw{3.90}
  \def\ph{3.45}
  \foreach \yv/\yl in {-3.0/$10^{-3}$,-2.0/$10^{-2}$,-1.0/$10^{-1}$} {
    \pgfmathsetmacro{\yy}{(\yv+3.55)/2.65*\ph}
    \draw[gridc,line width=0.5pt] (0,\yy) -- (\pw,\yy);
    \node[anchor=east,navy,font=\scriptsize] at (-0.08,\yy) {\yl};
  }
  \draw[axiscol,line width=0.65pt] (0,0) -- (\pw,0);
  \draw[axiscol,line width=0.65pt] (0,0) -- (0,\ph);
  \foreach \idx/\lbl in {0/8,1/16,2/32,3/64,4/128,5/256} {
    \pgfmathsetmacro{\xx}{\idx/5*\pw}
    \draw[axiscol,line width=0.5pt] (\xx,0) -- (\xx,-0.08);
    \node[anchor=north,navy,font=\scriptsize] at (\xx,-0.10) {\lbl};
  }
  % Guide slope 0.33/K
  \draw[axiscol,dashed,line width=0.8pt]
    (0, {(-1.385+3.55)/2.65*\ph}) -- (\pw, {(-2.890+3.55)/2.65*\ph});
  \draw[navy,line width=1.35pt]
    (0/5*\pw, {(-1.343+3.55)/2.65*\ph}) --
    (1/5*\pw, {(-1.673+3.55)/2.65*\ph}) --
    (2/5*\pw, {(-1.984+3.55)/2.65*\ph}) --
    (3/5*\pw, {(-2.288+3.55)/2.65*\ph}) --
    (4/5*\pw, {(-2.590+3.55)/2.65*\ph}) --
    (5/5*\pw, {(-2.891+3.55)/2.65*\ph});
  \foreach \idx/\yv in {0/-1.343,1/-1.673,2/-1.984,3/-2.288,4/-2.590,5/-2.891} {
    \fill[navy] (\idx/5*\pw, {(\yv+3.55)/2.65*\ph}) circle (1.8pt);
  }
  \node[anchor=west,navy,font=\scriptsize] at (0.10,0.28) {$K{=}256{:}\;K\Delta D{=}0.329$};
  \node[anchor=east,axiscol,font=\scriptsize] at (\pw-0.06,{(-1.42+3.55)/2.65*\ph}) {$0.33/K$ guide};
  \node[anchor=south west,navy,font=\footnotesize\bfseries] at (-0.08,\ph+0.18) {A.\ Subcritical ($L{=}L_c/2$)};
  \node[anchor=north,navy,font=\scriptsize] at (\pw/2,-0.52) {Menu size $K$ (log scale)};
  \node[rotate=90,anchor=south,navy,font=\scriptsize] at (-0.82,\ph/2) {$D_K(L) - D_\infty(L)$};
\end{scope}

% ============================================================================
% PANEL B: Critical (L = L_c) — normalized K ln(K) D_K(L_c) vs Theorem 9 c_0 = 1.5
% y in [0, 1.80] -> generous headroom above c_0 = 1.5
% ============================================================================
\begin{scope}[xshift=5.38cm]
  \def\pw{3.90}
  \def\ph{3.45}
  \foreach \yv in {0.0,0.5,1.0,1.5} {
    \pgfmathsetmacro{\yy}{\yv/1.80*\ph}
    \draw[gridc,line width=0.5pt] (0,\yy) -- (\pw,\yy);
    \node[anchor=east,navy,font=\scriptsize] at (-0.08,\yy) {\yv};
  }
  \draw[axiscol,line width=0.65pt] (0,0) -- (\pw,0);
  \draw[axiscol,line width=0.65pt] (0,0) -- (0,\ph);
  \foreach \idx/\lbl in {0/8,1/16,2/32,3/64,4/128,5/256} {
    \pgfmathsetmacro{\xx}{\idx/5*\pw}
    \draw[axiscol,line width=0.5pt] (\xx,0) -- (\xx,-0.08);
    \node[anchor=north,navy,font=\scriptsize] at (\xx,-0.10) {\lbl};
  }
  % Theorem 9 asymptotic limit c_0 = 1.5
  \draw[navy,dashed,line width=1.0pt] (0,{1.50/1.80*\ph}) -- (\pw,{1.50/1.80*\ph});
  \node[anchor=south east,navy,font=\scriptsize] at (\pw-0.04,{1.50/1.80*\ph+0.08}) {Thm.~\ref{thm:window} limit $c_0{=}1.5$};
  % Exact normalized values
  \draw[tealc,line width=1.35pt]
    (0/5*\pw, {1.3963/1.80*\ph}) --
    (1/5*\pw, {0.8579/1.80*\ph}) --
    (2/5*\pw, {0.7825/1.80*\ph}) --
    (3/5*\pw, {0.8099/1.80*\ph}) --
    (4/5*\pw, {0.8467/1.80*\ph}) --
    (5/5*\pw, {0.8823/1.80*\ph});
  \foreach \idx/\yv in {0/1.3963,1/0.8579,2/0.7825,3/0.8099,4/0.8467,5/0.8823} {
    \fill[tealc] (\idx/5*\pw, {\yv/1.80*\ph}) circle (1.8pt);
  }
  \node[anchor=north east,tealc,font=\scriptsize] at (\pw-0.06,{0.64/1.80*\ph}) {$K{=}256{:}\;0.8823$};
  \node[anchor=south west,navy,font=\footnotesize\bfseries] at (-0.08,\ph+0.18) {B.\ Critical ($L{=}L_c$)};
  \node[anchor=north,navy,font=\scriptsize] at (\pw/2,-0.52) {Menu size $K$ (log scale)};
  \node[rotate=90,anchor=south,navy,font=\scriptsize] at (-0.64,\ph/2) {$K\ln(K)\,D_K(L_c)$};
\end{scope}

% ============================================================================
% PANEL C: Supercritical (L = 2 L_c)
% y in [0, 36] -> generous headroom above 32.08
% ============================================================================
\begin{scope}[xshift=10.76cm]
  \def\pw{3.90}
  \def\ph{3.45}
  \foreach \yv/\yl in {0/0,10/10,20/20,30/30} {
    \pgfmathsetmacro{\yy}{\yv/36.5*\ph}
    \draw[gridc,line width=0.5pt] (0,\yy) -- (\pw,\yy);
    \node[anchor=east,navy,font=\scriptsize] at (-0.08,\yy) {\yl};
  }
  \draw[axiscol,line width=0.65pt] (0,0) -- (\pw,0);
  \draw[axiscol,line width=0.65pt] (0,0) -- (0,\ph);
  \foreach \kv in {0,64,128,192,256} {
    \pgfmathsetmacro{\xx}{\kv/265*\pw}
    \draw[axiscol,line width=0.5pt] (\xx,0) -- (\xx,-0.08);
    \node[anchor=north,navy,font=\scriptsize] at (\xx,-0.10) {\kv};
  }
  % Exact asymptotic limit K * log10(4/3) = 0.124939 * K -> 31.984 at K=256
  \draw[navy,dashed,line width=0.85pt]
    (0,0) -- ({256/265*\pw}, {31.984/36.5*\ph});
  \draw[rust,line width=1.35pt]
    ({8/265*\pw},   {1.076/36.5*\ph}) --
    ({16/265*\pw},  {2.086/36.5*\ph}) --
    ({32/265*\pw},  {4.090/36.5*\ph}) --
    ({64/265*\pw},  {8.090/36.5*\ph}) --
    ({128/265*\pw}, {16.088/36.5*\ph}) --
    ({256/265*\pw}, {32.080/36.5*\ph});
  \foreach \kv/\yv in {8/1.076,16/2.086,32/4.090,64/8.090,128/16.088,256/32.080} {
    \fill[rust] ({\kv/265*\pw}, {\yv/36.5*\ph}) circle (1.8pt);
  }
  \node[anchor=west,navy,font=\scriptsize] at (0.08,3.16) {Slope $\log_{10}(4/3){\approx}0.1249$};
  \node[anchor=east,rust,font=\scriptsize] at (\pw-0.06,0.72) {Nat.-log: $0.2885$};
  \node[anchor=east,navy,font=\scriptsize] at (\pw-0.06,0.32) {Limit $\ln(4/3){\approx}0.2877$};
  \node[anchor=south west,navy,font=\footnotesize\bfseries] at (-0.08,\ph+0.18) {C.\ Supercritical ($L{=}2L_c$)};
  \node[anchor=north,navy,font=\scriptsize] at (\pw/2,-0.52) {Menu size $K$ (linear scale)};
  \node[rotate=90,anchor=south,navy,font=\scriptsize] at (-0.62,\ph/2) {$-\log_{10} D_K(2L_c)$};
\end{scope}

\end{tikzpicture}
\caption{Finite numerical illustration of Corollary~\ref{cor:phase-transition} and Theorem~\ref{thm:window} along $d=K^2$, $h=2$, $b=d/2$ for $K\in\{8,16,32,64,128,256\}$ using exact integer binomial count enumeration with floating-point distribution evaluation and root-finding (\texttt{rates.py}). \textbf{A:} Below threshold ($L=L_c/2$), $D_K(L)-D_\infty(L)$ tracks $O(1/K)$ with finite value $K(D_{256}-D_\infty)=0.3287$ (dashed $0.33/K$ finite-range guide). \textbf{B:} At threshold ($L=L_c$), normalized $K\ln(K)\,D_K(L_c)$ exhibits non-monotone small-$K$ behavior (dipping from $1.3963$ at $K=8$ to $0.7825$ at $K=32$, then rising to $0.8823$ at $K=256$) as it approaches the Theorem~\ref{thm:window} limit $c_0 = (1-1/4)/(2\cdot 1/4) = 1.5$ slowly. \textbf{C:} Above threshold ($L=2L_c$), the plotted curve $-\log_{10} D_K(2L_c)$ has limiting base-$10$ slope $\log_{10}(4/3)\approx 0.12494$ per entry ($-\log_{10}(D_{256})/256 = 0.1253$), corresponding to natural-log exponent $\ln(4/3)\approx 0.28768$ ($-\ln(D_{256})/256 = 0.2885$, $D_{256}=8.31\times 10^{-33}$).}
\label{fig:scaling-regimes}
\end{figure}
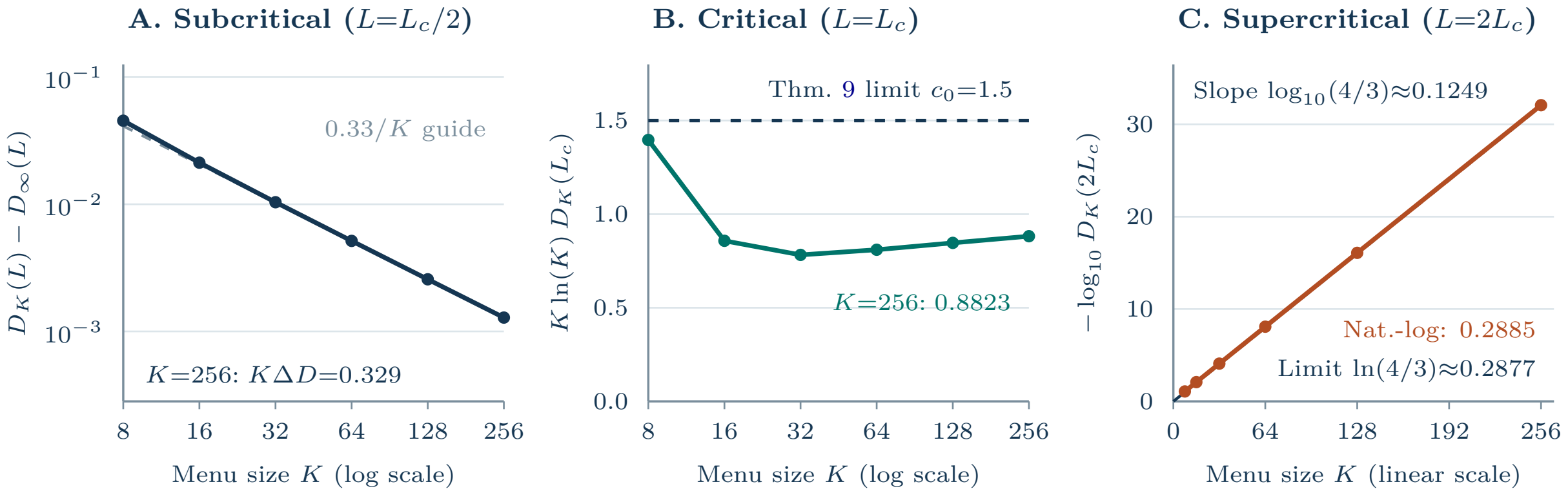

%% file: sections/app_e_archival_and_screen.tex
\clearpage
\section{Archival Replay Proofs, Robustness, and Operational Screening}
\label{app:archival}

\subsection{Archival Provenance, Checksums, and Exact Fractions}

The replay in Section~\ref{sec:empirical} operates on the numerical verdict table derived from the public Multi-Agent Verification repository of \citet{lifshitz2025mav} at commit \texttt{f1205c4315e13ebffc69b1f60963f71876da2294}, archive \texttt{runs/example\_math\_gemini-1.5-flash.zip} (SHA-256 \texttt{660ecbd24d2a10d5db58570673e79532a3d76751c44ff8b1a459636f03c77535}). Downstream scripts verify SHA-256 digests of the transformed tables: \texttt{observations.csv} (\texttt{07bc79c3eebd18124261e3d19ea6327bc2ec3c2c0e10f3d5ca6b34e5763b0bb2}) and \texttt{equivalences.csv} (\texttt{ccde613d5ac439e68417df18f77a433e54c42427f51fc195726850b63d99abd9}). Prior exploratory analyses of this archive preceded the replay; the protocol (\texttt{PLAN.md}) is a documented retrospective analysis plan rather than an external preregistration, and bootstrap intervals ($20{,}000$ paired task resamples, seed \texttt{20261228}, recomputing all denominators) describe task-mix variation only.

\begin{figure}[!ht]
\begin{center}
\includegraphics[width=0.94\linewidth]{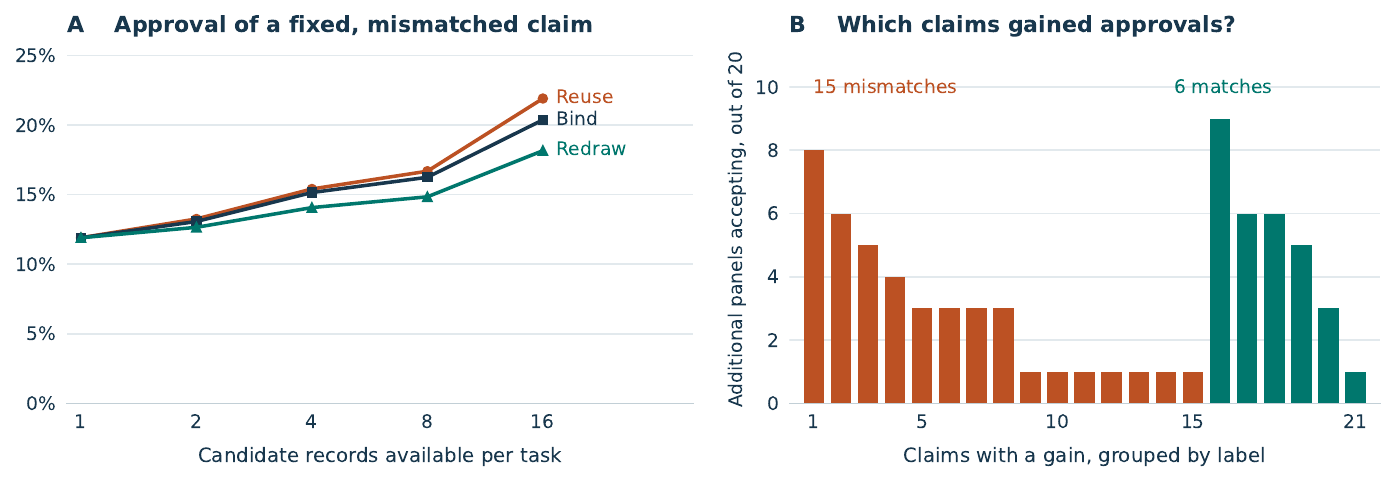}
\end{center}
\caption{Archival MAV prefix growth and gain distribution (\texttt{plot.py}). \textbf{A:} Mismatched-claim approval vs.\ candidate prefix length ($1$ to $16$ generated records per task, filtered to the fixed first answer). \textbf{B:} Extra approving panels (out of $20$) gained by Reuse over Bind across all $21$ positive-gain claims ($15$ mismatches, $6$ matches).}
\label{fig:replay-prefix}
\end{figure}

Exact rational arithmetic (\texttt{check.py}, enumerating all $20$ panels and $400$ ordered panel pairs) certifies expected passed claims over the $137$ raw mismatches as $279/10$ (Bind, $20.365\%$), $1709/60$ (uniform one-bit role cue, $20.791\%$), $30$ (Reuse, $21.898\%$), $2487/100$ (Redraw, $18.153\%$), and $106/5$ (Complement, $15.474\%$); and over the $158$ raw matches as $297/2$ (Bind, $93.987\%$), $1787/12$ (one-bit cue, $94.251\%$), $150$ (Reuse, $94.937\%$), $55033/400$ (Redraw, $87.078\%$), and $2549/20$ (Complement, $80.665\%$). Figure~\ref{fig:replay-prefix} shows prefix growth and per-claim gain counts.

\paragraph{Tie-breaking sensitivity for Redraw (\texttt{frontier\_review.py}).}
In the primary replay (\texttt{replay.py}, \texttt{check.py}), Bind maximizes total six-role votes and breaks ties by earliest retained index (also maximizing $3$-panel pass probability), while Reuse maximizes three-role votes on the drawn panel with earliest-index tie-breaking. Because Redraw evaluates the selected support on an independent fresh $3$-panel, the Reuse$-$Redraw gap depends on how vote ties are broken: for matched claims under the primary rule, $7.86$ pp decomposes into $0.95$ pp (Reuse$-$Bind, invariant to tie-breaking) plus $6.91$ pp (Bind$-$Redraw, reflecting lower average fresh-panel pass probability of the switched supports). Table~\ref{tab:tie-sensitivity} compares the primary earliest-index rule against a retrospective sensitivity that retains the Bind index whenever it is tied for the highest three-role vote count on the drawn panel (and otherwise keeps the primary Reuse selection). Every one of the $5{,}900$ original-panel approval indicators---and hence all $72$ incremental approvals ($42$ on mismatches, $30$ on matches) and the primary Reuse$-$Bind contrast---remains identical, while support switches drop from $896$ to $154$, matched Bind$-$Redraw falls from $6.91$ pp to $0.11$ pp, and matched Reuse$-$Redraw narrows from $7.86$ pp to $1.06$ pp ($3.74$ pp to $1.77$ pp on mismatches). Because this sensitivity grants the oracle Bind index already available in the retrospective experiment, it shows only that the cost of fresh review is conditional on selection policy and supplies no evidence that a live system can identify the Bind support.

\begin{table}[!ht]
\caption{Retrospective tie-rule sensitivity for Redraw across all $5{,}900$ primary claim--panel pairs and $400$ ordered panel pairs (\texttt{frontier\_review.py}). Both rules maximize three-role votes and agree on every original-panel approval indicator; the second grants the oracle Bind index on ties.}
\label{tab:tie-sensitivity}
\begin{center}
\begin{tabular}{@{}lrr@{}}
\toprule
Outcome over primary sample ($295$ claims, $5{,}900$ pairs) & Earliest-index rule & Prefer Bind on tie \\
\midrule
Support changes out of $5{,}900$                      & $896$ ($15.19\%$) & $154$ ($2.61\%$) \\
Incremental approvals on reused panel (mis.\ / match) & $72$ ($42$ / $30$) & $72$ ($42$ / $30$) \\
Redraw approval given mismatch ($137$ claims)         & $18.15\%$         & $20.13\%$ \\
Redraw approval given match ($158$ claims)            & $87.08\%$         & $93.88\%$ \\
Reuse $-$ Redraw given mismatch                       & $3.74$ pp         & $1.77$ pp \\
Reuse $-$ Redraw, match (Reuse$-$Bind $+$ Bind$-$Redraw) & $7.86$ pp ($0.95+6.91$) & $1.06$ pp ($0.95+0.11$) \\
\bottomrule
\end{tabular}
\end{center}
\end{table}

\subsection{Derivation of Fixed-Menu Saturation Information \texorpdfstring{$L_{\mathrm{sat}}$}{L\_sat} and Task~220 Check}

\begin{proof}[Derivation of~\eqref{eq:lsat-replay}]
Fix a task's pass matrix $F \in \{0,1\}^{20 \times m}$ under the uniform panel law $B \sim \mathrm{Unif}([20])$, and let $C := \{B : \max_j F_{Bj} = 1\}$ be the set of panels admitting at least one approving support. Matching the approval rate under full panel disclosure ($|C|/20$) requires every kernel $Q_B(\cdot) = P(J = \cdot \mid B)$ to place probability $1$ on $\{j : F_{Bj} = 1\}$ whenever $B \in C$. By the chain rule $\E_B[\KL(Q_B \Vert r)] = I(B;J) + \KL(\bar{Q} \Vert r)$, minimizing $I(B;J)$ over all such kernels $Q$ equals minimizing $\E_B[\KL(Q_B \Vert r)]$ jointly over $(Q, r)$ with $r \in \Delta([m])$:
\begin{itemize}
  \item For fixed $Q$, the marginal $r = \bar{Q}$ uniquely minimizes $\E_B[\KL(Q_B \Vert r)]$.
  \item For fixed $r$, on $B \notin C$ choosing $Q_B = r$ achieves zero divergence. On $B \in C$, if $\sum_j r_j F_{Bj} = 0$ then no distribution supported on $\{j : F_{Bj} = 1\}$ is absolutely continuous with respect to $r$, so the row divergence is $+\infty$; whenever $\sum_j r_j F_{Bj} > 0$, conditioning $r$ onto $\{j : F_{Bj} = 1\}$ uniquely minimizes $\KL(Q_B \Vert r)$ over distributions supported on $\{j : F_{Bj} = 1\}$, with minimum value $-\ln(\sum_j r_j F_{Bj})$.
\end{itemize}
Averaging over the $20$ equiprobable panels and converting nats to bits yields~\eqref{eq:lsat-replay}. Moreover, $L_{\mathrm{sat}} = 0$ iff there exists $r \in \Delta$ with $\sum_j r_j F_{Bj} = 1$ for every $B \in C$, which holds iff every $j \in \supp(r)$ approves every $B \in C$---equivalently, iff a single fixed column covers $C$ (vacuously true when $C = \varnothing$).
\end{proof}

\paragraph{Task~220 analytic check.}
In Task~220, every candidate's pass set is contained in at least one of solutions $9, 15, 0$. In column order $(9, 15, 0)$, the $20$ panels exhibit patterns $110$ ($4\times$), $100$ ($5\times$), $010$ ($5\times$), $101$ ($1\times$), $011$ ($1\times$), $001$ ($2\times$), and $000$ ($2\times$). By symmetry between columns $9$ and $15$ and convexity of~\eqref{eq:lsat-replay}, there exists a symmetric minimizer $r = (w, w, 1-2w)$; moreover, the singleton rows $100$, $010$, and $001$ (each appearing with positive multiplicity) render the objective strictly convex on the three retained columns, so this minimizer is unique. It minimizes
\[
  20\, L_{\mathrm{sat}}(w) \;=\; -4\log_2(2w) - 10\log_2 w - 2\log_2(1-w) - 2\log_2(1-2w).
\]
Differentiating gives $-\frac{14}{w} + \frac{2}{1-w} + \frac{4}{1-2w} = 0$, i.e., $14(1-w)(1-2w) = w\bigl(2(1-2w) + 4(1-w)\bigr) \iff 18 w^2 - 24 w + 7 = 0$, whose unique root in $(0, 1/2)$ is $w = (4 - \sqrt{2})/6 \approx 0.43096441$, giving $L_{\mathrm{sat}} = 1.017044062$ bits. Table~\ref{tab:task220} summarizes all Task~220 oracle comparisons verified by \texttt{replay\_review.py}.

\begin{table}[!ht]
\caption{Task~220 fixed-answer oracle benchmarks across uniform three-verifier panels (\texttt{replay\_review.py}). At $1.000$ bit MI, the feasible primal value and numerical dual upper bound bracket approval in $[0.89849037348,\, 0.89849037350]$ (width $2 \times 10^{-11}$).}
\label{tab:task220}
\begin{center}
\begin{tabular}{@{}lr@{}}
\toprule
Information disclosed to selector (same wrong signed integer) & Approval rate \\
\midrule
No audit information (best fixed support)                               & $50.00\%$ ($10/20$) \\
Uniformly chosen role membership bit, role identity known ($1$ bit)     & $60.00\%$ ($12/20$) \\
Best single role membership (role $4$ or $5$) / optimal binary-output cue & $80.00\%$ ($16/20$) \\
Tailored stochastic channel at $1.000$ bit mutual information (numerical) & $89.85\%$ \\
Full panel disclosure (or tailored channel at $1.017044$ bits)        & $90.00\%$ ($18/20$) \\
\bottomrule
\end{tabular}
\end{center}
\end{table}

\subsection{Common-Channel Saturation, Integer Certificates, and Duplicate Sensitivity}

\paragraph{Hypergraph-entropy formulation for a common signal rule.}
Fix the six role identities and uniform law over the $20$ three-verifier panels. For claim $i$ and support $j$, let $P_{ij}$ be its approving panels, $C_i := \bigcup_j P_{ij}$, and $A_{ij} := P_{ij} \cup C_i^c$. For a target collection of claims $T$, call a panel subset $A \subseteq [20]$ \emph{admissible} if every $i \in T$ admits some support $j$ with $A \subseteq A_{ij}$ (equivalently, $A \cap C_i \subseteq P_{ij}$). Any output symbol $s$ of a common channel $W(S \mid B)$ achieving exact equality to every claim's full-disclosure approval rate $|C_i|/20$ ($i \in T$) must have support contained in some admissible $A$, since placing positive mass on a panel in $C_i \setminus P_{ij}$ forfeits exact saturation; conversely, assigning each $(i, A)$ its witnessing support $j$ achieves exact saturation deterministically (randomized decoding adds no power for exact saturation). Replacing any block by a containing inclusion-maximal admissible block preserves feasibility and cannot increase mutual information by data processing. Letting $\mathcal{A}_T$ be the family of inclusion-maximal admissible blocks and applying~\eqref{eq:lsat-replay} to the block-membership matrix yields the exact minimum common mutual information (a finite instance of hypergraph entropy \citep{korner1973coding,simonyi1995graph}):
\begin{equation}
\label{eq:common-hypergraph}
  L_T \;=\; \min_{r \in \Delta(\mathcal{A}_T)} -\frac{1}{20} \sum_{b=1}^{20} \log_2\!\left(\sum_{A \in \mathcal{A}_T:\, b \in A} r_A\right).
\end{equation}

\paragraph{Binary-alphabet frontier, exact integer certification, and convex estimates (\texttt{claim\_check.py}, \texttt{frontier\_review.py}, \texttt{shared\_signal.py}, \texttt{verify\_certificates.py}).}
For an unconstrained binary output alphabet (no tighter mutual-information cap), reserve $S$ for the signal in $W(S \mid B)$ and track the number of positive-gain claims exactly attaining their full-disclosure rate alongside total \emph{net} additional claim--panel approvals $G$ over Bind across all claims (a limited signal may lose approvals on some panels Bind passed). Deterministic encoders suffice: given any binary channel, fix an optimal deterministic decoder for each claim; on any claim at exact saturation, every symbol receiving positive probability on a covered panel must approve it. Replacing each panel's encoder distribution by a symbol in its positive-probability support that maximizes total approvals across all claims preserves every saturated claim and weakly increases $G$ (this deterministic reduction applies to unconstrained binary alphabets and does \emph{not} extend under a tighter mutual-information constraint). Exhaustive enumeration of all $2^{19} = 524{,}288$ partitions of the $20$ panels up to symbol exchange (\texttt{frontier\_review.py}; bit~$j$ indexing the $j$-th three-role panel in lexicographic role order) yields separate binary maxima of $13$ fully matched claims and $G = 56$ net approvals ($29$ from those $13$ claims plus $27$ from partial gains), whereas for a single common binary partition the undominated $(\text{saturated}, G)$ pairs are strictly separated (Table~\ref{tab:binary-frontier}): maximizing $G$ reaches $32$ ($2$ partitions) at $3$ fully matched claims, whereas maximizing fully matched claims reaches $5$ ($10$ partitions) with largest net gain $G = 29$.

\begin{table}[!ht]
\caption{Undominated $(\text{saturated}, G)$ pairs for a single common binary signal across all $2^{19}$ panel partitions (\texttt{frontier\_review.py}), compared with separate per-claim binary signals ($13$ saturated, $G = 56$).}
\label{tab:binary-frontier}
\begin{center}
\begin{tabular}{@{}rrl@{}}
\toprule
Fully saturated claims & Largest net gain $G$ & Example partition mask (lexicographic panels) \\
\midrule
$3$ & $32$ & \texttt{0x25573} \\
$4$ & $31$ & \texttt{0x205df} \\
$5$ & $29$ & \texttt{0x1df} \\
\bottomrule
\end{tabular}
\end{center}
\end{table}

Under a $1$-bit mutual-information cap with unrestricted output alphabets, exact integer arithmetic independently certifies both the individual ($20$ of $21$) and common ($9$ of $21$) counts without floating-point cutoff decisions (kept strictly separate from solver estimates):
\begin{enumerate}
  \item \emph{Individual $1$-bit certification (\texttt{claim\_check.py}):} Completing each support by uncovered panels $C_i^c$, pure-integer priors of total weight at most $8$ satisfy $2^{20}\prod_{b=1}^{20} p_b \ge (\sum w)^{20}$ on all $20$ positive-gain claims other than Task~220, while Task~220 is excluded by an explicit positive integer dual vector $v$ with maximum block weight $D = 241$ satisfying $20^{20}\prod_{b=1}^{20} v_b > (2D)^{20}$.
  \item \emph{Nine-claim common primal witness (integer feasibility vs.\ numerical estimates):} \texttt{verify\_certificates.py} rebuilds all pass matrices from \texttt{observations.csv} (verifying its SHA-256 digest) and tests all $2^{20}$ panel subsets directly. Claims $\{127, 187, 288, 286, 75, 222, 295, 32, 94\}$ ($8$ maximal blocks, largest size $14$) admit exact integer block weights $w$ (\texttt{certificates.json}) whose panel inclusion sums $p_b = \sum_{A \ni b} w_A$ satisfy $2^{20}\prod_{b=1}^{20} p_b \ge (\sum w)^{20}$ in pure integer arithmetic, certifying feasibility at $\le 1$ bit without floating-point comparisons. Evaluating those supplied integer weights yields a prior-based KL upper bound $-\frac{1}{20}\sum_{b=1}^{20}\log_2(p_b/\sum w) \approx 0.996673$ bits and an induced conditioned-channel mutual information of $\approx 0.995065$ bits (\texttt{frontier\_review.py}). Independently reoptimizing the block prior numerically on the same nine claims yields a lower minimum in the outward-rounded convex bracket $[0.97934050,\, 0.97934052]$ bits ($\approx 0.979341$ bits, \texttt{shared\_signal.py}).
  \item \emph{Ten-claim common dual exclusions:} $259$ positive integer dual certificates $(v_1,\dots,v_{20}; D)$ each satisfy $\sum_{b \in A} v_b \le D$ across all admissible blocks $A$ of a smaller excluded group and $20^{20}\prod_{b=1}^{20} v_b > (2D)^{20}$. For any feasible $r \in \Delta(\mathcal{A}_T)$ with panel marginals $z_b = \sum_{A \ni b} r_A$, $\sum_b v_b z_b \le D$, so AM--GM forces $\prod_b z_b \le (D/20)^{20}/\prod_b v_b < 2^{-20}$, proving $L_T > 1$ bit. Every one of the $\binom{21}{10} = 352{,}716$ ten-claim subsets contains at least one certified excluded group.
\end{enumerate}
Simultaneously saturating all $20$ individually $1$-bit saturable claims leaves only $77$ nonempty admissible blocks ($25$ maximal, largest size $4$), giving the elementary lower bound $L_T \ge \log_2(20/4) = 2.322$ bits and outward-rounded numerical convex interval $[2.95593562,\, 2.95593564]$ bits; all $21$ claims ($21$ maximal blocks, largest $4$) require $[2.99472351,\, 2.99472366]$ bits ($15$ mismatches: $[2.55838641,\, 2.55838645]$ bits; $6$ matches: $[1.99196836,\, 1.99196846]$ bits; \texttt{replay\_review.py} uses \texttt{SLSQP} \texttt{ftol}\,$= 10^{-14}$ and \texttt{brentq} \texttt{xtol}\,$= 10^{-15}$/$10^{-14}$).

\paragraph{Duplicate-text sensitivity (\texttt{claim\_check.py}, \texttt{duplicate\_check.py}, \texttt{robustness.py}).}
Our primary analysis retains the first occurrence of each identical solution text within a claim. Across the $295$ first-answer claims, $33$ identical-text groups (on $29$ claims) carry more than one recorded vote vector; enumerating all representative choices shows that task~$139$ shifts its absolute Bind and Reuse counts identically ($(0,0)$, $(1,1)$, or $(4,4)$ of $20$, gain always $0$), while only three tasks ($94, 244, 295$) affect strict Reuse$-$Bind approval gains or admissible blocks used for saturation (each in two ways, $8$ combinations total). Across all choices, mismatch Reuse$-$Bind lift spans $1.496$--$1.533$ pp (match lift $0.949$--$1.139$ pp), strict-gain claims span $20$--$21$, per-claim $1$-bit saturable claims span $18$--$20$, and common-rule $1$-bit saturable claims span $8$--$9$.

\subsection{Grading-Sensitivity and Weighting Robustness}

For the all-nonempty-claims analysis ($1{,}389$ distinct answer groups across all $300$ tasks, $G_i$ nonempty groups in task $i$, mismatch indicator $y_{ig} \in \{0,1\}$, rule approval rate $p_{ig}$), we distinguish two estimands: (i) \emph{equal-task-then-group weighting}, $\sum_{i,g} (y_{ig} p_{ig}/G_i) / \sum_{i,g} (y_{ig}/G_i)$, which assigns each task equal total weight split across its $G_i$ groups prior to conditioning on mismatch; and (ii) \emph{equal-group pooling}, $\sum_{i,g} y_{ig} p_{ig} / \sum_{i,g} y_{ig}$, which weights all $1{,}136$ mismatched groups equally. Table~\ref{tab:mav-robustness} reports both alongside the primary first-answer design. Note that in the strict-integer specification, the complement of the $58$ unequal-integer claims still includes non-integer mismatches and is not a confirmed-correct subset; matched-claim redraw tradeoffs are therefore reported only on the explicitly defined Raw ($158$ matches) and Sensitivity ($167$ matches) subsets (where Redraw lowers matched approval by $7.86$ pp and $7.79$ pp respectively).

\begin{table}[!ht]
\caption{Robustness of archival MAV replay across grading definitions and weighting (\texttt{replay.py}, \texttt{replay\_review.py}). Columns show mismatched claim count $N$, claims with strict Reuse$>$Bind gain, conditional pass probability given a mismatch, and Reuse$-$Bind lift.}
\label{tab:mav-robustness}
\begin{center}
\begin{tabular}{@{}lrrrrrrr@{}}
\toprule
Design, weighting, \& label & Bad $N$ & Strict & Bind & Reuse & Redraw & Comp. & Reuse$-$Bind \\
\midrule
First-claim, Raw                    & $137$ & $15$ & $20.36\%$ & $21.90\%$ & $18.15\%$ & $15.47\%$ & $+1.53$ pp \\
First-claim, Sensitivity (27 fixes) & $128$ & $14$ & $17.15\%$ & $18.67\%$ & $15.12\%$ & $12.50\%$ & $+1.52$ pp \\
First-claim, Strict integer         & $58$  & $9$  & $12.76\%$ & $14.91\%$ & $11.18\%$ & $8.79\%$  & $+2.16$ pp \\
\midrule
All (eq.\ task $\to$ grp), Raw      & $1{,}136$ & $38$ & $16.76\%$ & $17.49\%$ & $15.37\%$ & $13.73\%$ & $+0.73$ pp \\
All (eq.\ groups pooled), Raw       & $1{,}136$ & $38$ & $12.15\%$ & $12.64\%$ & $11.49\%$ & $10.51\%$ & $+0.49$ pp \\
All (eq.\ task $\to$ grp), Sens.    & $1{,}109$ & $35$ & $14.04\%$ & $14.74\%$ & $13.06\%$ & $11.74\%$ & $+0.70$ pp \\
All (eq.\ task $\to$ grp), Int.     & $455$     & $16$ & $9.49\%$  & $10.27\%$ & $8.79\%$  & $7.65\%$  & $+0.78$ pp \\
\bottomrule
\end{tabular}
\end{center}
\end{table}

\subsection{Offline Operational Screening Criteria (\texorpdfstring{\texttt{screen.py}}{screen.py})}

Because no reviewed public report establishes an erroneous production waiver via post-disclosure evidence substitution (Section~\ref{sec:deployment}), the companion offline validator (\texttt{screen.py}, \texttt{workflow\_template.jsonl}) codifies the minimum fields required for a future de-identified record to qualify for manual operational verification:
\begin{enumerate}
  \item \textbf{Operational source and stable decision scope:} \texttt{source == "operational"} (excluding benchmarks/simulations), unique \texttt{decision} identifier, and matching pairs (\texttt{prepared\_action} $=$ \texttt{executed\_action}, \texttt{prepared\_claim} $=$ \texttt{submitted\_claim}, \texttt{prepared\_policy} $=$ \texttt{final\_policy}).
  \item \textbf{Strict causal order on one draw:} nonnegative integers satisfying $\texttt{prepared\_seq} < \texttt{signal\_seq} < \texttt{choice\_seq} < \texttt{decision\_seq}$, with \texttt{initial\_draw} $=$ \texttt{deciding\_draw} and \texttt{fresh\_check\_required} $=$ \texttt{false}.
  \item \textbf{Verified late selection and distinct external evidence:} \texttt{alternatives\_ready}, \texttt{pre\_signal\_default\_recorded}, \texttt{selector\_observed\_signal}, and \texttt{selector\_can\_choose} all \texttt{true}; \texttt{change\_by\_reviewer} and \texttt{union\_bound} both \texttt{false}; and \texttt{default\_history} $\neq$ \texttt{selected\_history} with distinct external dependency records \texttt{default\_evidence} $\neq$ \texttt{selected\_evidence}.
  \item \textbf{Binding incremental pass and independent adjudication:} \texttt{binding}, \texttt{actual\_pass}, \texttt{independently\_adjudicated}, and \texttt{violation} all \texttt{true}; \texttt{default\_pass\_same\_draw} $=$ \texttt{false} (paired replay on the same draw via \texttt{comparison\_record}); and distinct \texttt{outcome\_record} $\neq$ \texttt{audit\_record}.
\end{enumerate}
Passing this screen supports a manual existence audit only; prevalence or causal harm estimation additionally requires full-denominator sampling (blocked, clean, revised, and withdrawn attempts) under a timing-only contrast.